\documentclass[a4paper,12pt,times,numbered,print,index]{PhDThesisPSnPDF}

\input{Preamble/preamble}

\title{Towards Scalable XR Haptics: Measuring, Generating, and Rendering Rich Physical Properties \\ Across Diverse Objects}

\author{Arata Jingu}

\dept{Department of Mathematics and Computer Science}

\university{Saarland University}
\crest{\includegraphics[width=0.45\textwidth]{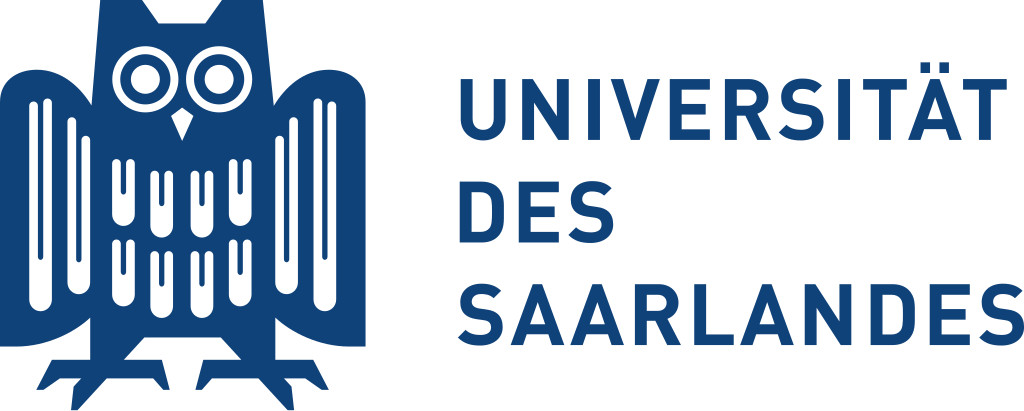}}

\degreetitle{Doctor of Engineering (Dr.-Ing.)}

\subject{LaTeX} \keywords{{LaTeX} {PhD Thesis} {Mathematics and Computer Science} {Saarland University}}

\ifdefineAbstract
\fi

\usepackage{xcolor} 
\usepackage{subfiles}

\usepackage{graphicx}
\usepackage{listings}
\usepackage{tabularx}
\usepackage{multirow}
\usepackage{float}

\usepackage{siunitx}
\usepackage{amsmath} 

\newcommand{\micro}{µ}

\newcommand{\fb}[1]{\textit{"#1"}}
\newcommand{\p}{\textit{p}}
\newcommand{\ef}[1]{$E_\mathrm{f#1}$}
\newcommand{\eb}[1]{$E_\mathrm{b#1}$}

\newcommand{\Rsquared}{$\mathrm{R}^2$}

\usepackage[normalem]{ulem}

\usepackage{soul}

\soulregister\cite7
\soulregister\ref7
\soulregister\pageref7
\soulregister\textit7
\soulregister\emph7

\begin{document}

\frontmatter

\maketitle


\begin{abstract}
Extended Reality (XR) aims to create digital environments that can be experienced not only visually and auditorily, but also physically through touch. Although prior haptics research has demonstrated techniques for reproducing individual physical properties, current approaches remain difficult to scale to large XR scenes containing many objects with diverse physical characteristics. Capturing real-world haptic properties as reference data for reproducing them in XR typically requires specialized instruments, assigning feedback to many virtual objects involves substantial manual effort, and rendering diverse sensations often relies on bulky or limited-purpose hardware. Consequently, current XR haptics is often restricted to isolated objects and a narrow range of sensations.
In this dissertation, I identify the challenges involved in scaling XR haptics to support scene-wide, haptically rich experiences and investigate a unified approach spanning three fundamental phases: measuring physical properties, generating haptic content, and rendering tactile sensations. Specifically, I develop techniques that capture object compliance, a fundamental physical property that is difficult to measure in everyday environments, through natural interactions using lightweight wearable sensing, automatically generate scene-wide vibrotactile feedback by combining semantic reasoning with physics-inspired simulation, and expand the haptic rendering capabilities of thin, unobtrusive electrotactile interfaces to support high-resolution compliance and grasping cues. Together, these techniques reduce reliance on laboratory instrumentation, manual authoring, and bulky mechanical devices. User studies and system evaluations demonstrate the feasibility of these approaches for capturing real-world physical properties, automatically generating contextually and physically appropriate feedback, and rendering high-resolution tactile cues.
Overall, this dissertation establishes a foundational pipeline for scalable XR haptics and contributes to advancing haptics from an unscalable, niche modality toward a scalable, pervasive layer of the XR ecosystem. By comprehensively addressing the interconnected challenges of haptic measurement, generation, and rendering, this work lays the groundwork for increasingly scalable and haptically rich XR experiences.
\end{abstract}

\begin{abstract_german}
Extended Reality (XR) zielt darauf ab, digitale Umgebungen zu schaffen, die nicht nur visuell und auditiv, sondern durch Berührung auch physisch erfahrbar sind. Obwohl frühere Forschungsarbeiten im Bereich der Haptik Verfahren zur Wiedergabe einzelner physikalischer Eigenschaften entwickelt haben, lassen sich bestehende Ansätze nur schwer auf große XR-Szenen mit zahlreichen Objekten und vielfältigen physikalischen Eigenschaften skalieren. Die Erfassung haptischer Eigenschaften realer Objekte als Referenzdaten für deren Wiedergabe in XR erfordert typischerweise spezialisierte Messinstrumente, die Zuweisung von Feedback zu zahlreichen virtuellen Objekten ist mit erheblichem manuellem Aufwand verbunden, und die Wiedergabe vielfältiger Empfindungen beruht häufig auf sperriger oder nur für bestimmte Zwecke geeigneter Hardware. Daher beschränkt sich Haptik in heutigen XR-Systemen häufig auf einzelne Objekte und ein begrenztes Spektrum an Empfindungen.

In dieser Dissertation identifiziere ich die Herausforderungen bei der Skalierung von XR-Haptik zur Unterstützung szenenweiter, haptisch reichhaltiger Erlebnisse und untersuche einen einheitlichen Ansatz, der drei grundlegende Phasen umfasst: die Messung physikalischer Eigenschaften, die Generierung haptischer Inhalte und die Wiedergabe taktiler Empfindungen. Konkret entwickle ich Verfahren, die die Nachgiebigkeit von Objekten – eine grundlegende physikalische Eigenschaft, die in alltäglichen Umgebungen nur schwer messbar ist – durch natürliche Interaktionen mithilfe leichter, tragbarer Sensorik erfassen, szenenweites vibrotaktiles Feedback durch die Kombination semantischer Schlussfolgerungen mit physikinspirierter Simulation automatisch generieren und die haptischen Wiedergabemöglichkeiten dünner, unaufdringlicher elektrotaktiler Schnittstellen um hochauflösende taktile Reize für Nachgiebigkeit und Greifen erweitern. Zusammen verringern diese Verfahren die Abhängigkeit von Laborinstrumenten, manueller Erstellung und sperrigen mechanischen Geräten. Nutzerstudien und Systemevaluationen zeigen die Umsetzbarkeit dieser Ansätze für die Erfassung physikalischer Eigenschaften realer Objekte, die automatische Generierung kontextuell und physikalisch angemessenen Feedbacks sowie die Wiedergabe hochauflösender taktiler Reize.

Insgesamt etabliert diese Dissertation eine grundlegende Pipeline für skalierbare XR-Haptik und trägt dazu bei, Haptik von einer schwer skalierbaren Nischenmodalität zu einer skalierbaren, allgegenwärtigen Ebene des XR-Ökosystems weiterzuentwickeln. Durch die umfassende Bearbeitung der miteinander verbundenen Herausforderungen der haptischen Messung, Generierung und Wiedergabe schafft diese Arbeit die Grundlage für zunehmend skalierbare und haptisch reichhaltige XR-Erlebnisse.
\end{abstract_german}

\begin{acknowledgements}   
First and foremost, I would like to express my sincere gratitude to my advisor, Prof. Jürgen Steimle, for his invaluable guidance and heartfelt support throughout this journey, even when I struggled with my research and life. His mentorship, coupled with our numerous insightful discussions, has been instrumental in shaping both my research and professional career.
I extend my deep appreciation to my long-term collaborators, Dr. Paul Strohmeier and Prof. Roland Bennewitz, for their continuous and constructive feedback, which was pivotal during my doctoral studies.

My research has also greatly benefited from the stimulating and caring environment created by my colleagues and friends. I am particularly thankful to the current and former members of Saarland HCI Lab: Prof. Adwait Sharma, Prof. Martin Schmitz, Dr. Alice Haynes, Dr. Ata Otaran, Dr. Narjes Pourjafarian, Dr. Ashwin Ram, Dr. Madalina Nicolae, Artin Saberpour, Marie Muehlhaus, Yu Jiang, David Wagmann, Ulrike Kulzer, Anne Bardesono-Köpsel, and our cherished lab dog, Arthur. 
I also owe thanks to the members of Sensorimotor Interaction Group who shared our offices: Dr. Nihar Sabnis, Dr. Easa AliAbbasi, Dr. Courtney Reed, Dr. Nadine Wagener, Gabriela Vega, Yuran Ding, Valentin Martinez-Missir, Dennis Wittchen, and Wahnhui Li.
Additionally, I had the pleasure of working with my collaborators, in particular Prof. Anusha Withana, Jianhui Yan, Maja Fehlberg, and Sara Safaee. Their feedback and hard work were a tremendous help to my research.

Furthermore, I am grateful to Prof. Masahiko Inami, Prof. Hiroyuki Shinoda, and Prof. Pedro Lopes for encouraging me to pursue the PhD program. I have gained valuable experiences, which I would like to contribute back to the world and future generations. A special thanks goes to my Japanese friends around Saarbrücken: Prof. Tomohiro Nagashima, Dr. Ko Watanabe, and Hiroyasu Akada.
I gratefully acknowledge the funding support from the Google PhD Fellowship and its mentor, Dr. David Kim, European Research Council, and Funai Overseas Scholarship.

Last but not least, I would like to express my deepest appreciation to my fiancée for her love, encouragement, and support during the final stages of this journey, and to my family in Japan for their unconditional love and support throughout my life.

\end{acknowledgements}


\tableofcontents


\printnomenclature

\mainmatter

\chapter{Introduction} 

\section{Overview}
\begin{figure*}[t]
 \includegraphics[width=\linewidth]{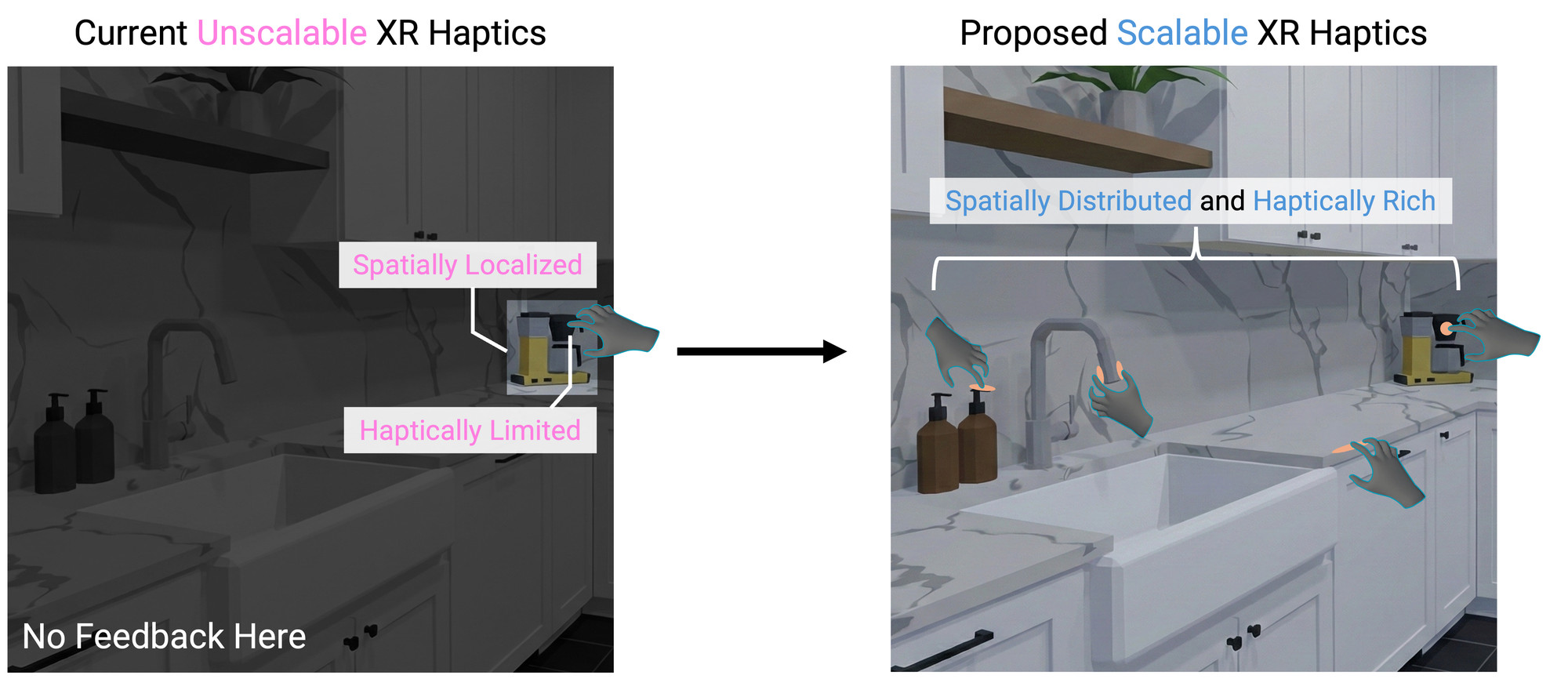}
 \caption{Current XR haptics (left) is an unscalable practice, resulting in experiences that are spatially localized to specific objects and haptically limited by hardware constraints. This dissertation advances toward scalable XR haptics (right) that transforms these isolated interactions into a holistic experience that is both spatially distributed and haptically rich.}
 \label{fig:intro_vision}
\end{figure*}
In his seminal essay, "The Ultimate Display"~\cite{sutherland1965ultimate}, Ivan Sutherland laid the conceptual foundation for what is now known as Extended Reality (XR). This umbrella term encompasses Augmented Reality (AR) and Mixed Reality (MR), which blend digital content with the physical world, as well as Virtual Reality (VR), which fully immerses users in a synthetic environment. He envisioned a future where computing transcends traditional screens to simulate reality itself (bold emphasis added):

\begin{quote}
    \textit{"If the task of the display is to serve as a looking-glass into the mathematical wonderland constructed in computer memory, \textbf{it should serve as many senses as possible}. [...] The ultimate display would, of course, be \textbf{a room within which the computer can control the existence of matter}. A chair displayed in such a room would be good enough to \textbf{sit in}."}
\end{quote}

This pioneering vision implies that a true XR experience is not merely about seeing a digital world, but rather reaches its full potential through \textbf{physically experiencing a holistic environment with rich physical properties}.
Haptics, the sense of touch, serves as the primary modality for perceiving this physical layer. Due to its crucial role, haptics research has pursued techniques and devices to artificially reproduce various physical properties of objects in interactive experiences~\cite{culbertson2018haptics}, such as vibration~\cite{israr_tactile_2011}, texture~\cite{bau_teslatouch_2010}, compliance (i.e., the relationship between applied force and surface deformation~\cite{bergmann_tiest_cues_2009})~\cite{lee_torc_2019}, temperature~\cite{ranasinghe_ambiotherm_2017}, and weight~\cite{choi_grabity_2017}. 
Because real-world objects combine a broad range of physical properties, realistic XR experiences ultimately require haptic feedback capable of conveying this variety. In this dissertation, \textit{haptic richness} broadly refers to the breadth of haptic cues available in XR experiences. Accordingly, I use \textit{haptically rich} and \textit{haptically limited} as relative terms for experiences offering broader and narrower ranges of haptic cues, respectively.

Realizing this "Ultimate Display" vision for haptics has faced fundamental \textit{scalability} issues in supporting haptics for diverse physical and virtual objects across XR environments and representing their varied and nuanced physical properties, as I detail in the next section.
While prior research has successfully reproduced physical properties of individual objects using specialized devices, scaling these approaches toward both scene-wide coverage and richer haptic feedback via unobtrusive interfaces remains a challenge.
Consequently, as illustrated in Figure~\ref{fig:intro_vision}, current XR experiences are spatially localized to specific objects and haptically limited by encumbering or limited-cue hardware. This dissertation envisions a shift toward a scalable haptic ecosystem, transforming these isolated interactions into a holistic medium that is both spatially distributed and haptically rich.

\section{Modality Scalability of XR Haptics}
\begin{figure*}[t]
 \includegraphics[width=\linewidth]{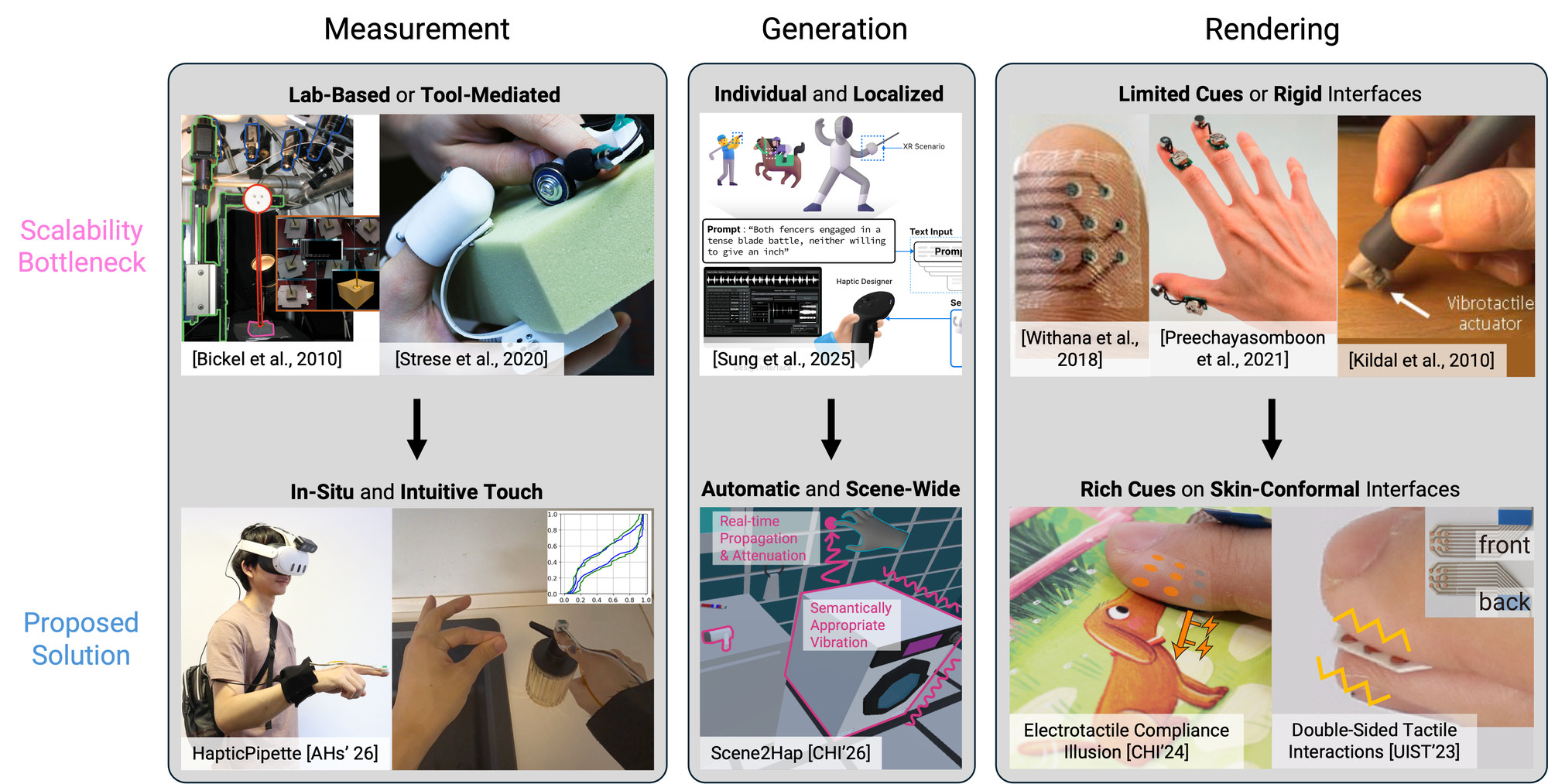}
 \caption{Current XR haptic experiences are constrained by three scalability bottlenecks (top row). This dissertation addresses these bottlenecks by contributing to shifting the paradigms as follows: (1) Measurement: from lab-based or tool-mediated setups to in-situ acquisition using intuitive finger-based interactions; (2) Generation: from individual, localized authoring to automatic, scene-wide authoring; and (3) Rendering: from rigid or limited-cue hardware to skin-conformal interfaces supporting rich, high-resolution haptic cues.}
 \label{fig:intro_bottleneck}
\end{figure*}

In the broad context of computing, Bondi characterized \textbf{Scalability} as the capacity of a system to \textit{"accommodate an increasing number of elements or objects, to process growing volumes of work gracefully"}~\cite{bondi2000characteristics}. Crucially, he noted that a system is considered \textit{unscalable} if \textit{"the additional cost of coping with a given increase in traffic or size is excessive, or ... it cannot cope at this increased level at all."}~\cite{bondi2000characteristics}.
In the XR domain, Memmesheimer and Ebert~\cite{memmesheimer2022scalable} proposed the framework of \textit{"Scalable XR"} as an ecosystem that allows seamless transitions along three key dimensions: devices (switching between handheld and head-mounted displays (HMDs)), virtuality (scaling from AR overlays to fully immersive VR), and user counts (expanding from single-user to multi-user collaboration).
While this framework establishes the ultimate goal for XR experiences, realizing this \textit{Distribution Scalability}, which I define as the capacity to deploy diverse XR experiences to multiple users and collaborators, fundamentally relies on the scalability of the sensory layer that enables users to physically experience XR environments. I refer to this as \textit{Modality Scalability}, which I define as the capability to efficiently support diverse sensory information within a specific modality.

To discuss this modality scalability for XR experiences, I decompose the essential pipeline of any sensory modality into three core phases: 
(1) \textbf{Measurement}: capturing real-world object properties as a reference for XR objects' features,
(2) \textbf{Generation}: populating the XR environment with appropriate sensory information, and
(3) \textbf{Rendering}: physically presenting the sensations of XR environments to the users.
These three phases constitute the fundamental pillars of XR sensory interaction to bridge the physical and digital worlds: properties must be first digitized from reality (Measurement), efficiently integrated into the virtual scene (Generation), and finally converted back into physical stimuli for the user (Rendering).
Crucially, a bottleneck in any of these interdependent phases compromises the entire experience: poor measurement results in a lack of accurate ground-truth data to authentically reproduce real-world physical properties, poor generation hinders populating XR environments with physical characteristics, and poor rendering fails to deliver the physical sensation.

For audiovisual modalities, this end-to-end modality scalability can be considered largely established. 
\textit{Measurement} is handled by ubiquitous mobile sensors (e.g., cameras, microphones) that have fueled massive datasets collected from diverse real-world settings. 
\textit{Generation} is supported by comprehensive software ecosystems (e.g., game engines) and recent generative models~\cite{rombach2022high,liu_audioldm_2023-1} capable of synthesizing realistic outputs from text prompts, creating even entire environments~\cite{hollein2023text2room}. 
Finally, \textit{Rendering} is achieved through standardized consumer hardware (e.g., smartphones, earphones) that broadly covers the perceptual bandwidth of human vision and hearing, ensuring high-fidelity presentation anywhere. 
This maturity in modality scalability across all three phases allows the focus in audiovisual modalities to shift towards their distribution scalability.

In contrast, haptics currently lacks even modality scalability across all these phases and hinders the overall process of \textit{haptic design} for XR, the creation and population of haptic experiences of XR environments. As shown in the top row of Figure~\ref{fig:intro_bottleneck}, the scalability of haptic design is limited by each phase. 
\textit{Measurement} of complex physical properties, such as force-displacement responses involving macroscopic object deformation, is largely confined to bulky lab-based instrumentation (e.g., robotic arms~\cite{pai_scanning_2001} or motorized linear stages~\cite{bergmann_tiest_cues_2009}). 
However, capturing the haptic properties of real-world objects \textit{in situ} is crucial for scalable data acquisition, as objects such as living room sofas cannot easily be moved.
While portable sensors exist (e.g., silicone-based optical sensors~\cite{yuan_gelsight_2017}, finger-worn sensors~\cite{strese_haptic_2020}), they typically rely on tool-mediated form factors that obstruct natural finger use, making them incompatible with everyday environments.
Thus, these grounded or tool-mediated measurement approaches prevent efficient haptic measurement in real-world environments. 
 
Consequently, \textit{Generation} capabilities are also limited; this lack of ground-truth data makes haptic design of XR scenes difficult. While haptic authoring tools~\cite{israr_tactile_2011,schneider_tactile_2015} and only a few haptic generation models have emerged~\cite{sung_hapticgen_2025,ujitoko_vibrotactile_2018}, they also remain restricted to manual one-by-one generation for each XR object rather than a holistic XR scene.
This inefficiency leads to haptically localized XR experiences, where only a few objects in a room-scale scene are authored with haptic properties.
 
Finally, \textit{Rendering} faces a fundamental trade-off between form factor and haptic richness.
Haptic rendering interfaces have traditionally been confined to rigid hardware that encumbers natural movement (e.g., grounded shape displays~\cite{follmer2013inform}, custom handheld controllers~\cite{benko2016normaltouch}).
While wearable alternatives exist (e.g., vibrotactile motors~\cite{choi_augmenting_2020}, electrotactile feedback~\cite{withana_tacttoo_2018}), their haptic interactions are typically limited to either low-resolution cues or, conversely, only simple spatiotemporal cues.
Consequently, current methods do not yet combine unobtrusive form factors with spatially detailed rendering of complex contact cues.

Thus, to fully realize distribution scalability across devices or users, it is essential to address the modality scalability of the haptic technology itself. 
As depicted in Figure~\ref{fig:intro_bottleneck}, this dissertation aims to \textbf{transform haptics from an unscalable practice}—constrained by tool-mediated measurement, individual authoring, and rigid or limited-cue rendering devices—\textbf{into a scalable medium}. This transformation contributes to achieving haptically rich experiences through in-situ measurement, automated scene-wide generation, and delivery via unobtrusive interfaces supporting rich, high-resolution haptic cues.

\section{Scalability Bottlenecks in Haptics}
\label{sec:bottlenecks}
As depicted in Figure~\ref{fig:intro_bottleneck}, the modality scalability of XR haptics is currently hindered by three interconnected bottlenecks: measurement, generation, and rendering.

\subsection{Measurement Bottleneck: Mobility and Interaction Barriers to In-Situ Capture}
\label{sec:bottleneck_measurement}
Rich XR haptic experiences rely on reproducing distinctive physical properties of real-world objects, such as vibration, texture, and compliance. 
Crucially, acquiring this data requires in-situ measurement since many real-world entities are hard to transport to a laboratory setting, ranging from immovable architectural structures (e.g., walls, tiled floors) to heavy furnishings (e.g., counters, sofas).

However, we lack the tools to scale the measurement of these properties in real-world environments due to barriers to both hardware mobility and interaction simplicity. 
First, unlike visual data that can be captured passively, acquiring physical properties generally requires active contact and precise recording.
To illustrate this challenge, I focus on \textit{compliance} here, a fundamental property in determining perceived softness~\cite{xu_elasticity-curvature_2021}, which is physically expressed as the \textit{force-displacement response}, the relationship between the force applied to a surface and its resulting displacement~\cite{bergmann_tiest_cues_2009,kim_haptic_2013}.
Accurately measuring such dynamic physical deformation typically requires bulky, grounded instrumentation (e.g., robotic arms~\cite{pai_scanning_2001}).
While portable alternatives exist~\cite{strese_haptic_2020, yuan_gelsight_2017}, they typically rely on detecting local surface deformation, failing to capture the macroscopic force-displacement behavior of objects under strong finger pressure.
Second, current setups are tool-mediated and lack intuitive capture interactions. Unlike the direct-touch interaction of smartphones, haptic measurement devices rely on encumbering, specialized hardware (e.g., grounded probes~\cite{bickel_design_2010}, handheld sensors~\cite{yuan_gelsight_2017}, bulky finger-worn sensors~\cite{strese_haptic_2020}) that obstructs the user's familiar finger use in everyday environments.
This incompatibility requires users to adopt specialized measurement procedures rather than familiar interactions, hindering scalable data collection seen in audiovisual domains.

These restrictions limit the in-situ capture of the haptic properties in real-world environments, constraining both the direct acquisition of ground-truth data for specific XR objects and the accumulation of large-scale datasets required to train machine learning (ML) models that infer physical characteristics of XR objects.
Consequently, the lack of scalable measurement tools remains the primary bottleneck for designing diverse, physically grounded XR environments.

\subsection{Generation Bottleneck: Complexity of Scene-Level Haptic Authoring}
\label{sec:bottleneck_generation}
Even if the physical data is acquired, constructing XR environments using it remains a challenge.
We lack the methodology to scale the haptic design of a large XR scene containing many objects.
Conventional GUI-based haptic authoring tools~\cite{schneider_tactile_2015,israr_tactile_2011} require users to meticulously define low-level parameters (e.g., amplitude, frequency) for each individual object. 
While this allows for precise control, designing haptic characteristics for each virtual object requires extensive manual effort.
To address this, recent research has explored ML-based approaches to automatically synthesize haptic signals, ranging from specialized generative models trained for haptics~\cite{ujitoko_vibrotactile_2018,sung_hapticgen_2025} to general-purpose large language models (LLMs)~\cite{nakayama_method_2024}.

Unfortunately, even these ML-based approaches typically generate haptic signals for individual objects in isolation and do not address two essential aspects of scene-level haptic experiences.
First, they fail to leverage the diverse semantic states of objects in interactive XR scenes; for instance, a pot should remain silent in a cupboard but could vibrate if heated on a stove.
Second, they neglect the various spatial relationships between objects that dictate feedback propagation; for example, the perceived vibration from a smartphone on a table depends on the user's real-time touch location on the table and the table's material properties (e.g., attenuation on leather vs. glass).

Consequently, current haptic authoring workflows remain unscalable for large XR scenes, as they cannot automatically generate haptic feedback that adapts to the semantic and spatial complexity of these scenes.

\subsection{Rendering Bottleneck: Trade-off between Form Factor and Haptic Richness}
\label{sec:bottleneck_rendering}
Even with an XR scene authored with rich haptic characteristics, the final user experience is constrained by the rendering interface.
To match modern hand-tracking and visually realistic XR, haptic interfaces must remain \textit{unobtrusive} to preserve natural hand dexterity while providing sufficient \textit{haptic richness} to realistically represent the virtual objects.
Crucially, spatial resolution underpins this richness. Because physical objects are defined by their geometry, their diverse haptic properties (e.g., compliance or texture) must be rendered in strict spatial alignment with these shapes for realistic XR experiences.

Unfortunately, current technologies face a fundamental trade-off between the form factor and haptic richness required for authentic XR.
While conventional \textit{mechanical displays} (e.g., pin arrays~\cite{iwata2001project,yoshida_pocopo_2020}) excel at rendering force-based properties with shapes, their inherently bulky actuation mechanisms make them difficult to deploy as mobile devices compatible with natural XR hand interactions.
Commonly used \textit{vibrotactile motors} are relatively compact but struggle to render shapes due to the inherent vibration propagation on the skin. 
Emerging \textit{brain stimulation} approaches, such as Haptic Source-effector~\cite{tanaka2024haptic}, pioneer full-body haptic stimulation without covering body parts but currently lack fine-grained spatial resolution.
Finally, while ultra-thin \textit{electrotactile} technologies~\cite{withana_tacttoo_2018} and recent \textit{dielectric elastomer actuators}~\cite{youn2025skin} have achieved high spatial resolution in skin-conformal (i.e., thin and flexibly adherent to the user's skin) form factors, their interaction is largely limited to spatiotemporal stimuli. 
Consequently, current methods do not yet support high-resolution tactile cues for complex contact properties and interactions, such as compliance and grasping, on unobtrusive interfaces.

To resolve this trade-off, I argue that the key is to expand the haptic rendering capabilities of skin-conformal haptic interfaces, while preserving their form factor.
Because these interfaces have already achieved the high spatial resolution required for geometric alignment while keeping the user's mobility and dexterity, they provide an ideal foundation for rendering other haptic properties.
This direction aims to advance the rendering capabilities of skin-conformal interfaces beyond simple spatiotemporal stimuli by delivering rich haptic cues within a single, unencumbering form.

\section{Thesis Contribution}
To address these scalability bottlenecks, this thesis proposes three corresponding approaches, as illustrated in Figure~\ref{fig:intro_bottleneck}. 
It is important to note that haptics encompasses a broad spectrum of submodalities, ranging from cutaneous sensations (e.g., texture, vibration) felt in skin mechanoreceptors to kinesthetic sensations (e.g., force, weight) felt in muscles and joints~\cite{lederman1987hand}.
Given this complexity, addressing all dimensions simultaneously is challenging. 

Therefore, this dissertation strategically targets a representative haptic challenge within each bottleneck to establish a foundation for future comprehensive research.
For Measurement Bottleneck, I focus on \textit{compliance}, as capturing such complex object responses necessitates active physical interaction and precise recording, making in-situ acquisition technically challenging in uninstrumented environments.
For Generation Bottleneck, I focus on \textit{temporal vibrotactile patterns}. In the context of room-scale XR where the generation bottleneck is most acute, vibration remains the most common and deployable form of haptic feedback for consumer XR controllers with vibration motors, making its automated generation essential for immediate scalability.
For Rendering Bottleneck, I focus on extending the capabilities of skin-conformal interfaces through \textit{high-resolution tactile cues for compliance and grasping}. 
These complex contact sensations are fundamental haptic properties, but are currently difficult to render without bulky hardware.
Realizing them in an unobtrusive form factor takes concrete steps toward addressing the core trade-off between form factor and haptic richness, extending the capabilities of skin-conformal interfaces beyond simple spatiotemporal feedback.

The following sections (\ref{sec:contribution_measurement}--~\ref{sec:contribution_rendering}) address the bottlenecks defined in Sections~\ref{sec:bottleneck_measurement}--~\ref{sec:bottleneck_rendering}, respectively.

\subsection{In-Situ Measurement of Physical Properties via Intuitive Touch Interactions}
\label{sec:contribution_measurement}
To address the \textit{measurement bottleneck} caused by limited access to real-world data, I introduce \textbf{HapticPipette}~\cite{jingu2026hapticpipette}, a technique to enable in-situ capture of object compliance with a fully wearable interface and its immediate application to virtual objects within real-time XR experiences.
Technically, this system uses a newly proposed \textit{egocentric force-displacement measurement} that combines an egocentric camera to record object deformation with a finger-attached capacitive force sensor to measure the force applied by the finger. Crucially, this thin (0.30 mm), skin-conformal form factor resolves the issue of \textit{tool-mediated} interaction described in Section~\ref{sec:bottleneck_measurement}: unlike rigid probes, it allows users to measure physical properties through direct touch using rapid and familiar finger interactions.
This ensures that the capture interaction remains compatible with the natural manipulation of other everyday objects and eliminates the need for expert-operated protocols typically required for conventional measurement tools.
User studies confirm that the proposed interaction accurately captures the force-displacement profiles of diverse real-world soft objects and that users find it easy to learn and perform in HapticPipette.

By unlocking data acquisition beyond the lab, this contribution directly addresses the \textit{measurement bottleneck} in Section~\ref{sec:bottleneck_measurement}, enabling both direct authoring of specific XR objects and, potentially, the efficient creation of large-scale real-world haptic datasets.

\subsection{Automatic Generation of Scene-Wide Haptics}
\label{sec:contribution_generation}
With in-situ haptic capture established, the next logical step is efficiently populating complex XR environments based on the accumulated haptic data.
To resolve the \textit{generation bottleneck} in Section~\ref{sec:bottleneck_generation}, I propose \textbf{Scene2Hap}~\cite{jingu2026scene2hap}, an LLM-centered system that automatically designs object-level vibrotactile feedback for full VR scenes based on their semantic attributes and physical context.
In contrast to previous ML-based approaches that rely on manual prompts or isolated object mappings without spatial awareness, Scene2Hap introduces an architecture that combines \textit{LLM-based haptic inference} with \textit{physics-inspired haptic rendering}.
First, only when a VR scene is first launched, it drives a sequence of chained LLM components (Scene Analyzer, Object Analyzer, Material Property Estimator, and Vibration Describer) using automatically extracted multimodal scene data to infer each object's semantics (e.g., object category, usage), vibratory behavior (i.e., whether and how it vibrates), and material properties (e.g., density).
Second, during runtime, it continuously updates a real-time contact graph to identify spatial relationships between virtual objects (e.g., contact state, distance). By applying a simplified yet physically grounded propagation model based on the LLM-inferred material properties, it calculates an attenuation ratio to dynamically simulate how vibration travels through the scene.
Finally, it modulates vibrotactile feedback in real time based on the user's contact location, delivered via vibrotactile actuators attached to the VR controllers.
User studies confirm that it successfully estimates the vibration-related semantics and physical context of VR scenes and produces realistic vibrotactile signals.

This architecture establishes a new direction for scalable haptic design that directly addresses the \textit{generation bottleneck} in Section~\ref{sec:bottleneck_generation}: a "fully automated" haptic authoring paradigm in which the system automatically parses scene data to deliver scene-scale, real-time XR haptic experiences regardless of scene complexity.


\subsection{Expanding Haptic Richness in Skin-Conformal Interfaces}
\label{sec:contribution_rendering}
To fully realize the potential of these generated haptic scenes, the final component is an unobtrusive haptic rendering interface that can represent diverse objects within mobile XR experiences.
To address the \textit{rendering bottleneck} described in Section~\ref{sec:bottleneck_rendering}, this dissertation adopts electrotactile stimulation as the foundational rendering technology, as it offers a uniquely viable pathway for extending haptic rendering capabilities of skin-conformal interfaces.
While covering the full range of haptic cues, including kinesthetic force sensations, remains a significant challenge for thin, wearable interfaces, this dissertation focuses on expanding richness through cutaneous cues.
Building upon these inherent hardware advantages, this dissertation aims to advance skin-conformal interfaces beyond simple spatiotemporal feedback while retaining their high spatial resolution.
Specifically, I focus on enabling high-resolution tactile cues for \textit{compliance} and \textit{grasping}. 
I prioritize them because these complex contact sensations play fundamental roles in perceiving an object's physical characteristics and in manipulating objects with the hands~\cite{lederman1987hand}.
I aim to enhance these sensations in XR with minimal augmentation of the same thin electrotactile form factor, such as integrating a flexible pressure sensor or back-facing electrodes, without compromising its skin-conformal nature.

\begin{itemize}
    \item \textbf{Electrotactile Compliance Illusion for Rendering Compliance in Different Shapes}~\cite{jingu_shaping_2024}:
    Real-world soft objects possess diverse spatial geometries, ranging from sharp edges to flat surfaces.
    However, current compliance rendering approaches fail to render compliance in various shapes within a mobile form factor.
    Mechanical actuators~\cite{srinivasan_tactual_1995} are too bulky for wearable use.
    While foundational vibrotactile illusion approaches~\cite{kildal_3d-press_2010} enabled rendering compliance without bulky mechanical actuators, their rendering is limited to global sensations without shape details.
    Even prior electrotactile attempts~\cite{takei_presentation_2015}, while utilizing thin films, were not implemented as wearable interfaces and were limited to rendering global softness rather than specific shape details.
    To overcome this, I propose a technique that renders high-resolution compliance with specific shapes. It introduces a new \textit{grain-based electrotactile compliance illusion}, adapting the concept of inducing compliance via force-dependent vibrotactile stimulation~\cite{kildal_3d-press_2010} to spatially distributed arrays. By integrating a flexible electrode array with a force-sensitive resistor, the system triggers spatially programmable electrotactile grains synchronously with input pressure, evoking the sensation of pressing a shaped, compliant object.
    This method enables the expression of soft XR objects with diverse shapes in a skin-conformal device. 
    User studies verify that this approach can render compliance in specific shapes with adjustable levels of perceived compliance.

    \item \textbf{Double-Sided Tactile Interactions with High-Resolution, Co-Located Tactile Feedback for Pinching Fingers}~\cite{jingu_double-sided_2023}: 
    Grasping and pinching real-world objects elicit various high-resolution spatial patterns across the fingerpads. 
    Rigid exoskeletons~\cite{choi_wolverine_2016} and handheld controllers~\cite{choi_claw_2018} physically hinder natural dexterity.
    Conversely, unobtrusive finger-worn vibrotactile actuators~\cite{lee_rich_2016,preechayasomboon_haplets_2021} suffer from low spatial resolution due to inherent vibration propagation through the finger, making it impossible to render distinct spatial patterns on opposing fingerpads during pinching.
    Even prior electrotactile attempts~\cite{nakayama_pilot_2022,nakayama_presenting_2022}, while having a potential for high-resolution feedback for pinching fingers, focused on rendering global vertical pseudo-forces via thick, rigid plates, leaving detailed spatial grasping patterns unexplored.
    To enhance spatial rendering in grasping interactions, I propose a technique that provides spatiotemporal haptic feedback between two pinching fingerpads using a single finger-worn interface with two back-to-back electrode arrays. 
    While equipping separate ultra-thin interfaces (e.g., Tacttoo~\cite{withana_tacttoo_2018}) on each finger is theoretically possible, this unified configuration guarantees spatial alignment at the pinch point, enabling the effective control of co-located yet different double-sided stimuli.
    It renders spatiotemporal cues to represent a virtual object (e.g., rotation) or to enhance UI operation (e.g., pop-up) in XR grasping interactions, which are difficult for conventional grasping devices.
    User studies show that this approach can provide diverse spatiotemporal feedback for grasping, ranging from static contact to dynamic motion between pinching fingers.
\end{itemize}

These interfaces offer a practical approach to the \textit{rendering bottleneck} in Section~\ref{sec:bottleneck_rendering}, demonstrating the feasibility of expanding haptic richness through high-resolution tactile cues for compliance and grasping within a consistent conformal form factor. It could pave the way for a future unified, skin-conformal interface with broader haptic rendering capabilities.

\subsection{Integrated Vision: Towards a Scalable Haptic Medium}
Collectively, these contributions establish the foundation for achieving scalable XR haptics.
By seamlessly linking \textit{in-situ, intuitive acquisition of physical properties} (Chapter~\ref{chapter_hapticpipette}) and \textit{automatic generation of scene-wide haptics} (Chapter~\ref{chapter_scene2hap}) with \textit{rich, high-resolution haptic rendering on skin-conformal interfaces} (Chapters~\ref{chapter_shaping_compliance} \& \ref{chapter_double-sided}), this dissertation contributes to advancing haptics from an \textit{unscalable practice}-resulting in spatially localized and haptically limited interactions- toward a \textit{scalable medium} that enables spatially distributed and haptically rich experiences.
This transition enables future XR users to efficiently design and physically experience holistic XR environments with rich haptic sensations, advancing the "Ultimate Display" vision for haptics.

\subsection{Thesis Scope}
To demonstrate the feasibility of these scalable approaches, the scope of this dissertation is primarily defined by cutaneous sensations, acting as a representative testbed for the broader haptic modalities.
Future work could extend this to kinesthetic feedback.
Within this cutaneous scope, the system is validated through two complementary tactile feedback methods.
While electrotactile stimulation (Chapters~\ref{chapter_shaping_compliance} \& ~\ref{chapter_double-sided}) offers high-resolution feedback, it involves inherent trade-offs, such as sensitivity to skin impedance and the need for per-user calibration.
This is balanced by the vibrotactile stimulation used in Scene2Hap (Chapter~\ref{chapter_scene2hap}), which, despite lower resolution, provides robust and calibration-free feedback.
By integrating these specific feedback methods, this work ensures the fidelity and robustness required to prove the concept of scalable XR haptic experiences.

\section{Document Structure}
In the remainder of this thesis, I first introduce the landscape of related work in XR and haptics (Chapter 2). 
In the following chapters, I explain my approach for each scalability bottleneck, including in-situ haptic measurement via intuitive touch interactions against the measurement bottleneck (Chapter 3), automatic generation of scene-wide haptics against the generation bottleneck (Chapter 4), and skin-conformal haptic interfaces supporting high-resolution tactile cues for compliance and grasping against the rendering bottleneck (Chapters 5 and 6).
Finally, in Chapter 7, I summarize the contributions of my thesis and propose several key directions for future work to further scale up XR haptic experiences.

\chapter{Related Work}
To clarify the technical challenges addressed in this dissertation, this chapter provides an overview of the state-of-the-art research in XR and haptics, specifically focusing on haptic measurement, generation, and rendering within the context of haptic design, the domains where this dissertation's contributions are situated.

I begin by introducing \textit{Extended Reality (XR)} (Section~\ref{sec:related_xr}), a technological foundation for this dissertation that delivers artificial multisensory information within immersive experiences. 
Its subsection also establishes the role of haptics in XR, covering humans' haptic perception mechanisms and an overview of rendering interfaces.
Next, I examine \textit{Haptic Design} (Section~\ref{sec:related_design}) to identify the overarching challenges in creating haptic content, especially for XR environments. This highlights the limitations of current tools in realizing scalable, holistic XR scenes with rich haptic modalities, thereby motivating the need to address the three scalability bottlenecks in XR haptics outlined in Section~\ref{sec:bottlenecks} (measurement, generation, and rendering), which are surveyed in the subsequent sections. 
To address the need for ground-truth haptic data to conduct authentic haptic design, I discuss \textit{Haptic Measurement} (Section~\ref{sec:related_measurement}). This section reviews a broad range of methods for capturing real-world object properties, ranging from high-precision laboratory setups to emerging mobile techniques for in-situ data acquisition.
I then explore \textit{Haptic Generation} (Section~\ref{sec:related_generation}), analyzing methods for synthesizing haptic signals and modeling their spatial propagation across virtual environments, thereby bridging the gap between scalable haptic design and measured physical data.
Following the preceding data pipeline, I review \textit{Haptic Rendering} (Section~\ref{sec:related_rendering}) with specific focus on \textit{Electrotactile Stimulation} as a key rendering technique in this dissertation. I then discuss two primary haptic domains in which to apply this technology: rendering approaches for \textit{Compliance} and \textit{Grasping and Pinching}.
Finally, I conclude with a \textit{Summary} (Section~\ref{sec:related_summary}) that outlines the key findings to define the three critical bottlenecks (Measurement, Generation, and Rendering) this dissertation aims to resolve to achieve scalable XR haptics.

\section{Extended Reality (XR)}
\label{sec:related_xr}
XR is an umbrella term encompassing VR, AR, and MR, representing a spectrum of immersive technologies that merge physical and digital worlds. This concept is often framed within the "Reality-Virtuality Continuum" proposed by Milgram and Kishino~\cite{milgram_taxonomy_1994}, which describes the span between a completely real environment and a completely virtual one. 
While this dissertation addresses haptics within the overarching framework of XR, each chapter targets a specific domain along the reality-virtuality continuum to address its unique requirements. 
Consequently, Chapter~\ref{chapter_hapticpipette} and~\ref{chapter_shaping_compliance} focus on MR, while Chapters~\ref{chapter_scene2hap} and~\ref{chapter_double-sided} primarily utilize VR environments.

The vision of XR traces back to early multi-sensory systems like Sensorama~\cite{heilig1962sensorama}, a mechanical simulator that pioneered immersive experiences integrating visuals, sounds, vibrations, and smells. This idea was further elaborated by Ivan Sutherland's impactful "The Ultimate Display"~\cite{sutherland_ultimate_1965}, which proposed a computer-generated interface that could simulate a virtual environment so convincingly that the user would not be able to distinguish it from the real world.
Over the past decades, significant advancements in display technology have brought audiovisual interactions in XR to a level of maturity suitable for mass adoption. 
Modern commercial HMDs now offer high-resolution rendering, photorealistic graphics, and spatial audio that satisfy the visual and auditory modalities required for immersion~\cite{slater2009place}. 
However, despite these audiovisual successes, the interaction remains incomplete without the sense of touch. As the audiovisual fidelity of XR environments increases, the lack of haptic feedback creates a sensory mismatch where users see and hear objects realistically but cannot feel them. Consequently, haptics has become a critical research frontier to bridge this gap.

\subsection{Haptics in XR}
Haptics refers to the science and technology related to the sense of touch. In the context of XR, haptic feedback is essential for enhancing the user's sense of presence, manipulating virtual objects, and confirming UI interactions~\cite{srinivasan1997haptics,culbertson_haptics_2018}. 
Physiologically, the human sense of touch is broadly categorized into two subsystems: \textit{kinesthetic} and \textit{cutaneous} sensations~\cite{lederman2009haptic}. Kinesthetic sensation involves the sensing of limb position and movement through receptors in muscles, tendons, and joints. Cutaneous sensation (tactile) involves the sensing of surface properties such as texture, temperature, and vibration through mechanoreceptors in the skin.

Specifically, the glabrous skin of the human hand contains four types of mechanoreceptors related to cutaneous sensations, each tuned to different aspects of mechanical stimuli:  Merkel cell disks (SA1) for static pressure; Meissner corpuscles (FA1) for low-frequency vibration; Pacinian corpuscles (FA2) for high-frequency vibration; and Ruffini endings (SA2) for skin stretch~\cite{johnson2001roles, johansson2009coding}. Understanding and selectively stimulating these receptors is fundamental to designing effective haptic interfaces.
Beyond the biological level of receptors, haptic perception of physical objects is inherently multidimensional, composed of distinct material and geometric properties such as texture, hardness, temperature, and weight.
Consequently, haptic rendering is not a monolithic task but a collection of specialized techniques targeting these specific submodalities. For instance, researchers have developed distinct haptic devices for rendering fine textures~\cite{romano_creating_2012}, stiffness and compliance~\cite{srinivasan_tactual_1995, kildal_3d-press_2010}, thermal sensations~\cite{peiris2017thermovr,brooks2020trigeminal}, and displaying weight or forces~\cite{rekimoto_traxion_2013,amemiya_lead-me_2008,choi_grabity_2017,je2019aero}.

The history of haptic devices in XR began with grounded, desktop-based devices originally developed for teleoperation and robotics. The PHANToM interface~\cite{massie_phantom_1994} pioneered high-fidelity force feedback, enabling users to perceive the geometry and surface properties of virtual objects through a stylus. 
While these grounded devices provide precise kinesthetic cues, their limited workspace and bulky form factors constrain the user's mobility. With the evolution of consumer XR, research has increasingly shifted towards wearable and handheld haptic devices that prioritize mobility~\cite{pacchierotti_wearable_2017}. 
Throughout this transition, a diverse array of haptic rendering modalities has emerged, ranging from mechanical contact-based methods (e.g., vibrotactile actuators~\cite{israr_tactile_2011}, electroosmotic pumps~\cite{shultz2023flat,shen_fluid_2023}, pneumatic actuators~\cite{harrison2009providing}) to neural stimulation (e.g., electrotactile interfaces~\cite{kajimoto_electro-tactile_2004}, electrical muscle stimulation~\cite{tamaki_possessedhand_2011,lopes_muscle-propelled_2013}, magnetic stimulation~\cite{tanaka2023interactive,tanaka2024haptic}), and even mid-air haptic displays (e.g., mid-air ultrasound~\cite{iwamoto_non-contact_2008,carter_ultrahaptics_2013}, air vortices~\cite{sodhi2013aireal}).
Among these extensive methodologies, Section~\ref{sec:related_rendering} reviews representative approaches, discussing their form factors and haptic richness, with a specific focus on spatial resolution.

\section{Haptic Design for XR Environments}
\label{sec:related_design}
Despite its importance, designing haptic attributes for XR experiences is a very complex task due to the need for extensive knowledge of haptic hardware, software algorithms, and human perception~\cite{schneider_haptic_2017,seifi_how_2020,kim_defining_2020}.
Various GUI-based haptic design tools have been proposed to make haptic design easier. They provide rich functions for the XR haptic designers, such as creating a new haptic signal from low-level parameters (e.g., defining spatiotemporal motions~\cite{israr_tactile_2011,schneider_tactile_2015,seifi_feellustrator_2023}, configuring signal parameters~\cite{dong_development_2015,mukashev_tacttongue_2023,van_oosterhout_facilitating_2020}), editing existing haptic signals~\cite{schneider_feelcraft_2015,john_adaptics_2024}, triggering a haptic signal in response to media events (e.g., game or movie states)~\cite{schneider_feelcraft_2015}, translating audio content into vibrotactile patterns (e.g., perception-level translation~\cite{lee_real-time_2013}, frequency shifting~\cite{okazaki_effect_2015}, pitch matching~\cite{kim_sound--touch_2024}, or audio-to-vibrotactile generative models trained with human ratings~\cite{li2026sound2hap}), and building a semantic library that maps linguistic and perceptual attributes to specific haptic patterns~\cite{israr_feel_2014,seifi_vibviz_2015}. 
For further rapid prototyping of haptic signals for XR scenes, in-situ XR haptic design methods based on designer-defined cues have also been proposed. These allow for designing and testing haptic signals directly in an XR scene, such as designing temporal signals for a hand-held haptic feedback device through the designer's vocalization~\cite{degraen_weirding_2021} and designing spatiotemporal haptic signals for the whole hand based on the designer's spatial input and the hand's posture~\cite{sung_hapticpilot_2024}.

Beyond explicit specification by haptic designers themselves, data-driven approaches have been explored to automate the haptic design process. One established method is to directly capture the haptic properties of real-world objects to author virtual objects, such as recording surface textures using accelerometers~\cite{culbertson_importance_2017,kuchenbecker_haptography_2011} or measuring compliance via indentation~\cite{pai_scanning_2001,kim_realitybrush_2021}. More recently, generative ML models have been proposed to synthesize haptic signals from multimodal inputs, ranging from generating vibration signals using custom generative models~\cite{ujitoko_vibrotactile_2018,sung_hapticgen_2025,li2026sound2hap} to leveraging existing LLMs that translate text prompts into spatiotemporal patterns~\cite{nakayama_method_2024,stroinski_text--haptics_2024}.

While these data-driven approaches have made haptic design more accessible, they still predominantly focus on individual authoring for each object in XR scenes and often suffer from the lack of ground-truth physical data.
Moreover, even if high-fidelity haptic signals are designed, delivering them via unobtrusive rendering interfaces in XR remains difficult due to the fundamental trade-off between form factor and haptic richness.
Consequently, designing rich haptic sensations for an entire XR environment at scale remains a challenge. I identify three major bottlenecks that currently constrain this scalability, which I discuss in the following sections.

\section{Haptic Measurement of Real-World Objects}
\label{sec:related_measurement}
To author haptic properties of XR objects, some research works have aimed to directly capture the haptic characteristics of real-world objects. This idea has been investigated for several properties, such as surface textures recorded using accelerometers~\cite{culbertson_importance_2017,kuchenbecker_haptography_2011},  microphones~\cite{takeuchi_haptic_2012}, silicone-based optical sensors~\cite{degraen_capturing_2021,yuan_gelsight_2017}, or robotic scanning~\cite{pai_scanning_2001}; linear force-displacement response measured via robotic~\cite{pai_scanning_2001}, handheld~\cite{kim_realitybrush_2021} or wearable~\cite{strese_haptic_2020} indentation; friction and tapping transients derived from force and acceleration data~\cite{culbertson_importance_2017}; and vibration via contact microphones~\cite{minamizawa_techtile_2012}.

However, whether relying on grounded equipment, portable probes, or rigid wearable indenters, these approaches rely on tool-mediated form factors that physically obstruct the fingerpad.
This obstruction prevents natural, direct-touch interactions, forcing users to adopt specialized measurement procedures rather than the familiar handling required for intuitive data collection.
Consequently, they fail to support the in-situ, accurate capture of complex physical properties via a fully ungrounded, unobtrusive setup.
This hardware limitation constitutes a primary \textit{measurement bottleneck}, preventing the practical, scalable collection of real-world haptic data required to author the haptic characteristics of realistic, extensive XR environments.

This dissertation tackles this bottleneck by specifically targeting the in-situ measurement of force-displacement responses that define object compliance, a key factor for realistic sensation and manipulation in XR, yet a particularly challenging property to capture without grounded equipment.

\subsection{Approaches to Force-Displacement Measurement}
A force-displacement curve is the non-linear relationship of the surface's displacement to the force applied to the surface~\cite{bergmann_tiest_cues_2009}.
It is one of the fundamental haptic characteristics of an object and one of the primary factors of softness sensation~\cite{xu_elasticity-curvature_2021}.

A real-world object has a characteristic non-linear force-displacement curve that depends on its haptic features. This can be linear, convex, concave, or a mixture of multiple functions~\cite{bickel_design_2010,kim_haptic_2013,kim_hapthimble_2016}. These various non-linear force-displacement curves provide realistic and distinctive compliance characteristics of various surfaces and materials~\cite{kim_haptic_2013,strohmeier_barefoot_2020}. Notably, the shape of the curve can be different for pressing and releasing cycles due to hysteresis. These unique and non-linear behaviors make it difficult for the user to design a force-displacement response from scratch, leading to a demand for directly measuring a force-displacement response from a real-world object.

Traditionally, the force-displacement measurement has been conducted with a grounded setup comprising a force sensor and a probe that records the applied force and resulting displacement when an object is compressed, utilizing setups such as robotic arms~\cite{pai_scanning_2001,lang_acquisition_2002,sabique_data_2024,schoner_measurement-based_2004}, motorized linear stages~\cite{roham_design_2007,bergmann_tiest_cues_2009}, or custom-built benchtop apparatus~\cite{bickel_capture_2009,liao_button_2020}.
Most notably, Bickel et al.~\cite{bickel_design_2010} established an automated process for precisely capturing the nonlinear force-displacement relationships of deformable materials using a robotic arm equipped with a force-torque sensor probe and cameras to track object deformation.
While these setups enable ultimately precise measurement of a force-displacement curve, their grounded, bulky form factor prevents users from capturing data in unconstrained, everyday environments.
To enhance mobility, researchers have proposed handheld setups for stiffness measurement.
For instance, Sul et al.~\cite{sul_portable_2017} developed a portable probe that estimates stiffness by measuring the indentation force required to trigger lateral deformation of target surfaces. 
Similarly, the toolkit by Strese et 
al.~\cite{strese_haptic_2020} captures compliance parameters with an integrated finger-worn interface by pressing a deformable surface with a 3D-printed indentation and measuring the required force with a force sensor.
However, they typically model stiffness as a linear approximation, failing to capture the complex, non-linear force-displacement curves that are essential to characterize surface materiality~\cite{strohmeier_barefoot_2020}.
Furthermore, these methods rely on detecting local surface deformation, which limits their scope to soft materials and fails to capture kinematic responses of objects with rigid surfaces (e.g., staplers, pushable switches, or soap dispensers), as these objects do not exhibit the local deformation required by such probes.
Alternatively, vision-based tactile sensors, such as GelSight~\cite{yuan_gelsight_2017}, capture high-resolution surface geometry and estimate contact forces via the deformation of an internal elastomer. 
While effective for surface texture, it cannot track global surface displacement to characterize the macroscopic force-displacement behavior of soft objects under strong finger pressure.

Building upon this body of prior work, I propose \textit{HapticPipette} in Chapter~\ref{chapter_hapticpipette}, the first system to conduct non-linear force-displacement measurements using a skin-conformal and fully wearable interface. 
Unlike rigid measurement interfaces, this unobtrusive form factor supports natural finger-based interaction, allowing users to intuitively measure object properties through touch while even seamlessly maintaining conventional finger gestures within a unified MR workflow.
This approach enables in-situ haptic data collection, directly addressing the measurement bottleneck.

\section{Haptic Generation for XR Environments}
\label{sec:related_generation}
While direct measurement captures authentic physical properties of real-world objects, it is cumbersome to measure and author every single object in an XR environment. To address this, recent haptic generation techniques aim to generate haptic feedback computationally, ranging from traditional vibration modeling using measured data~\cite{okamura_reality-based_2001} to data-driven methods that synthesize haptic signals from recorded datasets~\cite{romano_creating_2012,culbertson_one_2014,sung_hapticgen_2025}. However, as with measurement, a \textit{generation bottleneck} exists: while current tools can generate signals with individual manual inputs, they still struggle to scale this generation protocol to a large-scale XR scene with many virtual objects.
Moreover, simply assigning haptic characteristics to virtual objects in isolation fails to consider how their haptic effects dynamically propagate across objects. 

To explain this bottleneck in detail, this section outlines relevant approaches for the two distinct stages required for realistic haptic generation in XR environments: (1) synthesizing the \textit{source signal} itself, and (2) modeling its \textit{spatial propagation} through the environment for real-time XR experiences, as detailed in Sections~\ref{sec:related_generation_ml} and~\ref{sec:related_generation_propagation}, respectively.

\subsection{Machine Learning-Based Haptic Generation}
\label{sec:related_generation_ml}
To reduce the manual labor of haptic design, some recent works have proposed the automatic generation of haptic rendering signals using ML algorithms. 
Typical approaches have adopted generative adversarial networks to generate texture vibrations, specifically by translating directly from surface images or material attributes~\cite{ban_tactgan_2018,ujitoko_vibrotactile_2018,cai_gan-based_2022}, leveraging multimodal input (e.g., images, material attributes, or text prompts)~\cite{cai_multi-modal_2022,li_learning_2019,cao_vis2hap_2023}, enabling two-way cross-modal generation between surface images and texture signals~\cite{cai_visual-tactile_2021}, and fine-tuning vibrations between different materials~\cite{ujitoko_gan-based_2020}. 
Heravi et al. proposed an ML architecture to generate texture signals in real-time based on the user actions (force, speed)~\cite{heravi_development_2023}. Faruqi et al. adopted a variational autoencoder to generate physical texture designs for 3D-printed objects~\cite{faruqi_tactstyle_2025}.
Li et al. trained custom generative models to generate vibrotactile signals from audio directly based on human perceptual preferences~\cite{li2026sound2hap}.
Most notably in the context of this dissertation, HapticGen~\cite{sung_hapticgen_2025} represents the state-of-the-art as the first generative model to create vibrotactile signals from text inputs. The authors adapted an autoregressive transformer model originally used for audio~\cite{copet2023simple} and trained it on a large audio-to-haptic signal dataset of 335k audio samples. To align the output with human intent, they further fine-tuned the model using an expert-voted haptic dataset on preference ratings. 

In parallel, some very recent works started to leverage emerging LLMs to generate haptic signals from more free-form inputs, such as generating temporal vibrotactile signals from text prompts~\cite{nakayama_method_2024,lim_chathap_2025}, generating spatiotemporal tactile patterns for gesture or emotion input~\cite{ren_touched_2025,stroinski_text--haptics_2024}, and rendering appropriate thermal feedback based on a video context~\cite{nam_automatic_2024}.
Conversely, LLMs have also been employed to interpret vibration signals into a textual description~\cite{hu_hapticllama_2025,hu_hapticcap_2025}.

Although these ML and LLM-based approaches have enabled automatic haptic generation from images or text prompts, they typically operate outside the context of full XR scenes and require manual input for each object. As a result, they fail to capture how object semantics are shaped by scene context or how multiple objects interact physically. 
\textit{Scene2Hap} in Chapter~\ref{chapter_scene2hap} overcomes these issues by extracting structured, multimodal data from the XR scene and using chained LLM components to infer both semantic and physical object attributes in context, allowing for more automatic and context-aware haptic design.

\subsection{Propagation of Haptic Signals on Surfaces}
\label{sec:related_generation_propagation}

Scene-wide haptic generation requires more than assigning a vibration signal to each object independently. In physical environments, vibrations can travel from a source object to other contacted surfaces, meaning that the feedback perceived by a user depends on the source object, the user's contact location, and the physical properties of the intervening objects. Ignoring this propagation can therefore make haptic feedback feel spatially inconsistent in XR scenes.

This propagation is governed by material and structural properties, including density, elasticity, and geometry~\cite{rayleigh1885waves,jones1987surface,love1929ix,achenbach2012wave}. For example, rigid and dense materials, such as metals, generally transmit vibrations more effectively than soft or porous materials, such as rubber. While such effects have been extensively modeled in structural vibration, they have rarely been used in interactive haptic generation for XR scenes.

Scene2Hap incorporates this physical context into automatic scene-wide haptic generation. It calculates material-dependent attenuation from scene information and modulates vibrotactile feedback in real time according to the user's contact location. To keep this process computationally practical for interactive XR, Scene2Hap uses a simplified plate-based model for contacted surfaces~\cite{bycroft1956forced,timoshenko1959theory}, enabling vibration feedback to reflect not only what object is vibrating, but also how that vibration propagates through the surrounding virtual environment.

\section{Haptic Rendering}
\label{sec:related_rendering}
Once haptic signals are measured or generated, they must be physically delivered to the user. 
Unfortunately, haptic feedback faces a \textit{rendering bottleneck}, lacking an unobtrusive interface that can render diverse object characteristics (e.g., compliance or grasping cues) with high spatial resolution on unobtrusive interfaces. 
To overcome this limitation, we leverage electrotactile stimulation as a foundational technique and advance it to render a wider range of physical properties in high spatial resolution on skin-conformal interfaces.

\subsection{Electrotactile Stimulation}
Electrotactile stimulation elicits tactile sensation by applying a small amount of electrical current through skin-exposed electrodes, which directly activates sensory nerves~\cite{kajimoto_electro-tactile_2016}. The current flows from anode electrodes (high voltage) to cathode electrodes (ground). Kajimoto et al. proposed selectively stimulating three mechanoreceptors related to different tactile sensations: Merkel cell disks (SA1) for pressure, Meissner corpuscles (FA1) for low-frequency vibration, and Pacinian corpuscles (FA2) for high-frequency vibration~\cite{kajimoto_electro-tactile_2004}. Two main modes of stimulation exist: in anodic stimulation, the target electrode is the anode and other electrodes are cathodes; it stimulates FA1 and elicits an "acute vibratory" sensation. In contrast, in cathodic stimulation, the target electrode is the cathode and all other electrodes are anodes; it stimulates SA1/FA2 and elicits a "vague pressure" sensation~\cite{kajimoto_electro-tactile_2004,kajimoto_smarttouch_2004}. By stimulating multiple electrodes in order at short time intervals (several tens or hundreds of µs) through high-speed time-division scanning~\cite{kajimoto_smarttouch_2004,sato_design_2010}, the user can feel a two-dimensional tactile distribution at once.
Electrotactile electrodes can be made thin and flexible by printing conductive paths on various substrates, including coated paper~\cite{groeger_tactlets_2019, kato_double-sided_2018,jingu_lipio_2023,jingu_double-sided_2023,jingu_shaping_2024}, flexible printed circuits ~\cite{ushiyama_feetthrough_2023, mukashev_tacttongue_2023}, and silicone~\cite{yao_encoding_2022}.
Notably, Tacttoo~\cite{withana_tacttoo_2018} presented an ultra-thin ($< 35 \mu m$) finger-worn electrotactile interface, fabricated by printing conductive ink onto temporary tattoo paper.
This conformal form factor enables \textit{feel-through haptics}, allowing users to receive artificial tactile feedback while simultaneously perceiving real-world physical properties through the device.
However, their investigation of rendering techniques was limited to rendering simple 2D spatiotemporal patterns.
In this dissertation, I leverage this electrotactile technology to address two pivotal topics in haptic rendering: compliance rendering and grasping interactions. 
I prioritize them because they correspond to fundamental hand interactions for perceiving material properties and executing natural manipulation~\cite{lederman1987hand}, which are critical for immersive XR haptic experiences.
The subsequent subsections review the state-of-the-art in these domains, identifying specific limitations that our approach aims to resolve.

\subsection{Approaches to Compliance Rendering}
\label{section_related_compliance}
Compliance, the degree of displacement under applied force~\cite{bergmann_tiest_cues_2009}, is especially pivotal in determining the material perception when touching an object~\cite{srinivasan_tactual_1995,bergmann_tiest_cues_2009}.
Virtual compliance of an object is affected by both kinesthetic and tactile cues generated when the user presses it~\cite{srinivasan_tactual_1995,kildal_3d-press_2010,bergmann_tiest_cues_2009}. Various approaches have been explored to artificially reproduce compliance by modulating kinesthetic or tactile cues when the user touches the object. Kinesthetic cues have been used to provide virtual compliance by actually shifting the surface of the mechanical device in response to the applied force, such as spring mechanisms~\cite{srinivasan_tactual_1995,sinclair_capstancrunch_2019}, moving cylinders~\cite{bicchi_haptic_2000,fujita_new_2001}, pneumatic display~\cite{stanley_haptic_2013}, tilting plates~\cite{yazdian_compliance_2014}, or servo motors~\cite{choi_claw_2018}. While these approaches pioneered research on virtual compliance, they required bulky mechanical devices to create actual displacement.

Another approach is to render compliance by using tactile cues due to its predominance in compliance perception~\cite{srinivasan_tactual_1995}. Some researchers have explored rendering compliance with tactile cues, such as generating impact transients~\cite{okamura_reality-based_2001,okamura_vibration_1998,choi_augmenting_2020}, adding supplementary vibrations during grasping~\cite{park_augmenting_2020,yem_fingertip_2018}, stretching the skin~\cite{quek_augmentation_2014}, and using electroosmotic pumps~\cite{shen_fluid_2023}. 
Furthermore, pressure-based approaches to modulate haptic signals based on the pressure sensing have been investigated by regulating the contact area spread of a fabric~\cite{bianchi_design_2015,fani_w-fyd_2018,fani_modulating_2023,salazar_altering_2020} or controlling mechanical indentation~\cite{schorr_fingertip_2017,frediani_tactile_2020,chinello_three_2018}. 
While these devices have evolved into smaller or mobile interfaces, the mechanical components attached to the finger are still rigid, which could potentially limit natural finger dexterity or manipulation capabilities in XR experiences.
Marchal et al.~\cite{marchal_can_2020} and Matsubayashi et al.~\cite{matsubayashi_rendering_2021} rendered compliance with ultrasound haptics. While the hand was freed from a device, it requires the user to keep their hand in a fixed orientation above grounded ultrasonic transducers, limiting the user's movement and mobility.

Other approaches adopted pseudo-haptics~\cite{pusch_pseudo-haptics_2011} to present virtual compliance with other stimulus modalities, such as altering visual appearance~\cite{hirano_psychophysical_2011,punpongsanon_softar_2015}, integrating visual deformation with tactile feedback~\cite{choi_augmenting_2020,yem_fingertip_2018,ariza_nunez_holitouch_2022}, and auditory stimuli~\cite{avanzini_haptic-auditory_2006,canadas-quesada_improvement_2006}. However, these require constant visual or auditory attention, which can be prohibitive in certain real-world and XR experiences. Another approach, presented by Tao et al.~\cite{tao_altering_2021}, creates a softness sensation by restricting finger pad deformation with a squeezing hollow frame. While this work pioneered altering the compliance of physical objects with a fingerpad-free haptic device, their demonstrated version alters the perceived softness of real-world objects smaller than the fingerpad (e.g., small protrusions), rather than rendering compliance in different shapes on a single surface, which is essential for simulating the diverse geometries of virtual objects.

\subsubsection{Grain-Based Vibrotactile Compliance Illusion}
One of the most promising methods to render compliance in a relatively compact form factor is the grain-based vibrotactile compliance illusion~\cite{kildal_3d-press_2010}. The underlying principle for this method is to provide short mechanical vibrations (called a \textit{grain}) in response to changes in forces applied by the user. The range of sensor output is divided into discrete bins; when the level of force moves into a different bin, a vibrotactile grain is triggered. These grains make the user feel the sensation of pressing a compliant object. This approach can expressively adjust virtual compliance (e.g., elasticity, depth, roughness)~\cite{kildal_3d-press_2010,strohmeier_barefoot_2020} with off-the-shelf vibrotactile actuators and force sensors. Due to its simple mechanism, this illusion has been applied to reproduce various haptic sensations, including pressing~\cite{kim_haptic_2013,kim_hapthimble_2016,kim_hapcube_2018}, squeezing~\cite{kildal_kooboh_2012,lee_torc_2019}, bending~\cite{heo_pseudobend_2019,strohmeier_reflex_2016}, tangential movement~\cite{heo_vibrotactile_2017}, and material augmentation~\cite{strohmeier_barefoot_2020,sabnis_haptic_2023,wittchen_designing_2023}.
This approach has many control parameters regarding how to render a vibrotactile grain (amplitude, frequency, waveform, duration, etc.) and how to distribute grains on the entire sensor range (the number of grains, the function of grain distribution). In particular, it was shown that the number of grains strongly affects the magnitude and quality (e.g., depth, continuity of cues) of perceived compliance~\cite{strohmeier_barefoot_2020}. Furthermore, the function of grain distribution affects the detailed material perception (e.g., softness, naturalness) of virtual compliance. 
While this grain-based vibrotactile compliance illusion has contributed to presenting expressive virtual compliance with a relatively small device, commonly used vibrotactile actuators are still rather large and thick for direct touch interactions with fingers and incapable of rendering localized and distinct shapes.

\subsubsection{Compliance Rendering using Electrotactile Feedback}
Some works have attempted to render compliance using electrotactile stimulation. Takei et al.~\cite{takei_presentation_2015} presented a softness sensation with a combination of an electrode array and a pressure distribution sensor, by spreading the stimulation area as the user pressed the surface harder. This "area-based" approach is based on the principle that the contact area between the finger pad and an object becomes larger when pressing a softer surface~\cite{srinivasan_tactual_1995}. Similar area-based approaches were taken by ~\cite{suga_softness_2023, takami_pilot_2023}.
While these area-based approaches opened up the compliance feedback with electrotactile stimulation, they can only express a single compliant surface larger than the finger pad that spreads as the finger presses, not for rendering distinct shapes smaller than the finger pad. Other work has created virtual compliance by complementing electrotactile stimulation to other stimulus modalities, such as vibrotactile stimulation~\cite{yem_combination_2018}, force feedback~\cite{suga_softness_2023}, and visual stimulation~\cite{yem_shape_2019,yem_effect_2018}.

To overcome these limitations in spatial resolution and hardware complexity, I present \textit{electrotactile compliance illusion} in  Chapter~\ref{chapter_shaping_compliance} to render compliance with various shapes via only electrotactile stimulation.

\subsection{Haptic Devices for Grasping and Pinching}
Grasping is a common touch interaction in everyday contexts. Therefore, a number of devices have been proposed to stimulate fingers and a palm during grasping gestures in XR, such as shape-changing mechanical displays~\cite{yoshida_pocopo_2020,gonzalez_x-rings_2021,sun_pacapa_2019,tsai_fingerx_2022}, brake mechanisms~\cite{zhang_elaxo_2022,choi_wolverine_2016,choi_grabity_2017,fang_wireality_2020}, on-demand proxies~\cite{kovacs_haptic_2020}, and pneumatically inflated pouches~\cite{teng_pupop_2018}. 
Among the grasping gestures, pinching is especially frequently used in XR for picking virtual objects or manipulating a UI with the thumb and index finger. Mechanical haptic devices for pinching can be divided into two main form factors. 
The first consists of mounting a small motor on each of the two fingers to provide vibrotactile feedback~\cite{lee_rich_2016,teng_touchfold_2021} or to deform fingerpads~\cite{minamizawa_gravity_2007,schorr_fingertip_2017,girard_haptip_2016}. 
Of note, Haplets~\cite{preechayasomboon_haplets_2021} utilize wireless linear resonant actuators attached to the fingernails to leave the fingerpads open and render tactile sensations of contact, texture, and stiffness to support virtual grasping interactions.
The second type comprises handheld devices incorporating brake mechanisms~\cite{choi_claw_2018,sinclair_capstancrunch_2019}, vibration motors~\cite{tanaka_dualvib_2020,lee_torc_2019}, or spinning disks~\cite{kim_spinocchio_2022}. 
However, these approaches typically rely on rigid mechanical components or low-resolution actuators. Consequently, they fail to render the high-density, co-located spatiotemporal cues on pinching fingerpads that should occur during grasping virtual objects with diverse geometries or motions.

In contrast, electrotactile stimulation offers a promising alternative due to its high-resolution feedback in a compact form factor. 
Prior works have explored two primary configurations for pinching interactions: attaching devices to separate fingers or using a unified interface.
Kato et al.~\cite{kato_double-sided_2018} and Hummel et al.~\cite{hummel_lightweight_2016} attached electrotactile devices to multiple fingers, and Yao et al.~\cite{yao_encoding_2022} presented a full-hand interface.
However, precisely controlling spatiotemporal cues during pinching requires strictly aligned stimulation on opposing fingerpads. Using separate interfaces makes this difficult, as the relative finger positions are unknown without complex tracking. 
Conversely, an integrated interface on a single finger inherently ensures this spatial alignment, significantly simplifying control.
Nakayama et al. adopted this approach with a double-sided electrotactile stimulator to provide pseudo-force feedback~\cite{nakayama_pilot_2022,nakayama_presenting_2022}.
However, their implementation relied on a 10 mm-thick rigid plate. This bulkiness prevents comfortable wearable use and obstructs the natural finger pinch.

Extending these prior works with a thin and flexible double-sided interface, I add a new perspective of \textit{double-sided tactile interactions} in Chapter~\ref{chapter_double-sided} to haptic devices for grasping and pinching, enabling effective control of co-located yet different double-sided stimulation to pinching fingerpads. 
While some past works have used similar device setups, none of them showed double-sided tactile interactions. Kato et al. used double-sided conductive patterns to provide both tactile and frictional force feedback to a single finger by generating electrical stimuli on the finger side and electrostatic force on the other side~\cite{kato_double-sided_2018}, and thus did not provide double-sided tactile stimulation. Nakayama et al. created one integrated pseudo-force sensation in a single direction by synchronizing electrodes on opposing sides in a specific time-synchronized pattern~\cite{nakayama_pilot_2022,nakayama_presenting_2022}. In contrast, I provide double-sided and co-located stimuli that can be controlled independently on either or both sides.

Furthermore, simply activating these discrete electrodes is insufficient to provide continuous, dynamic cues due to the array's limited density.
To overcome these physical hardware limitations and maximize the potential of haptic feedback within such constrained skin-conformal form factors, haptic and tactile illusions~\cite{lederman2011tactile} can be leveraged to exceed physical hardware limitations. These are phenomena in which the brain perceives touch sensations that differ from the physical stimuli applied to the skin. One of the prime examples is Apparent Tactile Motion (ATM)~\cite{israr_tactile_2011}, which creates a sensation of continuous movement between discrete stimulation points by manipulating their temporal parameters. While ATM has been effectively used on some body parts (e.g.,  torso~\cite{israr_tactile_2011,tsai_impactvest_2022}, finger~\cite{kajimoto_electrotactile_2012}, and between two hands~\cite{pittera_creating_2019,pittera_hand--hand_2017,zhao_intermanual_2015}) to enhance spatial resolution virtually, its application to pinching fingers remains underexplored despite pinching being a key interaction in XR. In Chapter~\ref{chapter_double-sided}, I apply ATM to double-sided interactions to render high-resolution dynamic cues that are difficult to replicate with bulky mechanical actuators.

\section{Summary: Unresolved Challenges in Scalable XR Haptics}
\label{sec:related_summary}
This chapter has reviewed the state-of-the-art in haptic measurement, generation, and rendering, highlighting the growing demand for authentic haptic design in XR. 
While significant progress has been made in individual domains, my analysis reveals three critical bottlenecks that currently hinder the scalable implementation of rich haptic experiences in extensive XR environments:

\begin{itemize}
    \item \textbf{Measurement Bottleneck:} Current methods rely on tool-mediated interfaces that obstruct natural capture interaction, preventing the in-situ, accurate capture of complex physical properties (e.g., compliance) via intuitive manual exploration.
    \item \textbf{Generation Bottleneck:} Existing methods primarily focus on manual authoring for individual objects, often lacking ground-truth data, making it impossible to scalably populate large-scale XR environments with haptic properties.
    \item \textbf{Rendering Bottleneck:} Haptic rendering interfaces face a fundamental trade-off between form factors and haptic richness. Current unobtrusive devices lack the capacity to deliver diverse, geometry-aligned sensations (e.g., compliance, grasping) at high spatial resolution.
\end{itemize}

The remainder of this dissertation is structured to directly address these limitations.
Chapter~\ref{chapter_hapticpipette} tackles the \textit{measurement bottleneck} by proposing a skin-conformal interface and a fully wearable measurement setup that enable the in-situ capture of real-world haptic characteristics via intuitive touch interactions.
Chapter~\ref{chapter_scene2hap} addresses the \textit{generation bottleneck} through a pipeline that automates the population of haptic properties for entire VR scenes from multimodal scene information.
Finally, Chapters ~\ref{chapter_shaping_compliance} and ~\ref{chapter_double-sided} address the \textit{rendering bottleneck} by introducing novel skin-conformal haptic rendering devices that maximize haptic richness through high-resolution cutaneous cues.

\chapter{HapticPipette: Seamless Capture of Object Compliance in Mixed Reality}
\label{chapter_hapticpipette}

\graphicspath{{\subfix{Chapter3_HapticPipette/}}}

As outlined in Chapter 1, the \textit{measurement bottleneck} hinders the scalable accumulation of real-world haptic data. While visual and auditory data are ubiquitous, acquiring physical properties of real-world objects remains confined to lab-based setups.
This chapter addresses this bottleneck by proposing an in-situ measurement technique. Specifically, we target compliance (force-displacement response), a fundamental property defining the perception of softness. Compliance often exhibits complex non-linear behaviors that are difficult to manually model, making direct measurement from the real world essential for authentic XR experiences. 
By establishing a mobile and accessible methodology for haptic data collection, I unlock the potential for large-scale data accumulation, ranging from crowdsourced collection by distributed users to future automated acquisition by robots.

\section{Introduction}

\begin{figure}[t]
  \centering
  \includegraphics[width=\linewidth]{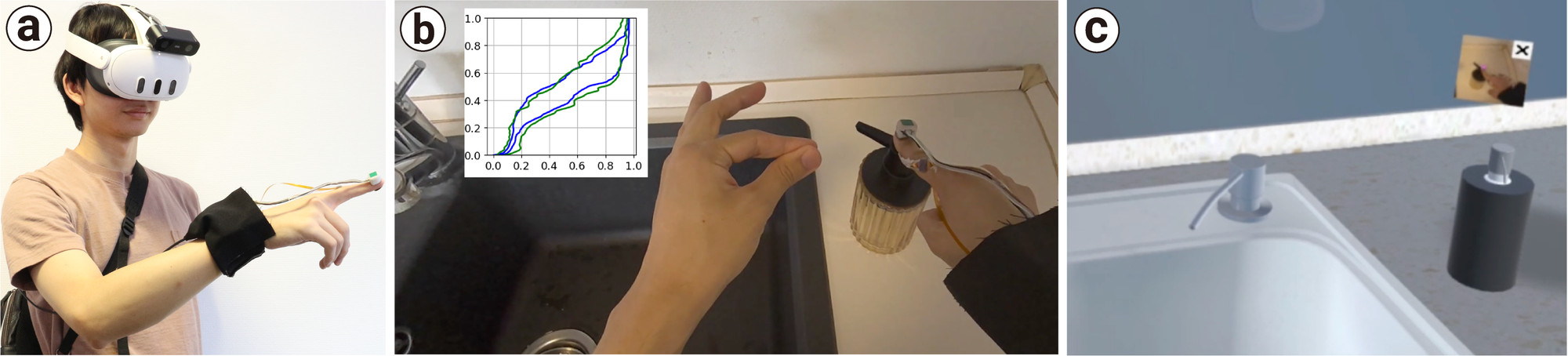}
  \caption{HapticPipette is a technique for seamlessly capturing the complex compliance response, a key factor of the perceived softness of real-world objects in MR environments. (a) Powered by an integrated setup and egocentric force-displacement measurement, (b) the user can easily capture the non-linear force-displacement response by touching the object. (c)~This captured curve can then be applied to objects in MR to define their haptic behavior.}
  \label{fig:teaser}
\end{figure}

Softness is a pervasive quality in our everyday environment. We sit on soft cushions, sleep on soft bedding, grip soft handlebars, wear soft clothing, cuddle plush toys, and walk on soft grass. Even the human body itself is soft.
Compliance is a critical factor in determining perceived softness~\cite{xu_elasticity-curvature_2021}, and is physically expressed as the force-displacement response, the relationship between the force applied to a surface and its resulting displacement~\cite{bergmann_tiest_cues_2009,kim_haptic_2013}.
Objects exhibit a wide range of compliance profiles and thus substantially contribute to the realistic and distinctive haptic experiences~\cite{kim_haptic_2013,strohmeier_barefoot_2020} that shape our physical interactions with the world. Our goal is to help bring this haptic richness into MR environments, where tactile feedback is becoming increasingly important. Specifically, we aim to enable designers to easily and rapidly integrate nuanced compliance responses into virtual objects.

However, designing an object’s perceived compliance response remains a significant challenge. While compliance can be broadly categorized along a spectrum from soft to rigid, many objects exhibit complex tactile behaviors. For example, the perceived compliance may change non-linearly with applied pressure, sometimes even involving abrupt transitions. Additionally, hysteresis effects—where the sensation differs between pressing and releasing—are very common. This nuanced behavior makes it difficult to manually define an object’s compliance profile from scratch.

To address this, we draw inspiration from two familiar paradigms: pipetting in the physical world and copy-and-paste interactions in graphical user interfaces. Both involve capturing a complex item through a simple gesture and reapplying it in a new context. Similarly, we aim for a method for easily capturing the nuanced compliance response of real-world objects for designing virtual haptic properties in MR environments.

We present HapticPipette, a mobile, finger-centric technique for seamlessly capturing the complex compliance response of physical objects for use in MR experiences (Figure \ref{fig:teaser}).
In this capture interaction, the user measures the compliance properties of a real-world object by touching it at any desired point. This action immediately generates a graphical element in the MR environment that represents the captured compliance response. It can be applied to a virtual or physical object in the scene to define its haptic characteristics, to be later rendered with any existing compliance rendering method (the latter is outside the scope of the HapticPipette's contribution).

HapticPipette is based on three key technical contributions:
First, we present a set of \textit{interaction techniques} that allow users to seamlessly capture an object's force-displacement curve, integrated into existing MR workflows.  
Second, we contribute a \textit{mobile and finger-worn setup} that supports all interactions directly through the user's finger, while supporting existing touch interactions with virtual and physical objects. It allows the user to freely move in a 3D space and start interactions with their familiar finger wherever they want, instead of using complex and tethered haptic tools.
Third, we contribute \textit{egocentric force-displacement measurement}, the first technique for capturing non-linear force-displacement curves of real-world objects in a fully wearable setup, by tactile exploration. It employs a finger-worn capacitive force sensor and a head-worn egocentric RGB-D camera. Leveraging visual-inertial odometry, it accurately tracks object displacement under applied force, despite inevitable body motion and unpredictable soft-object deformation.  

Results of a user study revealed that (1) the proposed egocentric force-displacement measurement approach successfully captured the overall shape of the non-linear force-displacement curves of 11 different materials that exhibit strong non-linearity and elastic hysteresis, and (2) the proposed HapticPipette interaction has high usability.
In three applications, we demonstrate how HapticPipette enables end-users and designers of MR environments to seamlessly capture the haptic characteristics of objects and surfaces in MR, including (1) designing the haptic response of virtual objects, (2) augmenting the haptic response of real-world objects, and (3) sharing haptic properties between remote users. \par

In summary, this paper makes the following contributions:
\begin{itemize}
    \item The concept of HapticPipette, a technique that allows users to seamlessly capture the compliance characteristics of objects in real-time MR experiences, using simple and familiar finger movements.
    \item Egocentric force-displacement measurement to capture non-linear force-displacement curves of real-world objects in a wearable setup.
    \item Results from two user studies confirming HapticPipette can accurately capture force-displacement curves of soft objects with a highly usable interaction.
    \item Example applications demonstrating how HapticPipette can enhance MR experiences. 
\end{itemize}

\section{The HapticPipette Interaction}

\begin{figure}[t]
 \includegraphics[width=\linewidth]{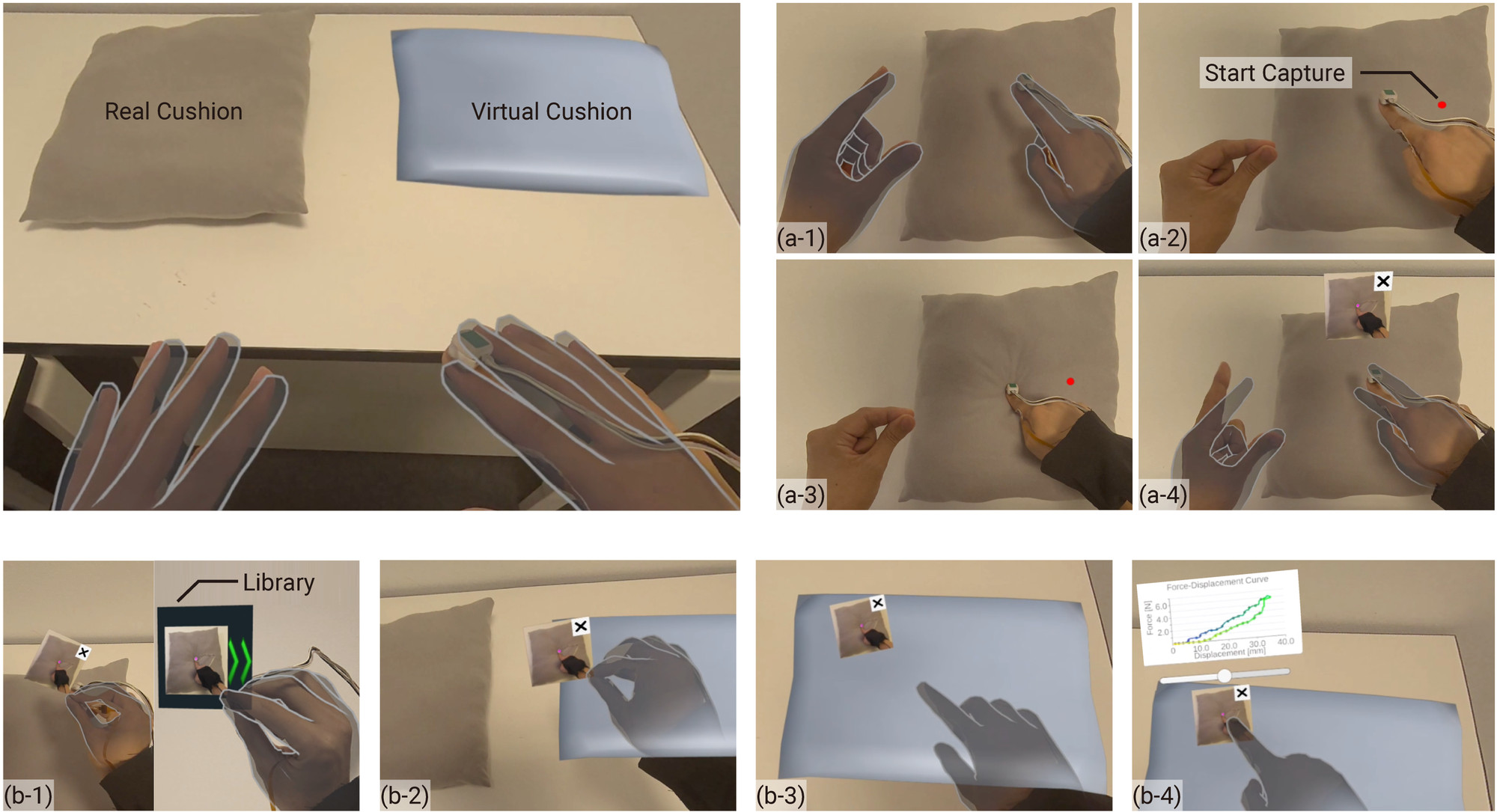}
 \centering
 \caption{(a) HapticPipette allows the user to seamlessly capture objects' force-displacement curves by pinching to start capture mode while pressing into the object. (b) Each captured profile is immediately visualized in the MR environment and can be applied to virtual and physical objects using drag-and-drop.}
 \label{fig:concept}
\end{figure}

HapticPipette allows the user to capture compliance characteristics of real-world objects with interactions that are seamlessly integrated in the MR experience. We have designed these interactions and the corresponding interactive system with three key goals:

\textbf{Integrated MR Environment for Haptic Capture.} HapticPipette seamlessly integrates haptic capture of real-world objects in an integrated and consistent MR experience. It frees users from switching between devices and interfaces, as required in existing approaches that separate haptic capture of real-world objects from MR design.

\textbf{Mobile and Finger-Worn Interface.} HapticPipette offers a mobile and finger-worn setup that achieves the capture interaction while naturally supporting existing finger-based interactions with virtual and physical objects.
We implemented these interactions with a finger-worn capacitive force sensor (SingleTact), a head-worn RGB-D camera (Sterereolabs ZED), and an MR head-mounted display (Meta Quest 3, applications built with Unity), all commercially available. The mobile setup allows the user to move freely inside a room or across rooms, and to interact with any object or surface in the environment. This frees the user from restrictions associated with common immobile or tethered setups for haptic capture, such as benchtop measurement devices for capturing force-displacement curves~\cite{bergmann_tiest_cues_2009}.  

\textbf{Finger-Based Interaction.} 
HapticPipette enables users to interact with both physical and virtual objects using their familiar fingers as a unified medium. Through natural exploration of an object's surface, users can intuitively measure its haptic properties. At the same time, they can directly manipulate virtual objects using standard MR finger gestures. 

In the capture interaction, the user performs a physical interaction to measure the force-displacement response of a real-world object or surface (see Figure \ref{fig:concept}a-1). The user first activates the capture interaction by pinching with the non-dominant hand (a-2). While keeping this pinch gesture, the user conducts the capture by slowly pressing and releasing a target real-world object with the index finger of the dominant hand (a-3). This can be done once, or successively multiple times. The system automatically keeps recording a time-synchronized series of force values from the finger-worn force sensor and corresponding displacement values from the head-worn RGB-D camera, which capture the extent to which the object is indented under the applied force. The capture is finished by ending the pinch gesture (a-4). The raw recorded data is immediately converted to a force-displacement curve and is visualized as a new haptic material in the MR environment. The captured haptic materials are saved in the library and are always accessible to the user. At the start of any recording, the camera additionally retrieves a cropped RGB image of the target object, which serves as a visual icon representing the haptic material in the library. 

As a supplementary interaction, the user can assign a haptic material to a virtual object in the MR environment. The user drags a haptic material appearing after the capture or from the library (Figure \ref{fig:concept}b-1) and drops it on a virtual object or a defined area on a physical object in the MR environment (b-2, b-3). Expert users can further expand the icon, inspect the force-displacement curve, and fine-tune the curve by scaling the curve shape on the displacement axis with the slider (b-4).
\section{Egocentric Force-Displacement Measurement}

\begin{figure*}[t]
  \includegraphics[width=\linewidth]{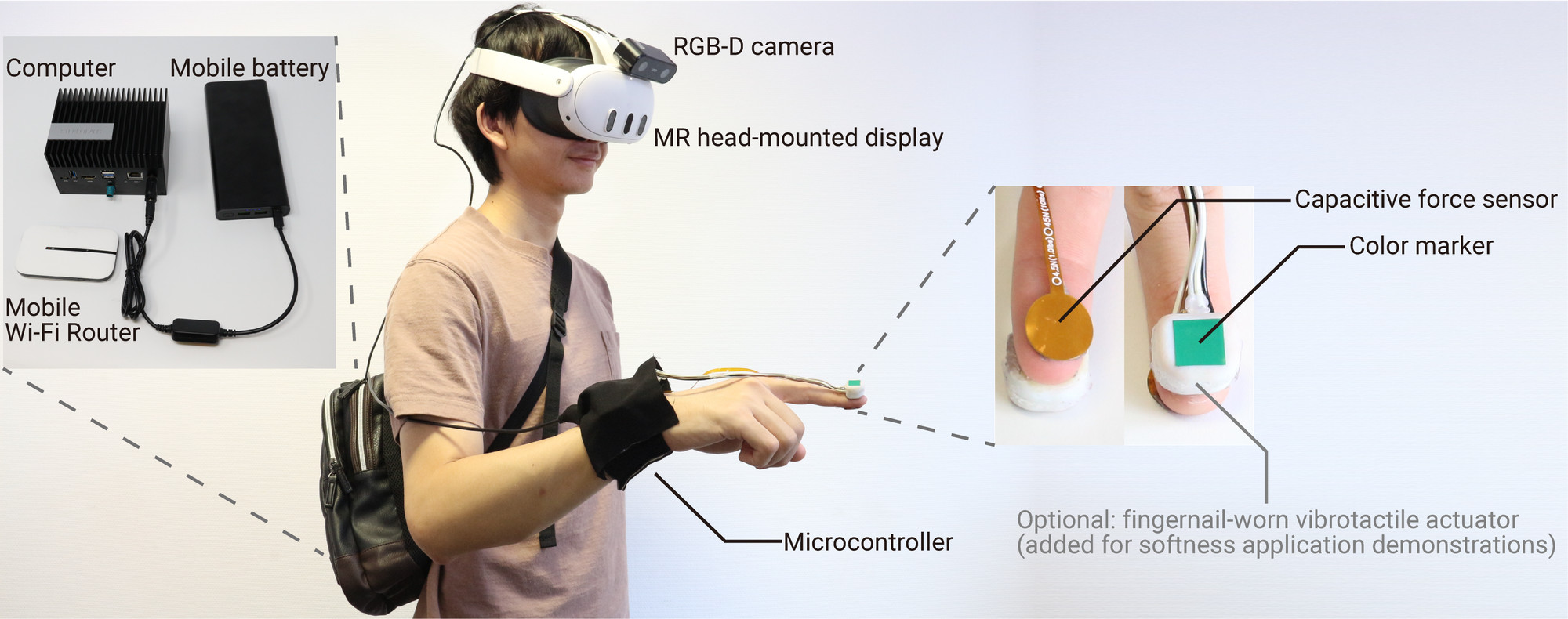}
  \caption{Egocentric force-displacement measurement allows the user to obtain a non-linear force-displacement curve of a real-world object with a fully mobile setup. (The vibrotactile actuator is not part of the technique itself; it was added as one example solution for compliance rendering in our application demonstrations.)}
  \label{fig:implementation}
\end{figure*}

To technically enable the HapticPipette interaction technique, we contribute an approach for egocentric force-displacement measurement with a mobile and finger-worn setup. It enables end-users to measure the compliance properties of real-world objects or surfaces. It captures an object's non-linear force-displacement curve by measuring the applied force with a finger-worn force sensor and tracking the finger displacement with an egocentric RGB-D camera. Figure~\ref{fig:implementation} illustrates the system setup. 
Solely for use in application demonstrations, we put a fingernail-mounted device in Figure~\ref{fig:implementation} that renders compliance based on vibrotactile grains~\cite{vega_varitouch_2024} in a mobile form factor.

Egocentric vision~\cite{fathi_understanding_2011,mann_introduction_2014} is a growing research area of computer vision that captures the user's activities or the surrounding environment with a wearable first-person camera. Compared to traditional third-person sensing, it especially has merits in capturing the user's daily activities involving object manipulation~\cite{fathi_understanding_2011}: the user can freely move in a 3D space and interact with objects on the spot, without the need for instrumenting the environment. Furthermore, the egocentric perspective can be beneficial in minimizing occlusions of manipulated objects in the camera view. Similarly, this egocentric vision approach has a high potential for mobile interaction. Using our system, users can freely move in the environment and capture force-displacement curves on the spot, solving the mobility issue of conventional force-displacement measurement approaches that typically use grounded setups~\cite{bickel_design_2010}.\par 

Egocentric force-displacement measurement entails two technical challenges that were not seen in conventional force-displacement measurement approaches: (1) accurate measurement of finger displacement during contact with a soft object, robust to deformation of the non-rigid surface and to head movement, and (2) accurate measurement of the force the finger exerts onto the object, in a way that does not impede the user's touch exploration. For accurate reconstruction of a force-displacement curve during natural touch interactions, both measurements must have a high framerate. We now present how we have addressed these challenges.

\subsection{Capturing Finger Displacement}

Achieving precise tracking of finger displacement on soft objects with RGB-D data requires addressing multiple technical hurdles. First, pressing on a non-rigid surface makes it demanding to continuously and accurately track the finger's position. As the finger moves into the possibly strongly deforming material, its contour can become indistinguishable from the surrounding surface in depth data~\cite{harrison_omnitouch_2011}, and the material of the surrounding surface can partially occlude the finger. Second, as the finger presses, the object surface surrounding the finger is deforming in difficult-to-predict ways; this prevents us from estimating finger displacement simply by comparing with reference measurements at locations surrounding the finger. Therefore, we opted for measuring finger displacement relative to the camera's position. This, however, brings about a third challenge: as the camera is mounted on the user's forehead, its position constantly changes in response to the movement of the user's head and body. 

To address these issues, we use visual-inertial odometry (VIO)~\cite{leutenegger_keyframe-based_2015} to continually track the camera's movement with 6 degrees of freedom (position and orientation in 3D). VIO achieves robust and accurate localization by combining the detailed visual features of the environment captured by the camera with the accurate information about orientation and acceleration captured by an inertial measurement unit~\cite{leutenegger_keyframe-based_2015}.

To robustly identify and track the finger's location in the depth image, even when pressed into a very soft surface, we attach a visual marker (green tape) to the index finger, at the upper side of the distal interphalangeal (DIP) joint. The 2D image coordinate of the tracked finger is first converted to the 3D camera coordinate in a real-world unit with the camera as the origin, using RGB-D information. Then, using the VIO result, the 3D camera coordinate is converted to the 3D world coordinate with the camera's 3D position where VIO started as the origin. This marker is visible in the camera's RGB image and allows for identifying the corresponding location in the depth image. We chose green as a relatively rare color for objects that people handle daily. 

We implemented this approach using a commercial high-framerate RGB-D camera (Stereolabs ZED X mini). The camera is fixed on the user's forehead, on top of a head-mounted display (Meta Quest 3), attached via a hook-and-loop fastener. The camera captures RGB-D images in 960 $\times$ 600 pixels at 60 fps. It features a built-in implementation of visual-inertial odometry (VIO) that tracks the camera's pose with respect to the environment in 6 DoF at 51 Hz. It sends this data to the control unit via a GMSL2 cable. We use a commercial single-board computer (NVIDIA Jetson Orin NX 8GB) as a control unit. It is powered by a mobile battery (26800 mAh).

A mobile Wi-Fi router allows the control unit to communicate via Open Sound Control (OSC) with a Unity application that runs in the HMD. Jetson, Wi-Fi router, and the battery are carried in a shoulder bag.

Our evaluation results, presented below, show that the presented approach allows us to capture finger displacement on soft objects with a mean absolute error of 1.46 -- 3.39 mm. We envision that future implementations of commercial HMDs will feature a high framerate depth camera, so the capturing can be performed by the HMD itself, avoiding the need for a separate depth camera. 

\subsection{Capturing Force}

Our technique requires a force measurement method that balances accuracy with a finger-worn form factor. For instance, a portable load cell has high accuracy but blocks the user's finger from exploring objects through touch. In contrast, some finger-worn force sensing approaches, e.g., force-sensitive resistors (FSR) or visual force sensing based on visible nail color~\cite{watanabe_contact_2012} or photo-plethysmography (PPG)~\cite{mascaro_photoplethysmograph_2001} offer ergonomic form factors with high mobility but not enough repeatability and accuracy in Newton units.
To solve this, we adopted a capacitive force sensor. Its thin, lightweight, slightly deformable form factor allows the user to fix it on the curved finger surface and to record the force value without blocking the user's natural object manipulation. It has high repeatability and accuracy, which makes it a most suitable option among other approaches. We chose a commercial capacitive force sensor (SingleTact\footnote{https://www.singletact.com/}) that has a 15 mm diameter and is 0.30 mm thick. It captures 0-45 N divided into 512 steps (typical repeatability error < 1.0 \%, linear error < 2.0 \%, hysteresis < 4.0 \%, response time < 1 ms, according to the datasheet). This sensor is connected to the wrist-worn microcontroller (Teensy 4.1), which sends the force values to the control unit at 63 Hz via a USB cable.

\begin{figure}[t]
  \includegraphics[width=0.95\linewidth]{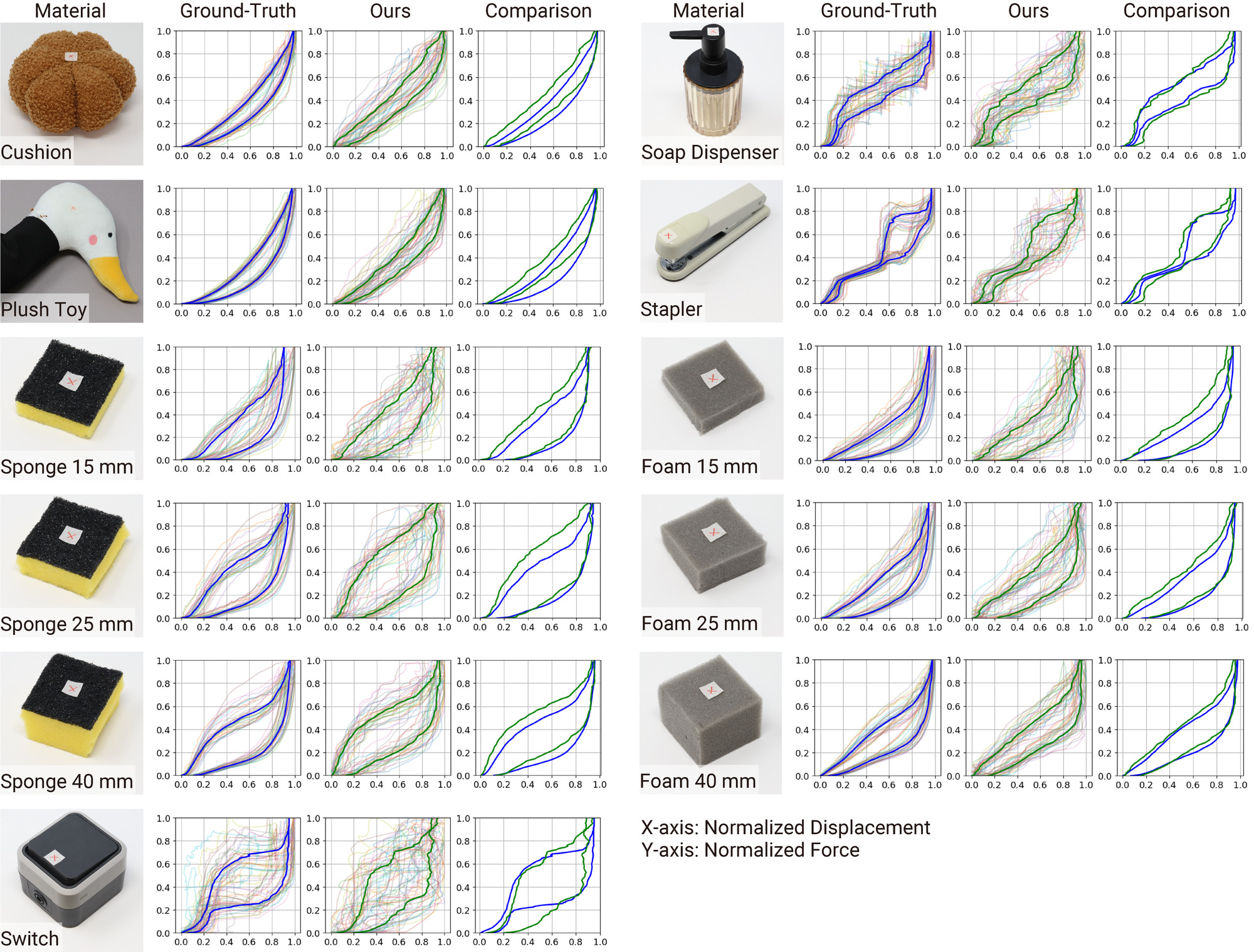}
  \centering
  \caption{Force-displacement curves captured with our proposed method and a benchtop ground-truth capturing setup for all 11 materials. Leftmost and center graphs: force-displacement curves of all participants normalized by each participant's maximum force/displacement values (light gray) and their median curve (color). Rightmost graph: median curves of both methods overlaid. The results show that our method captures the overall shape of the ground-truth material response, including strong non-linearity and strong hysteresis.}
  \label{fig:study1}
\end{figure}
\section{Evaluation}
To validate HapticPipette, we conducted two studies that investigated (1) the proposed egocentric force-displacement measurement and (2) the usability of the HapticPipette interaction.
Both studies were approved by the Ethical Review Board of our university (ID anonymous for the review).\par

\subsection{Study 1: Technical Evaluation of Egocentric Force-Displacement Measurement}
This study aims to demonstrate that the proposed method can measure force-displacement curves with high accuracy for various soft materials.

\textbf{Material Conditions.}
We selected 11 everyday materials that exhibit different force-displacement curve responses, representative of many soft objects in our daily environment. The materials are shown in Figure \ref{fig:study1}: cushion (70 mm thick), plush toy (60 mm thick), double-layer sponge (15, 25, and 40 mm thick), foam (15, 25, and 40 mm thick), momentary rocker switch (7 mm pushable distance), soap dispenser (15 mm pushable distance), and stapler (17 mm pushable distance). We purposefully added particularly challenging materials (such as switch, soap dispenser and very soft materials) to identify the boundary conditions of our method.

\textbf{Apparatus.} 
We simultaneously measured force-displacement curves with both our proposed method and a high-accuracy ground-truth measurement method. The ground-truth method combined an industry-grade grounded 3-axis force sensor (ME-Messsysteme K3D120, 0-50N) and a high-framerate optical tracking device (OptiTrack V120:Trio). While the ground-truth method needs a grounded setup, on a desk, it can be considered a highly accurate approach and works with our method simultaneously. The grounded force sensor is fixed to the desk 820 mm below the optical tracking device. The ground-truth method captures the time-synchronized data of the applied 3-axis force and the 3D position of a retroreflective marker at 120 fps. We only used the force and position in the downward-facing direction for both methods to align the coordinate axes. To ensure consistency between the two different force sensors, the experimenter conducted the sensor calibration in advance by collecting data when directly pressing the grounded force sensor with their finger, with the wearable force sensor on it. 
During the measurement, the participant sat in front of the desk, with our system's RGB-D camera fixed to the head and the capacitive force sensor attached to the index fingerpad with double-sided adhesive. A piece of green tape was put on the entire DIP joint. In addition, a retroreflective marker, needed for ground-truth optical tracking, was affixed at the center of the green tape. We recorded ground-truth force and displacement data, the data from the finger-worn force sensor, as well as the position tracking data from the head-worn RGB-D camera.

\textbf{Study Procedure.}
After the experimenter had explained the study, the participant filled out the consent form. Before the actual measurement session, the participant conducted one training trial. At the start of each measurement, the participant double-tapped the material quickly as a temporal synchronization cue between the two setups for later data analysis. A visual indicator on the material indicated the point where the participant should touch. Then, while looking at the material, the participant pressed the material surface downward until the finger could not press further, and then released it. This was done 3 times consecutively. 
In-between trials, the finger was positioned slightly above the material surface.
We instructed participants to press and release the material in a way they consider natural, at a moderate speed. Participants were also instructed to keep their head and body as steady as possible during each measurement and avoid any skin area other than the wearable force sensor from contacting the material.
Each participant conducted the above procedure for all 11 materials in a randomized order.

\textbf{Participants.} We recruited 10 participants (aged 23 to 44; 5 identified as male, 5 as female; all right-handed). Each study session took approximately 30 minutes. \par

\textbf{Analysis Method and Results.}
We processed the raw time-series of force and position data into a format that allows for a comparison between our proposed method and the ground-truth method. First, the raw values of the wearable force sensor are converted to force values in N units based on the sensor calibration result. The force and displacement data were smoothed using a Savitzky–Golay filter with a cubic polynomial and a 7-window size. 
We aligned the time-series force and position data of the proposed and ground-truth methods using the recorded synchronization cues and cropped them for the 3 trials of press/release by thresholding based on the values of the grounded force sensor. We calculated the relative displacement data in each trial by subtracting the distance recorded at the first data frame of the trial. We separated each force-displacement curve into press/release curves at the data point where the sum of normalized force and displacement values was the largest. We calculated the mean absolute error (MAE) between the time-series data of the ground-truth and our methods in terms of displacement and force, both for absolute values and values that were normalized for each experimental condition and participant. 
We then calculated force-displacement curves for both our proposed and the ground-truth capture method, using normalized force and displacement data. We calculated the median curves of all press/release curves for each material and smoothed these curves using a Savitzky–Golay filter with a cubic polynomial and a 7-window size. 

Table \ref{tab:study1} shows the MAE metrics for each material, denoting the error between the measurements captured with our method and the ground-truth method. 
Figure \ref{fig:study1} shows the force-displacement curves for the ground-truth and our proposed method for each material. For each material, the left and center graphs include force-displacement curves of all participants normalized by each participant's maximum force/displacement values (light gray) and their median curves (color). For better direct comparison, the right graph includes the median curves of both the ground-truth and our methods. For each force-displacement curve, the upper curve is for pressing and the lower one for releasing.

\begin{table}[t]
  \small
  \centering
  \begin{tabular}{|>{\raggedright\arraybackslash}p{2.7cm}|p{2.2cm}|p{2.2cm}|p{0.8cm}|p{1.9cm}|}
    \hline
    \textbf{Material} & \textbf{Displacement\newline [mm]} & \textbf{Normalized\newline Displacement} & \textbf{Force\newline [N]} & \textbf{Normalized\newline Force} \\ \hline
    
    Cushion & 3.39 & 0.043 & 3.71 & 0.070 \\ \hline 
    Plush Toy & 2.75 & 0.039 & 3.19 & 0.087 \\ \hline 
    Sponge 15 mm & 1.46 & 0.071 & 2.22 & 0.051 \\ \hline 
    Sponge 25 mm & 1.74 & 0.071 & 2.87 & 0.059 \\ \hline 
    Sponge 40 mm & 1.91 & 0.046 & 3.26 & 0.064 \\ \hline 
    Foam 15 mm & 1.63 & 0.065 & 1.66 & 0.043 \\ \hline 
    Foam 25 mm & 2.37 & 0.060 & 2.38 & 0.053 \\ \hline 
    Foam 40 mm & 3.08 & 0.056 & 3.10 & 0.050 \\ \hline 
    Switch & 2.09 & 0.138 & 0.49 & 0.049 \\ \hline 
    Soap Dispenser & 1.93 & 0.075 & 1.88 & 0.053 \\ \hline 
    Stapler & 2.04 & 0.087 & 1.31 & 0.033 \\ \hline
    
  \end{tabular}
  \vspace{2mm}
  \caption{Mean absolute errors (MAEs) for displacement and force measurements between the time-series data of the ground-truth and our capturing method. It shows MAEs for the raw data and the data normalized by each participant's maximum force/displacement values. }
  \label{tab:study1}
\end{table}

\textbf{Discussion.}
We note that the force-displacement curves recorded with our wearable setup accurately capture the overall shape of the ground-truth material response. This comprises non-linear responses that are convex, concave, or highly irregular, up to sudden step-changes exhibited by the stapler. As the plots reveal, our proposed method is also capable of capturing the pronounced hysteresis behavior of soft materials, indicated by the different shapes of the force-displacement curve when pressing in vs.~releasing the finger. Moreover, these diverse shapes of non-linear force-displacement curves firmly indicate the importance of non-linear force-displacement measurements, not only linear ones. Notably, the switch was most demanding for accurate force-displacement measurement due to its short pushable distance and quick step-change movement.

Displacement MAE was moderate for most materials with values between 1.46~mm and 2.37~mm. Slightly larger displacement MAE of up to 3.39~mm was seen in strongly deformable materials (cushion, plush toy, and foam).
This could be because the green marker on the finger became partly covered by the strongly deformed surface, interfering with the correct position tracking from the RGB-D camera. We hypothesize that this issue could be improved with a more sophisticated finger-tracking algorithm. 

Larger force MAE was seen in strongly deformable objects (cushion, plush toy, sponge 40 mm, and foam 40 mm), where our proposed method always reported smaller force values than the ground-truth method. A plausible explanation could be the known behavior of thin-film force sensors that tend to report slightly lower values when pressed onto soft objects, due to an uneven pressure distribution on the non-planar contact surface between the finger and the material~\cite{tang_effect_2020}. 
This assumption is supported by the comparatively smaller force MAEs measured for materials with a planar, non-deforming surface (switch, soap dispenser, stapler). 
One possible solution is to develop an advanced calibration method between the two force sensors that takes into account the deformability of the material surface surrounding the pressing finger.
Also, the force errors seem large for daily pressing interaction, probably because the participants tried to press harder than usual to make sure further displacement did not happen.\par

We observed that the force-displacement curve of the three trials slightly differed even for the same participant and the same material, and this was visible even in the ground-truth method. This could be attributed to the quick measurement with uncontrolled conditions, where the participant was free to choose the maximum force and speed of indentation. We also instructed the participants to press the surface at an angle so that the wearable force sensor was roughly horizontal to the grounded force sensor. This differs from conventional force-displacement measurement protocols that are typically conducted with a rigid indenter of defined shape, at a carefully controlled angle, velocity, and force. It is informative to observe that despite the natural variations in our study, which are representative of real-world interactions, the overall shape of the force-displacement curve could be reconstructed. We conclude that in casual MR applications, such as the ones presented below, one single measurement may be sufficient; however, the reconstruction accuracy can be further increased by probing the material several times consecutively and calculating the average curve. 
\subsection{Study 2: Empirical Evaluation of HapticPipette Interaction}
This study aims to demonstrate the usability of the HapticPipette interaction: capturing the force-displacement curves of the physical materials in the MR experience. The participants also experienced the supplementary interaction of applying the captured haptic data to virtual objects placed in the MR environment using drag-and-drop.

\begin{figure}[t]
  \centering
  \includegraphics[width=0.6\linewidth]{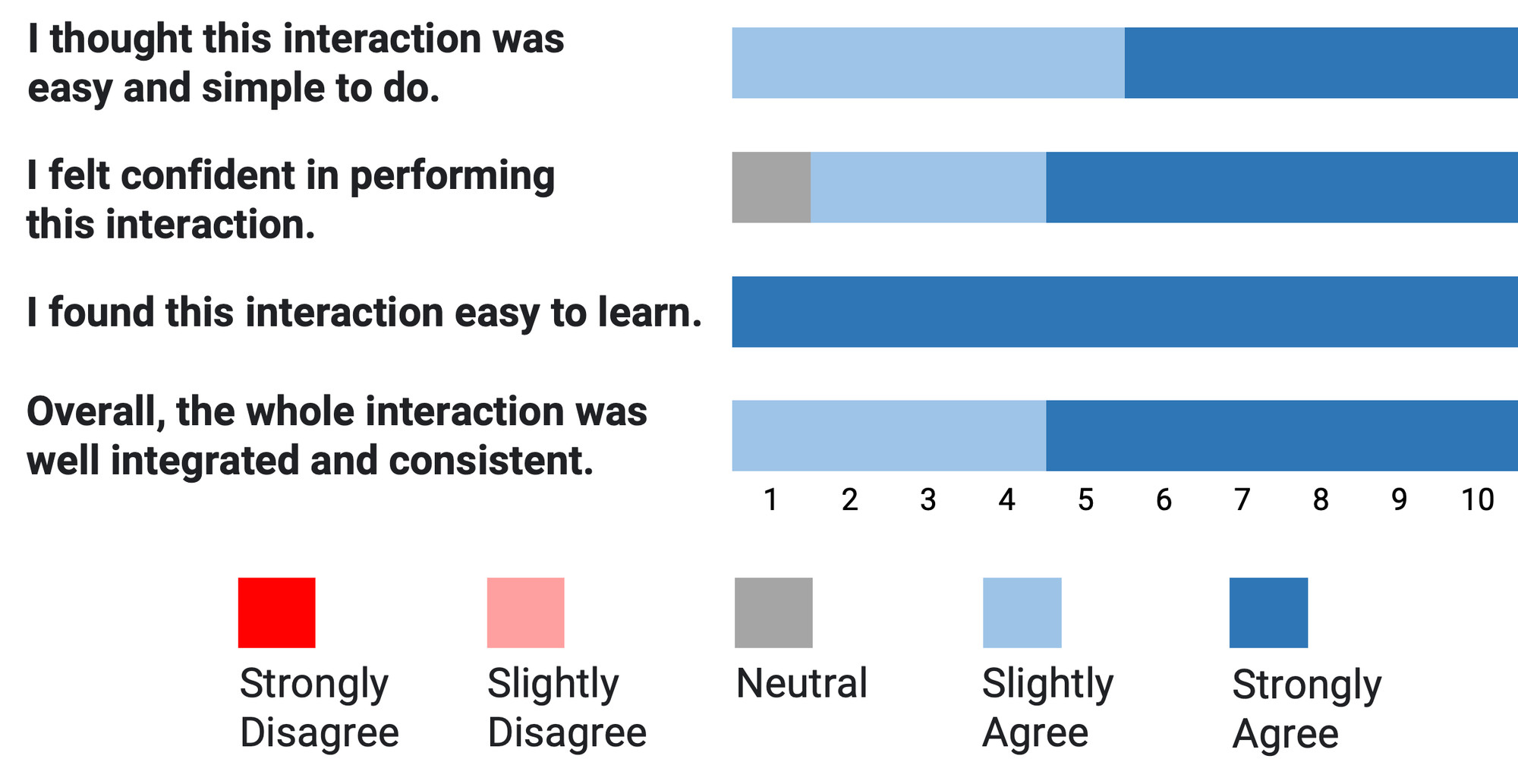}
  \caption{Study 2 revealed that HapticPipette interaction was easy to perform, easy to learn, and well integrated.}
  \label{fig:study2}
\end{figure}

\textbf{Participants.}
We recruited 10 participants (aged 23 to 44; 6 identified as male, 4 as female; all right-handed). Each study session took approximately 30 minutes. \par

\textbf{Apparatus.}
The participant wore the setup shown in Figure \ref{fig:implementation} without a haptic rendering device in this study. To ensure the experimenter could check the experimental status, the HMD was connected to the experimenter's computer via a USB cable. Jetson was placed on a nearby desk and connected to the monitor, keyboard, and mouse so the experimenter could observe the experimental status. 
The participant stood in front of the desk where the materials for the capture were placed. We chose four representative materials (Cushion, Foam 40 mm, Stapler, and Soap Dispenser) from Study 1.

\textbf{Study Procedure.}
After the experimenter had explained the study, the participant filled out the consent form. After wearing the devices, the participant experienced the capture interaction under the experimenter's instructions. After these steps, the participant was allowed to conduct this interaction freely. After the experience, the participant completed a questionnaire. The questionnaire was adapted from the System Usability Scale~\cite{lewis_system_2018} and included 4 five-point Likert-scale items; these items assessed the ease, confidence, learnability of interaction, and how well participants perceived the interactions to be integrated. The session concluded a semi-structured interview that covered the participant's experience, potential applications, limitations, and need for improvement. The interview was audio-recorded for later analysis.

\textbf{Results and Discussion.}
Figure \ref{fig:study2} shows the participants' subjective responses.
The capture interaction was rated as easy and simple to perform (AVG = 4.50, SD = 0.53), making participants confident in their performance (AVG = 4.50, SD = 0.71), and easy to learn (AVG = 5.00, SD = 0.00). Furthermore, the whole HapticPipette interaction was found to be well-integrated and consistent (AVG = 4.6, SD = 0.52). These results indicate the proposed interaction is highly usable when the users capture haptic properties directly in MR experiences.

In the interviews, participants referred to the capture interaction as \fb{intuitive} (P1, P2, P3, P4, P5, P7), \fb{easy to learn} (P5, P6), \fb{quite easy enough to perform even for beginners} (P10), \fb{quite easy to capture. (...) recording with just one finger (...) was nice} (P3), and \fb{[there are no] other external sensors or anything to use, and all we have to do is just use our hands. (...) so it was quite smooth} (P10). 
All participants responded that the entire HapticPipette interaction was well-integrated and consistent and characterized them as \fb{fluid} (P5) and \fb{smooth to switch from one task to the other}  (P6).

We found two main areas for improvement. First, it was sometimes seen that the left hand unintentionally pinched and activated a new capture: \fb{while I'm not thinking of stuff [= Capture interaction] and I start new captures} (P7). Second, some participants suggested refining the visualizations of haptic data: \fb{some other way to visualize the haptic curve [= force-displacement curve] would be more helpful if it's somebody who's not very familiar with haptics} (P3).

The participants saw the real-world relevance of the concept. They proposed application cases mainly for designing haptic responses for immersive experiences and for remotely sharing haptic data: \fb{for VR designers that want to design immersive gaming experiences (...) I'm pretty convinced they could, with that system, also quite easily customize their environment} (P6), \fb{transfer [haptic data] remotely to another person's VR environment} (P4). These ideas solidified our application cases in the next section.
\section{Applications}
This section demonstrates how HapticPipette opens up new MR experiences by seamlessly integrating capture interactions. Our applications focus on real-world objects with strong non-linear force-displacement curves, which is enabled with our wearable form factor.

\subsection{Designing the Haptic Response of Virtual Objects}
\begin{figure}[t]
  \includegraphics[width=0.5\linewidth]{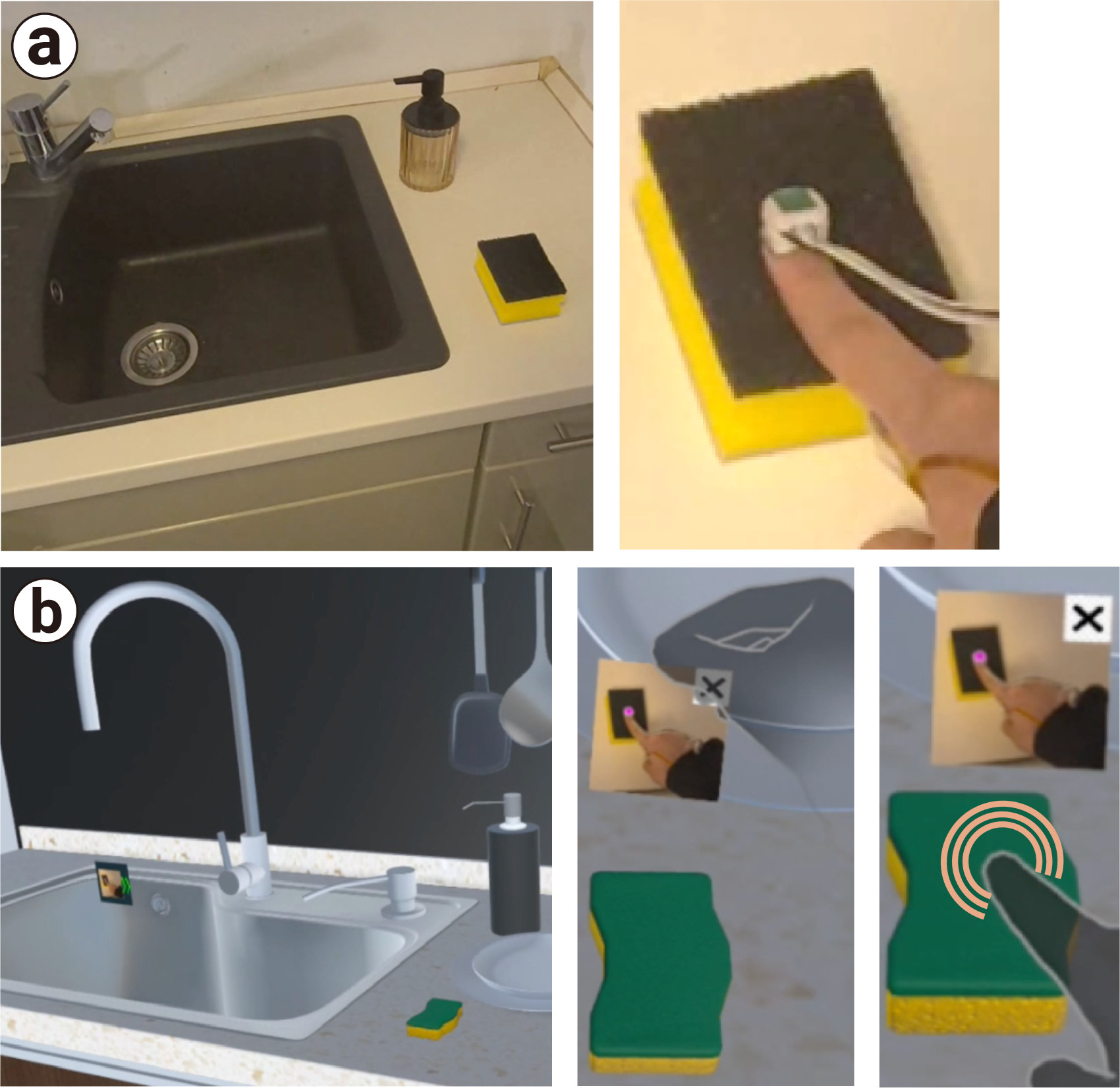}
  \centering
  \caption{HapticPipette allows VR designers to seamlessly capture the force-displacement response of a real object and apply it to a virtual object:  The designer (a) captures the force-displacement response of a physical sponge in an MR environment, (b) applies the captured response to a virtual sponge and experiences the feeling.}
  \label{fig:app_physical_to_virtual}
\end{figure}

Designing haptic experiences for a virtual reality scene has been a time-consuming task because the designer typically had to switch between different tools, for capturing the haptic characteristics in the real world with a measurement device, applying them to virtual objects in the editor of the VR environment, and experiencing them on a VR rendering device, such as a head-mounted display. In contrast, HapticPipette allows VR designers to seamlessly capture the force-displacement responses of physical objects, directly in the MR environment, apply them in the virtual environment, and feel haptic experiences. Figure \ref{fig:app_physical_to_virtual} depicts a designer designing a VR kitchen scene. (a) The designer captures the force-displacement response of a real sponge in an MR environment. (b) The designer switches from the MR to VR environment. The designer applies the captured response to a virtual sponge and experiences the feeling. As a representative technique for compliance rendering, we included a grain-based vibrotactile method~\cite{vega_varitouch_2024} for our example applications. This approach employs a vibrotactile actuator (Vybronics VLV101040A) that is mounted on the fingernail and therefore can render compliance in a compact, wearable form factor. However, this rendering technique is not part of our scientific contribution, which focuses on capturing rather than rendering haptic properties. Our capturing method is compatible with any compliance rendering technique.

\subsection{Augmenting the Haptic Response of Real-World Objects}
\begin{figure}[t]
  \includegraphics[width=0.5\linewidth]{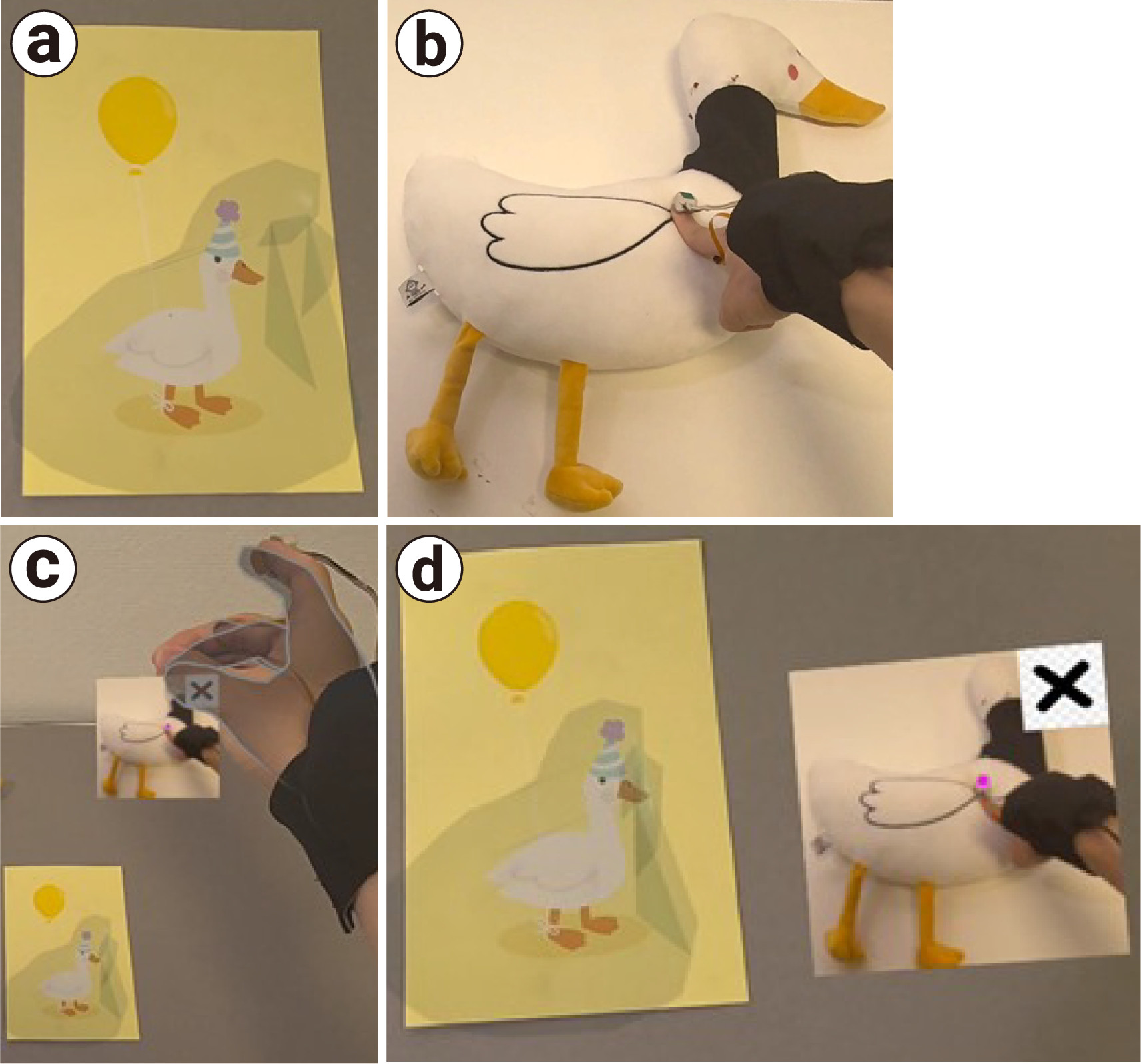}
  \centering
  \caption{HapticPipette allows for haptic transfer between physical objects. (a) A physical gift card is seen through the MR headset, containing a picture of an animal. (b) The user captures the characteristic compliance response from a plush toy and (c) applies it to the picture. (d) The actuator renders a soft sensation when the user touches the paper card.}
  \label{fig:app_physical}
\end{figure}

In addition to designing haptics for virtual objects, HapticPipette can be used to augment the haptic response of a real-world object, which is present in the MR environment. For instance, an object can be modified to feel softer than it actually is.  
Figure \ref{fig:app_physical} depicts a user \textit{haptically augmenting} a physical birthday gift card for their child. (a) A 3D mesh area is placed on the gift card, which shall be augmented to feel softer. (b) The user captures the force-displacement curve from a plush toy and (c) applies it to the animal picture. (d) When touching the paper card, the system renders the assigned force-displacement curve and creates the sensation of a softer surface.

\subsection{Sharing Haptic Properties between Remote Users}
\begin{figure}[t]
  \includegraphics[width=0.5\linewidth]{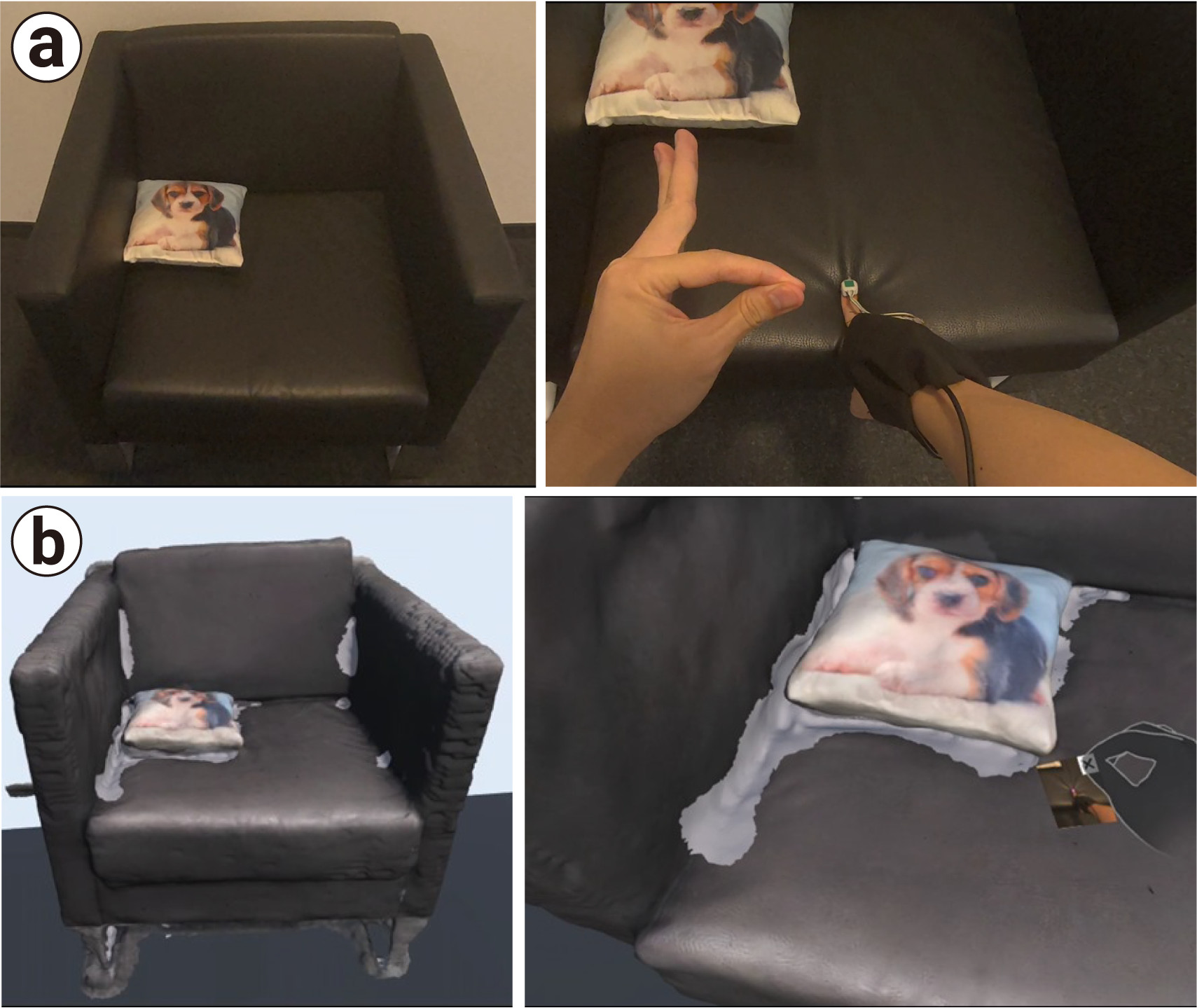}
  \centering
  \caption{HapticPipette enables remote users to share their haptic experiences. The user (a) captures the compliance of their sofa and (b) applies it to a 3D reconstructed mesh in a collaborative VR environment, which other users can interact with.}
  \label{fig:app_share}
\end{figure}

Today's applications for remote communication offer powerful audio-visual links; however, it remains difficult for users to share with remote people how an object feels. HapticPipette offers a new method for remote users to capture their local haptic experiences. Figure \ref{fig:app_share} depicts a user sharing the sofa they bought recently and their touch sensations. (a) The user captures the compliance of their sofa. (b) The user applies it to a 3D reconstructed mesh in a collaborative VR environment so that remote users can experience its visual and touch sensations.
\section{Limitations and Future Work}
As the first seamless capture interaction for non-linear forced-displacement behavior with a mobile and finger-worn setup in MR, HapticPipette focuses on only one-finger interaction. More detailed interactions should be explored to include multi-finger and multi-hand interaction.

While slight head movement is corrected for in our egocentric force-displacement measurement, the user is still advised to keep their head as steady as possible for accurate measurement. Future work should investigate even more robust 6 DoF camera tracking algorithms that perform accurately even under intense head and body movement. 

In the time-series data of our study, we observed that one trial of press/release is usually done within 5 seconds, hence capturing can be performed rapidly. While the capture method was easy to learn, some participants would have preferred touching some of the materials with more than one finger. Notably, the stapler and soap dispenser are usually pressed with multiple fingers or the palm. In contrast, our current setup only supports single-finger interactions for capture. Future work should investigate techniques to cover interactions that involve grasping with multiple fingers or the entire hand. While users were free to choose the exact timing of how they touched the objects, participants were asked to press/release the material at a moderate speed. For some materials, this was a bit slower than when they naturally interacted with the material; of note, this applied to the switch, which is usually pressed rapidly and touched only for a very short time. 
To ensure fully naturalistic touch exploration even for these objects, the processing speed should be further increased in future work.

Due to the color-based sensing, the green marker has to be always visible to the camera during the measurement. This can be demanding when the finger pushes a quite soft object like foam because the fingertip can become partly occluded by the deformed surface. The marker can also be occluded from the camera depending on the finger angle, so the user is advised not to hide the DIP joint from the camera. In addition, similar to other color-based tracking work, our measurement approach is affected by other green objects in the scene or a poorly lit environment.

Our user study has investigated 11 materials with a variety of different, non-linear responses, including materials that exhibit strong hysteresis. However, all materials were planar, and we only considered a limited range of thickness. Future work should investigate this method in more diverse conditions in terms of material, size, shape, curvature, and thickness.

Our user study did not investigate fully controlled angle, velocity, and force conditions. Future work should investigate how their different conditions affect the measurement results.

As the first step of HapticPipette, we focused on only the force-displacement response among various haptic characteristics. Future work could extend HapticPipette to other various haptic modalities, such as surface textures, force, and passive vibration. 
While our setup is already mobile and portable, further minimization of the prototype could be done in the future, such as ultra-thin interfaces for improved finger perception~\cite{withana_tacttoo_2018} and wireless communication between devices.
\section{Conclusion}
We have presented HapticPipette, a finger-based technique for seamlessly capturing objects' non-linear force-displacement profiles, integrated in real-time MR experiences with a fully mobile setup. The user can assign the captured haptic data to a virtual or real-world object to set its haptic response in an MR environment.
HapticPipette is based on three technical contributions: (1) a finger-based interaction that allows users to seamlessly capture haptic responses in MR environments, (2) a mobile and wearable setup that allows the user to freely move in a 3D space and start interactions with their familiar finger wherever they want, and  (3) egocentric force-displacement measurement, the first technique for capturing non-linear force-displacement curves of real-world objects by a finger-worn capacitive force sensor and a head-worn egocentric RGB-D camera. 
Results of the user study revealed that (1) the proposed egocentric force-displacement measurement approach could capture the force-displacement curves of 11 different materials with high accuracy, and (2) the proposed HapticPipette interactions are highly usable.
In three applications, we demonstrate how HapticPipette enables MR end-users and designers to (1) design the haptic response of virtual objects, (2) augment the haptic response of real-world objects, and (3) share haptic properties between remote users.

It is essential to note that, although we employed a fingernail-mounted vibrotactile actuator to demonstrate the application of captured data, the core contribution of this chapter focuses exclusively on the measurement bottleneck. The challenges of the rendering bottleneck, how to deliver these rich, high-fidelity sensations using compact hardware, are distinct issues that will be addressed in detail in Chapters~\ref{chapter_shaping_compliance} and ~\ref{chapter_double-sided}.

While HapticPipette successfully suggests a solid direction for acquiring authentic data for individual objects, relying solely on manual capture for every object in a complex environment remains labor-intensive.
This limitation highlights the \textit{generation bottleneck} addressed in this dissertation. To scale haptic experiences from individual objects to holistic scenes, we need a method to automatically populate the entire environment with appropriate haptic properties. The next chapter introduces our solution to this challenge.

\chapter{Scene2Hap: AI-Powered Generation of Scene-Wide VR Haptics from Scene Context}
\label{chapter_scene2hap}

\graphicspath{{\subfix{Chapter4_Scene2Hap/}}}

Building on the \textit{generation bottleneck} identified in the conclusion of Chapter~\ref{chapter_hapticpipette}, this chapter shifts the focus from manual measurement to automated scene-wide generation. To overcome the labor-intensive nature of object-by-object authoring, we propose Scene2Hap, an AI-powered pipeline to automatically populate entire environments with context-aware haptic properties\footnote{This chapter is derived from the original Scene2Hap publication~\cite{jingu2026scene2hap}. My primary contributions were the overall conception and implementation of the core Scene2Hap system, the whole process of User Study 1, and the technical implementation of User Studies 2 and 3. Accordingly, this dissertation focuses exclusively on the work reflecting my own contributions.}.

\section{Introduction}

\begin{figure}[t]
  \includegraphics[width=\linewidth]{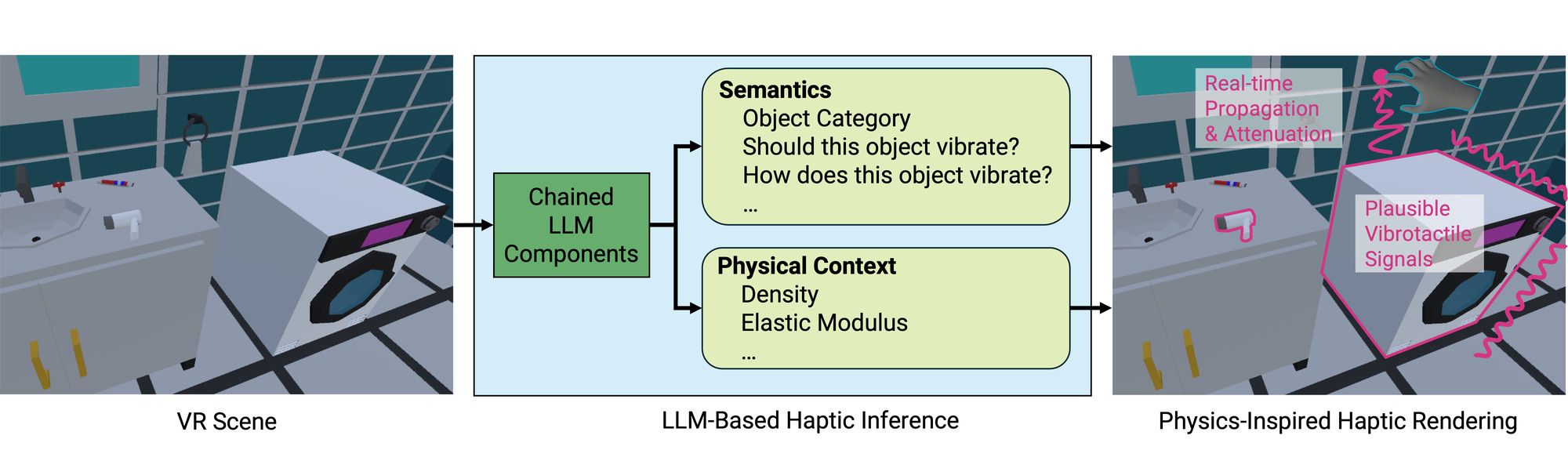}
  \centering
  \caption{Scene2Hap is an LLM-centered system that automatically generates vibrotactile feedback for full VR scenes. It combines LLM-Based Haptic Inference, which extracts semantics and physical context of objects from multimodal scene data, with Physics-Inspired Haptic Rendering, which models how vibrations propagate and attenuate across objects in the scene, based on their LLM-inferred properties and physical context.}
  \label{fig:teaser_scene2hap}
\end{figure}

Designing 3D virtual worlds can be a tedious and time-consuming process, considering the number and diversity of objects present in realistic VR scenes. 
To enable VR designers to generate these 3D virtual worlds in a scalable way, recent approaches have proposed using AI or LLMs to automatically design their visuals, audios, or behaviors for a full scene comprising multiple virtual objects~\cite{hollein_text2room_2023,singer_text--4d_2023,de_la_torre_llmr_2024,su_sonifyar_2024}. 

However, designing the \textit{haptic} properties of VR scenes remains challenging.
Researchers have proposed generative machine learning models to design haptic signals from manually formulated text prompts or from images, for instance, with generative adversarial networks~\cite{ujitoko_vibrotactile_2018,ujitoko_gan-based_2020} or LLMs~\cite{sung_hapticgen_2025,lim_chathap_2025}. While these studies provide valuable insights regarding the automatic generation of haptic signals, they do not encompass two aspects essential to supporting scene-wide haptics: Firstly, they do not leverage the full semantic information of objects present in the VR scene. For example, a pot in a kitchen scene might not vibrate if found in a cupboard, yet it might vibrate intensely when boiling water on a stove. 
Secondly, they do not consider the physical context of objects and the relationships between multiple objects in the scene. For example, if a smartphone buzzes on a table, the actual vibration felt by the user depends on where the user touches the table and on the table's material properties; vibrations attenuate more quickly on a leather table than on a glass table. We believe that understanding object semantics and physical scene context is crucial for advancing haptic design in VR.

To overcome these limitations, we propose \textbf{Scene2Hap}, an LLM-centered system that automatically designs object-level vibrotactile feedback of an entire VR scene based on the objects' semantic attributes and physical contexts. In this work, we specifically focus on generating vibrotactile signals -- the most frequently used form of haptic feedback in VR -- that are triggered by active sources in the VR environment, such as machines or vibrating objects.
For a given VR scene, Scene2Hap leverages a multimodal LLM to automatically estimate each object's semantics (e.g., whether and how the object vibrates) and material properties (e.g., density). It queries the LLM using the object's multimodal information present in the scene (e.g., images, name). We call this process \textit{LLM-Based Haptic Inference}. The inferred object properties are used to create a plausible audio signal, which is then used as a vibrotactile signal after passing through a low-pass filter with a cutoff frequency of 250 Hz. 
Scene2Hap furthermore calculates a realistic vibrotactile signal, felt at the specific point the user touches in the scene, by considering the object's physical context: neighboring objects and the propagation of vibration across objects depending on their LLM-estimated material properties. Rather than assigning fixed vibration signals, Scene2Hap modulates them in real time, based on the user’s touch location and the material properties inferred by the LLM. We call this process \textit{Physics-Inspired Haptic Rendering}. The system delivers independent vibration feedback to each hand through handheld vibrotactile devices.

Results from the study revealed that Scene2Hap could successfully infer the semantics and physical contexts of objects in VR scenes.

In summary, Scene2Hap proposes to consider scene-wide context for haptic rendering in VR,  providing LLM-based haptic inference and physics-inspired haptic rendering in a novel architecture. These contributions position Scene2Hap as a new direction for scalable haptic design -- one that links semantic inference with physics-inspired modeling to generate adaptive and realistic feedback for full VR scenes. We believe this hybrid approach can help make rich, real-time haptics a default capability in future virtual and mixed reality experiences.
The main contributions of this work are:
\begin{itemize}
    \item A novel system architecture, Scene2Hap, that automatically designs object-level vibrotactile feedback for full VR scenes by combining semantic inference and physics-inspired modeling.
    \item LLM-based haptic inference, which estimates semantic and material properties of virtual objects from automatically extracted multimodal scene data.
    \item Physics-inspired haptic rendering, which modulates vibrotactile feedback in real time based on inferred material properties, spatial arrangement, and user contact position.
    \item Empirical validation in a user study showing that Scene2Hap successfully estimates the vibration-related semantics and physical context of VR scenes. 
\end{itemize}

\section{Scene2Hap}
\label{sec:scene2hap}

\begin{figure*}[t]
\includegraphics[width=\linewidth]{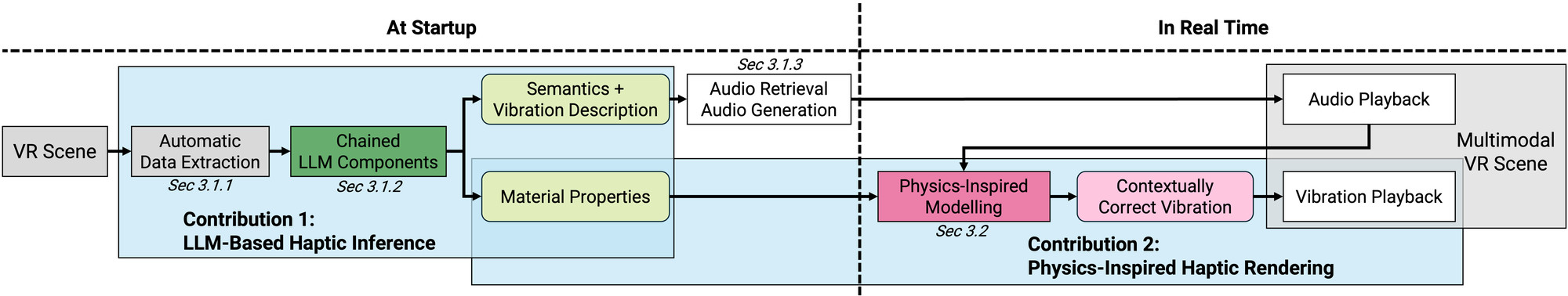}
  \centering
  \caption{Architecture of Scene2Hap: (1) At startup, LLM-Based Haptic Inference uses a sequence of LLM components to automatically infer each object's semantics, material properties, and vibratory behavior from multimodal information extracted from the VR scene. (2) During user interaction, Physics-Inspired Haptic Rendering generates contextually correct vibrotactile feedback in real-time based on the inferred objects' vibratory behavior, material properties, and spatial configuration in the scene. 
  }
  \label{fig:system}
\end{figure*}

Scene2Hap is an LLM-centered system that automatically designs object-level vibrotactile feedback for entire VR scenes, based on object semantics, physical properties, and spatial context. Its architecture is the first to use an LLM to extract information for haptic modeling from the VR scene, and uses this information for physics-inspired modeling for real-time user interaction. It operates at scale and without requiring manual authoring.

Scene2Hap begins by automatically extracting multimodal data from the existing VR scene. This data is used to drive a sequence of LLM components through prompt chaining. Their output provides the basis for two complementary strategies for haptic generation: (1) at startup, semantic descriptions of vibrating objects are used to retrieve or generate appropriate audios, which are then assigned to objects; and (2) during runtime, material properties, spatial relationships (represented as a contact graph), and pre-assigned audio signals are used to dynamically generate context-aware vibrations based on where the user is touching the scene.
This architecture enables the generation of plausible vibration signals for each vibrating object in the scene, and it allows for vibration to propagate to neighboring objects in the scene based on spatial arrangement and material properties. When the user touches objects using standard VR controllers, the contextually correct vibration is generated in real-time. Overall, this transforms visual-only scenes into multimodal experiences that reflect both the physical and semantic structure of the environment.

In the following sections, we first describe \textit{LLM-Based Haptic Inference}, which involves structured multimodal data extraction from VR scenes and prompt chaining using multimodal LLMs. This is followed by a brief description of how audio signals can be retrieved or generated. We then discuss how \textit{Physics-Inspired Haptic Rendering} employs the information inferred in the previous step for physics-inspired generation of vibrotactile output based on user actions, estimated material properties, and the object's context in the scene. A full system overview is shown in ~\autoref{fig:system}.

\subsection{LLM-Based Haptic Inference}
\label{sec:llm_haptic_inference}
Here we discuss the activities Scene2Hap performs at startup, once for the VR scene. This includes methods used for extracting data from VR scenes, and the tasks, purpose, and architecture of the chained LLM components we use, as each component is listed in ~\autoref{fig:system}. The quality of the resulting data is evaluated in Section \ref{sec:study1}.

\begin{figure*}[]
  \includegraphics[width=0.75\linewidth]{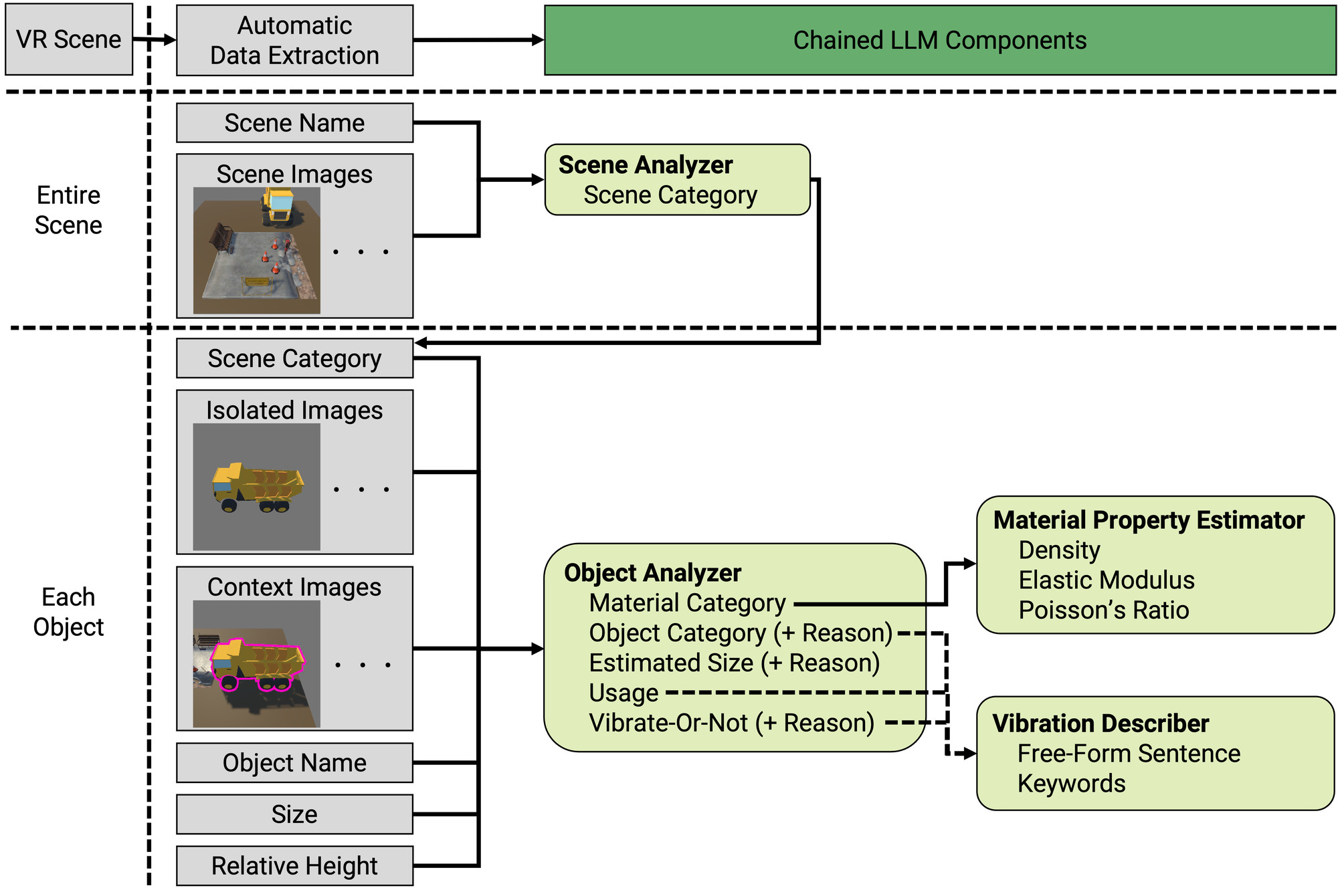}
  \centering
  \caption{LLM-based haptic inference estimates the haptic properties of virtual objects by using an LLM workflow comprising four chained LLM components: Scene Analyzer, Object Analyzer, Material Property Estimator, and Vibration Describer. The images show one specific example.}
  \label{fig:llm_architecture}
\end{figure*}

\subsubsection{Automatic Data Extraction}
\label{sec:automatic_data_extraction}
We use multiple strategies to collect information at different levels of abstraction. This includes \textit{Scene Information} (global context and aggregated scene attributes) to ensure that all LLM responses are contextually appropriate, and \textit{Object Information} (properties of individual objects) used to generate material properties and inform the semantics of the object's vibratory behavior. An overview of the data sources used can be found in Figure \ref{fig:llm_architecture}, in gray.

\vspace{0.5em}
\noindent \textbf{Scene Information.} Scene2Hap collects two high-level inputs to characterize the overall environment: the \textit{Scene Name} and a set of \textit{Scene Images}. Since the \textit{Scene Name} is developer-defined and often unreliable, we supplement it with \textit{Scene Images}, which are screenshots captured from multiple angles within the VR environment. Details on these angles are provided in the Implementation section below.

\vspace{0.5em}
\noindent \textbf{Object Information.} Scene2Hap collects visual and geometric information for each object to support semantic interpretation and material estimation. Two image types are used: the \textit{Isolated Image}, showing only the target object from multiple angles, and the \textit{Context Image}, captured from the same angles but including surrounding objects. In context images, a pink outline is automatically added to mark the target object to help the LLM visually disambiguate it. These visual inputs are used to identify what the object is and how it is used within the scene.

Alongside the images, Scene2Hap provides structured data. The \textit{Object Name} is a predefined label provided by the developer of the VR scene, often ambiguous or generic. The \textit{Size} consists of three numerical values in meters representing the dimensions of the object’s dominant surface—such as a tabletop of a table—by raycasting within the 3D mesh's bounding box and calculating its median values.
The \textit{Relative Height} gives the vertical offset between the object's bottom surface and the lowest object in the scene, which helps distinguish ambiguous elements—for example, identifying a flat surface labeled “Plane” as a floor rather than a wall or ceiling. 

\vspace{0.5em}
\noindent

\subsubsection{LLM Workflow and Components}
While the data that can be automatically extracted from a VR scene is rich, it requires further processing to be useful for haptic feedback design. Humans can intuitively infer which objects might emit vibrations or what materials they are likely made of, but such information is not explicitly available in the raw data. To bridge this gap, we automate the final step of data enrichment needed for full-scene haptic authoring through prompting a multimodal LLM.

To \textbf{inform the design of our architecture}, we initially experimented with a straightforward, simple prompt (cf.~\autoref{sec:appendix_prompt_baseline}). This takes the above extracted information as input and directly prompts the LLM to estimate whether the object vibrates, to indicate its material properties (size, density, Young’s modulus, and Poisson’s ratio), and to describe the object’s vibration using a free-form sentence and keywords.
We identified four major sources of incorrect results: 1)~The LLM usually did not consider object semantics in the scene context. For instance, a miniature toy truck was judged to vibrate as a real truck, despite its small size and positioning on a desk. 2)~Mechanical vibration originating from adjacent objects was wrongly considered as originating from the object itself. For instance, a mug on a desk was considered to vibrate, because \textit{"Mugs can vibrate when placed on a vibrating surface or due to external forces"}~. 3)~Generated vibration descriptions were often ambiguous, especially missing "what object" and "how" it vibrates. 4)~Object dimensions were often incorrectly assessed. Notably, zero thickness was often assumed for surfaces because Unity developers frequently use flat meshes with zero or close-to-zero thickness for boundary surfaces (e.g., floor, ceiling, wall).
Informed by these findings, we developed the final prompting scheme to explicitly analyze object semantics within the overall VR scene, to infer physically plausible dimensions despite potentially incorrect data in the VR scene, and to generate more specific vibration descriptions by explicitly considering the object category and its usage. 

Figure~\ref{fig:llm_architecture} illustrates the \textbf{final LLM workflow}. To ensure simplicity and maintainability of the LLM-based system\footnote{https://www.anthropic.com/engineering/building-effective-agents}, our architecture adopts prompt chaining using four LLM components, each responsible for a specific subtask: the \textit{Scene Analyzer} infers the global context of the scene, the \textit{Object Analyzer} identifies relevant object semantics, the \textit{Material Property Estimator} predicts likely material attributes, and the \textit{Vibration Describer} generates corresponding haptic descriptors. Each component is prompted using a template (see ~\autoref{sec:appendix_prompt}) that is automatically populated with multimodal information collected from the scene, as described in Section \ref{sec:llm_haptic_inference}.
The final output is a structured JSON object containing estimated semantic, material, and haptic properties, which is returned to the VR system for use during runtime haptic rendering.
Next, we provide a detailed overview of all components:

\vspace{0.5em}
\noindent \textbf{Scene Analyzer.}
This component provides high-level contextual information for all subsequent prompts. It receives multimodal inputs: the \textit{Scene Name} (a potentially ambiguous textual label) and multiple \textit{Scene Images} (captured from different viewpoints in the VR environment). Based on these, it outputs a textual \textit{Scene Category}, which represents the estimated type of scene (e.g., kitchen, office, workshop). This output is inserted into all downstream prompts to help improve their relevance and accuracy.

\vspace{0.5em}
\noindent \textbf{Object Analyzer.} 
The purpose of this component is to infer detailed semantic and contextual information about each object, which is used in more refined downstream prompts. It receives a combination of structured and multimodal inputs. The \textit{Scene Category}, as determined by the Scene Analyzer, as well as \textit{Isolated Images} and \textit{Context Images}. These are complemented by textual information including \textit{Object Name}, \textit{Size}, and \textit{Relative Height}, as discussed in Section \ref{sec:automatic_data_extraction}. 

The Object Analyzer outputs several attributes: a textual \textit{Object Category} and \textit{Material Category}, an \textit{Estimated Size} (in the same format as the input size) with adjustments if the raw values are implausible for the inferred category, a \textit{Usage} description capturing how the object is likely used within the scene, and a boolean \textit{Vibrate-Or-Not} label indicating whether the object should produce vibration. For selected attributes such as category, estimated size, and vibration status, the component also provides brief justifications. This additional reasoning is necessary for interpreting and validating the component’s outputs, especially in cases where corrections are applied. For example, it is common in VR scenes to model large boundary surfaces like walls or floors with near-zero thickness; in such cases, the LLM replaces physically unrealistic size values (e.g., 0.001 m) with plausible defaults consistent with the inferred object category.

The prompts for this component are designed to support reasoning based not only on object identity and scene context but also on physical plausibility, including the object's realism -- e.g., is it a toy car or a real car? -- and its potential to vibrate. In particular, the component is allowed to infer vibration behavior even for inactive objects --such as power tools that are currently off -- if it is likely that they would vibrate in interactive scenarios. This enables more complete coverage in haptic design. The output of this component is used to prompt the final two components and also provide the physics-inspired modeling step with information about object size.

\vspace{0.5em}
\noindent \textbf{Material Property Estimator.}
This component receives \textit{Material Category} as input and outputs its material properties (\textit{Density}, \textit{Elastic Modulus}, \textit{Poisson's Ratio}) in numerical values. These values are used to calculate vibration propagation in Section \ref{sec:physics-inspired_rendering}.

\vspace{0.5em}
\noindent \textbf{Vibration Describer.}
This component activates only for objects marked as vibratory (\textit{Vibrate-Or-Not} = true). It receives the object’s \textit{Usage} as input and produces two types of textual outputs describing how the object should vibrate: \textit{Free-Form Sentence}, used for audio generation, and \textit{Keywords}, combining an \textit{Object Category} and a verb, used for audio retrieval.

These outputs support the creation or selection of suitable vibration and sound profiles to match the inferred object behavior in context.

\subsubsection{Audio Retrieval or Generation}
The output of the \textit{Vibration Describer} is used for identifying or generating an appropriate audio file for a vibrating object. We considered using dedicated text-to-haptics generation models (e.g.,~\cite{sung_hapticgen_2025}); however, this would have increased the complexity of our system, as it would also require generating temporally synchronized audio, which is challenging. Basing the vibrotactile signals on the corresponding audio enables audio-tactile synchronization. We do not claim any contribution in this area, but instead build on the strong work by~\cite{kreuk_audiogen_2023}. 
\subsection{Physics-Inspired Haptic Rendering}
\label{sec:physics-inspired_rendering}
The LLM-based haptic inference described above estimates semantically and contextually appropriate properties of vibration sources and surrounding objects. Scene2Hap uses this information in a physics-inspired model to compute vibration propagation and attenuation in real time according to the distance from the source, the positions of objects, and the user's point of contact. This allows the resulting vibrotactile feedback to reflect the material properties and spatial relationships between objects.

This simplified propagation model was theoretically formulated and developed by my collaborators~\cite{jingu2026scene2hap}, while I contributed to its overall conception, technical implementation, and integration within the core Scene2Hap system.

\section{Implementation}
We implemented the Scene2Hap concept in our system prototype as follows: 

\vspace{0.5em}
\noindent \textbf{VR Experience.}
We implemented all VR scenes in Unity3D and ran them on a Meta Quest Virtual Reality headset. The Unity scene calculates the contact graph and propagation ratio in response to the user interaction at an interactive frame rate of 50 Hz, including the update of vibration signals. This calculation uses only Unity functions and is applicable to both static and moving objects.

\vspace{0.5em}
\noindent \textbf{Client/Server.}
Scene2Hap adopts a client-server model via HTTP communication. An HTTP client implemented in Unity collects multimodal information on VR scenes or objects and sends this information to the server built with the Python Flask framework. The server prompts the LLM to process this information to estimate semantics and physical context and sends its response back to the client.
Our current implementation runs both the Unity client and Python server on a Windows 10 PC with an NVIDIA GeForce RTX 4090 GPU.
All testing and evaluation for this paper were conducted on this machine.

\vspace{0.5em}
\noindent \textbf{Collecting Multimodal Information.}
We automatically collect multimodal information for the scene and each object within the Unity scene, as needed for haptic inference  (Section \ref{sec:llm_haptic_inference}). Textual (\textit{Scene Name}, \textit{Object Name}) and numerical (\textit{Size}, \textit{Relative Height}) information is obtained by accessing each object's metadata. For \textit{Isolated Images}, the system automatically moves the camera object in the Unity scene and takes eight images of the entire target object at a 45-degree angle from above and below, rotating the camera in the horizontal plane by 90-degree increments. The camera renders only the target object. For \textit{Context Images}, the system takes the target object with surrounding objects at the same angles as \textit{Isolated Images}. Here, the system casts a ray from the camera object to the target object and culls objects that hit the ray. For \textit{Scene Images}, the system takes four images at a 45-degree angle from above, rotating the camera in the horizontal plane by 90-degree increments. Here, the system calculates the center of all the existing objects in the scene. Similar to  \textit{Context Images}, the system culls objects that are between the camera and this center point. 
This culling process sometimes results in unnatural culling of nearby objects or, conversely, in showing objects in the way, due to the variety of the scene arrangement. While it is not critical in our evaluations, this issue could be addressed in future work with a more advanced algorithm.
We used a Unity asset\footnote{\url{https://assetstore.unity.com/packages/tools/particles-effects/quick-outline-115488}} to add a pink outline to the object in context images.
The outline sometimes does not completely enclose the object, depending on the setting of the target object in a VR scene. To deal with this case, the LLM is instructed to focus on the object in context images that most resemble the object shown in isolated images. 

\vspace{0.5em}
\noindent \textbf{LLM Workflow.}
We implemented an LLM workflow inside the Python server using the OpenAI API (GPT-4o, the model temperature was set to 0.2) and the LangChain framework\footnote{\url{https://www.langchain.com/}}. The multimodal information sent from the Unity client is organized into a format that can be fed into this LLM workflow.
LLM-based haptic inference takes around 9--12 seconds per object in the current setup, based on Study 1’s measurement result.

\vspace{0.5em}
\noindent \textbf{Audio Retrieval/Generation.}
We used Freesound API\footnote{\url{https://freesound.org/}} for an external web-based audio database in audio retrieval and used AudioGen~\cite{kreuk_audiogen_2023} (model = AudioGen-Medium-1.5B\footnote{\url{https://huggingface.co/facebook/audiogen-medium}}) for a text-to-audio model in audio generation, running on the same PC as the Unity client and Python server do.
AudioGen requires a GPU with at least 16 GB of memory\footnote{https://github.com/facebookresearch/audiocraft/blob/main/docs/AUDIOGEN.md}.

\begin{figure}[H]
    \centering
    \includegraphics[width=\textwidth]{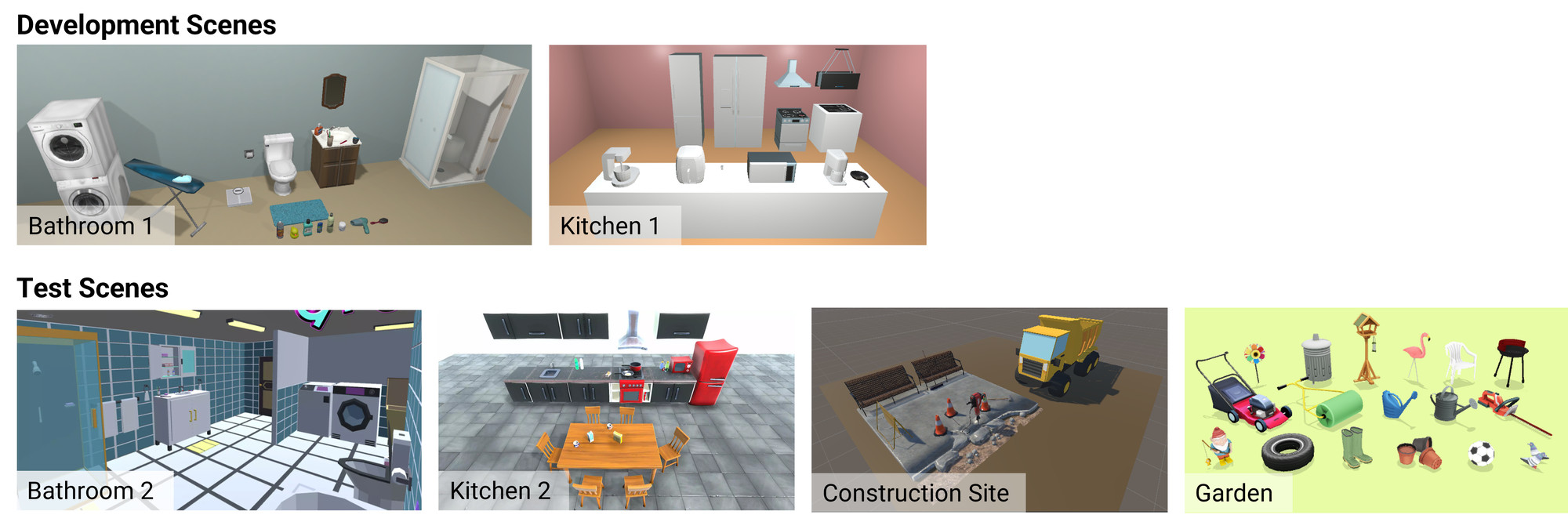}

    \vspace{0.5em} 
    \scriptsize
    \centering

    \urlstyle{same}
    
    \begin{tabularx}{\textwidth}{|p{0.2cm}|p{1.4cm}|p{1.5cm}|p{0.8cm}|>{\arraybackslash}X||p{1.4cm}|p{1.5cm}|p{1.2cm}|}
        \hline
        \textbf{} & \textbf{Scene} & \textbf{Scene Name}\newline(defined by the downloaded scene) & \textbf{Number\newline of\newline Objects} & \textbf{Modifications} & \textbf{Estimated\newline Scene\newline Category} & \textbf{Correctness Rating} \newline(Avg (SD) on 5-point Likert scale) & \textbf{Processing\newline Time}\newline (in s) \\ \hline \hline
        
        \multirow{2}{*}[-2ex]{\rotatebox[origin=c]{90}{\textbf{Development}}} & Bathroom 1\newline\cite{scene_bathroom_1} & \url{bathroom_and_laundry_showcase}  & 34 & --- & Bathroom & --- & --- \\ 

        \cline{2-8}
        
        & Kitchen 1\newline\cite{scene_kitchen_1} & Demo & 20 & Added a \textit{pan roasting meat} on the heater, a \textit{pan} and a \textit{miniature refrigerator} on the desk.\newline Removed a \textit{washing machine} and a \textit{dryer} that were already included in this scene. & Kitchen & --- & --- \\ \hline \hline
        
        \multirow{4}{*}[-8ex]{\rotatebox[origin=c]{90}{\textbf{Test}}} & Bathroom 2\newline\cite{scene_bathroom_2} & Demo & 36 & Added an \textit{electric toothbrush} and a \textit{hair dryer}.\newline Combined separate ceiling, wall, and floor \textit{panels} into one object. & Bathroom & 4.90 (0.32) & 415 \\

        \cline{2-8}
        
        & Kitchen 2\newline\cite{scene_kitchen_2} & Presentation & 44 & Added a \textit{pan} and a \textit{toy truck} on the desk.\newline Combined separate floor \textit{panels}. & Kitchen & 5.0 (0.00) & 491 \\

        \cline{2-8}
        
        & Construction\newline Site\newline\cite{scene_construction} & DemoScene & 14 & Added a \textit{truck} and a \textit{brown plane} under the truck as a ground. & Construction\newline Site & 4.70 (0.48)  & 132 \\

        \cline{2-8}
        
        & Garden\newline\cite{scene_garden} & objects1 & 23 & --- & Backyard & 4.10 (1.10) & 237 \\ \hline
    \end{tabularx}
    
    \caption{Two scenes were used for developing the prompts for our LLM-based haptic inference module, and four test scenes for evaluation. The table includes detailed information for each scene. Empirical results show that the scene category was correctly estimated regardless of the inappropriate scene names defined in the downloaded scenes. Processing time is the time required to complete the LLM-based haptic inference for the entire scene.}
    \label{fig:study_llm_table}
\end{figure}

\section{Evaluation of LLM-Based Haptic Inference}

\label{sec:study1}
This study aims to evaluate how correctly the proposed LLM-based haptic inference can infer the attributes of each object in the scene. We evaluate this in two ways: (1) attributes that leave room for subjective interpretation (scene, object, and vibration description) were evaluated by human raters in an online study; (2) attributes that could be assessed objectively (physical material properties including density, elastic modulus, Poisson's ratio) were assessed by comparing to known data from the literature.

\vspace{0.5em}
\noindent \textbf{VR Scenes.}
For this study, we have selected six Unity scenes downloaded from the Unity Asset Store\footnote{\url{https://assetstore.unity.com/}}, as shown in Figure \ref{fig:study_llm_table}. We selected these scenes following three main criteria:  (1) the scene includes multiple objects that are likely to vibrate and others that are not likely to vibrate; (2) the scene depicts a realistic setting, including typical objects that are commonly used in this setting; (3) the scene includes a moderate number of virtual objects ($< 50$) to remain feasible within the scope of the study. The selected scenes cover diverse VR scene settings and corresponding objects: bathroom, kitchen, construction site, and garden. We kept the scenes unmodified, but made three minor changes:  First, we adjusted the overall scale of each scene to be close to that of real-world environments, as usually done by VR designers, helping our system correctly judge the size information of each object. Second, we added a small number of objects to evaluate the capability of our LLM-based haptic inference in understanding object semantics with even more challenging conditions (i.e., Pan and Truck in different usage contexts, respectively) or to make the scene appear more natural (i.e., brown plane in Construction Site scene), as summarized in Figure \ref{fig:study_llm_table}. Third, we removed a few common objects that were already present in another scene and combined some unconventionally divided elements (e.g., individual floor panels) into a single object (floor) to focus on a more meaningful evaluation.

We used two scenes (Bathroom 1, Kitchen 1) as scenes during development, for iteratively developing our LLM architecture and refining the prompts. The remaining four scenes were held out and remained unseen to be used for the evaluation of the system. 
None of the objects in the development scenes were included in the test scenes. We also measured the time to complete the whole haptic inference in each scene, as shown in Figure \ref{fig:study_llm_table}.

\begin{table*}[]
    \centering
    \scriptsize

    \begin{tabularx}{\textwidth}{|p{3.5cm}||X|X|X|X||X|X|}
        \hline
          & \textbf{Object\newline Category}\newline (Avg (SD)) & \textbf{Material\newline Category}\newline (Avg (SD)) & \textbf{Usage}\newline(Avg (SD)) & \textbf{Vibrate-Or-Not}\newline (Avg (SD)) & \textbf{Free-Form\newline Vibration\newline  Description}\newline (Avg (SD)) & \textbf{Keyword\newline Vibration\newline  Description}\newline (Avg (SD)) \\ \hline \hline
         
        All Objects (30) & 4.51 (1.21) & 4.21 (1.26) & 4.51 (1.20) & 4.12 (1.42) & 3.63 (1.47) & 3.61 (1.52) \\ \hline \hline
        Correct Objects (24) & 4.88 (0.48) & 4.33 (1.13) & 4.83 (0.59) & 4.61 (0.87) & 4.30 (0.86) & 4.34 (0.90) \\ \hline
        Hard-to-Judge Objects (3) & 4.80 (0.48) & 4.80 (0.48) & 4.83 (0.38) & 3.23 (1.48) & 3.07 (1.46) & 2.90 (1.45) \\ \hline
        Incorrect Objects (3) & 1.27 (0.91) & 2.63 (1.61) & 1.57 (1.38) & 1.10 (0.40) & 1.30 (0.79) & 1.13 (0.35) \\ \hline
    \end{tabularx}
    
    \caption{Participants' ratings of the correctness of LLM output on a 5-point Likert scale (1=fully incorrect -- 5=fully correct). The results show that the LLM-based haptic inference successfully infers the semantics of diverse virtual objects in alignment with human raters for most objects.}
    \label{fig:study_llm_result}
\end{table*}

\vspace{0.5em}
\noindent \textbf{Online Questionnaire.}
We created an online questionnaire that gathered participants' subjective assessment of how correct they considered the results of LLM-based haptic inference on the test scenes to be. Participants assessed both the correctness of results pertaining to the entire VR scene and to the individual objects in the scene. 
For each scene, the questionnaire provided the multimodal information that was actually fed into the LLM (\textit{Scene Name}, four \textit{Scene Images}). It instructed the participants to rate the correctness of the estimated \textit{Scene Category} on a 5-point Likert Scale (1=fully incorrect -- 5=fully correct). 
Similarly, for each object, the questionnaire provided multimodal information fed into the LLM (\textit{Scene Category}, eight \textit{Isolated Images}, eight \textit{Context Images}, \textit{Object Name}). Participants had to rate on a 5-point Likert Scale the correctness of the estimated \textit{Object Category + Reason}, \textit{Material Category}, \textit{Usage}, and \textit{Vibrate-OR-Not + Reason}. If \textit{Vibrate-OR-Not} was true, we further asked participants to rate the correctness of the \textit{Free-Form Sentence} and of the \textit{Keywords} for vibration description. As the total number of objects present in all scenes would have exceeded the scope of the questionnaire, we selected a total of 30 objects that met at least one of these criteria: (1) the object was estimated to vibrate in the scene, (2) the object is in contact with another object that is estimated to vibrate, or (3) the object was added or modified by the experimenter for a deeper evaluation of our proposed architecture, as summarized in Figure~\ref{fig:study_llm_table}. The questionnaire did not cover \textit{Size}, \textit{Relative Height}, or \textit{Estimated Size} because these numerical values were hard for the raters to judge intuitively from images alone.  

\vspace{0.5em}
\noindent \textbf{Participants.}
We recruited 10 participants (aged 24 to 34; 6 identified as male, 4 as female). The online rating procedure took approximately one hour.

\vspace{0.5em}
\noindent \textbf{Results and Discussion.}
Participants rated the LLM-inferred \textit{Scene Categories} as highly correct (AVG = 4.68, SD = 0.67). Considering that most of the \textit{Scene Names} defined by the downloaded Unity scenes did not match the estimated scene category, as seen in Table \ref{fig:study_llm_result}, this result indicates that the \textit{Scene Analyzer} component can effectively estimate the semantics of VR scenes based on their multimodal information. 

Table \ref{fig:study_llm_result} shows an aggregated view of the correctness ratings of the LLM-inferred object properties. 
The first row of Table \ref{fig:study_llm_result} lists the average response for all objects. Averaged over all objects, the ratings indicate that the LLM could correctly infer \textit{Object Category}, \textit{Material Category}, \textit{Usage}, and \textit{Vibrate-Or-Not}, with scores well beyond 4 on the 5-point Likert scale. The free-form and keyword descriptions of vibrations received slightly lower ratings of around 3.6.

A deeper analysis of individual objects revealed that objects can be subdivided into three main clusters: for the vast majority of objects (24/30, see Supplementary Materials of original publication~\cite{jingu2026scene2hap}), the LLM has provided \textit{correct} results that on average were rated between correct (4) and highly correct (5) for all items (average ratings between 4.30--4.88). This includes the demanding semantic assessment of whether the object can vibrate or not (AVG = 4.61, SD = 0.87) and the description of the vibration using free text (AVG = 4.30, SD = 0.86) and keywords (AVG = 4.34, SD = 0.90). These results indicate the \textit{Object Analyzer} and \textit{Vibration Describer} components can effectively estimate the semantics of various objects based on their multimodal information, including new types of scenes (Construction Site, Garden) that were not used during the development process.

A second, much smaller cluster comprised 3 objects that were clearly \textit{incorrectly} estimated by the LLM (average ratings between 1.10 -- 2.63), see the last row of Table \ref{fig:study_llm_result}. All these 3 objects were variations of the same Hand Towel Rack object present in the Bathroom 2 scene with the same geometry. Their object categories were mistakenly estimated as "shower head" or "hair dryer" probably due to their similar appearance when looking at the object from the side. This misrecognition of the object category has led to consistently low ratings by all participants for all items belonging to these 3 objects.

A final cluster comprised three objects that turned out to have vibration properties that are \textit{hard-to-judge} even for humans. Participants were split in their assessment of whether these objects ("frying Pan" and  "saucepan" objects on the heater and "stove oven" in Kitchen 2 scene) should vibrate or not in the scene. This led to very differing ratings with a high standard deviation for \textit{Vibrate-Or-Not} (AVG = 3.23, SD = 1.48) and for both vibration descriptions of \textit{Free-Form Sentence} (AVG = 3.07, SD = 1.46) and \textit{Keywords} (AVG = 2.90, SD = 1.45). This split was somewhat expected because these cases were hard to judge: whether pans vibrate on the heater depends on multiple factors, such as the heat intensity, what food or liquid is to be cooked, and in what quantity. 
Note that for the other properties (\textit{Object Category}, \textit{Material Category}, \textit{Usage}),  the \textit{Object Analyzer} component worked appropriately even in the case of \textit{hard-to-Judge} objects.

Interestingly, the LLM was able to understand the advanced semantics of virtual objects in scenes. For instance, the truck object with the same (but differently scaled) 3D model was successfully recognized as a "dump track" in the Construction Site scene and as a "miniature toy truck" in the Kitchen 2 scene, probably because our module explicitly made the LLM consider object semantics based on its size. Also, the pan object with the same geometry in the Kitchen 2 scene was recognized as "it should vibrate" when placed on the heater because "\textit{The frying pan may vibrate slightly due to the heat from the stove when cooking}". In contrast, it was recognized as "it should not vibrate" when put on the table because "\textit{A frying pan does not typically vibrate unless it is on a heat source}". The authors consider this LLM's response a correct assessment, and considering the split ratings provided by study participants, this may indicate the LLM can even outperform human judgment in selected cases. Overall, these findings show the great potential of LLMs in automatic haptic design that considers the diverse semantics of objects.

\section{Discussion}

The study confirmed that the system can accurately infer semantic and physical attributes of virtual objects based on automatically extracted multimodal scene data. This includes nuanced interpretations of object use and context that go beyond what conventional rule-based systems or object metadata can provide.

A unique strength of Scene2Hap lies in its system architecture, which combines LLM-based inference with physical modeling. At its core, the system asks two distinct questions about each object in the scene: “How does it vibrate?” and “What are its material properties?”. The answer to the first question is used to retrieve or generate an audio file representing the object’s vibration. The answer to the second provides material properties such as density and stiffness, which are used in a physical model to determine how vibration propagates across connected surfaces. This model is then used to modulate and attenuate the live audio stream in real time, so that users feel the vibration that is appropriate to the location and material they are touching. This unique combination of semantic reasoning and real-time physical modeling enables Scene2Hap to generate haptic feedback that is adaptive, coherent, and requires no manual tuning.

This architecture provides practical benefits for VR designers. Scene2Hap enables rapid deployment of haptic experiences without requiring manual parameter tuning or specialized domain knowledge. It allows VR creators to build rich, multimodal environments at scale—even in scenes with many complex objects—making haptic feedback more accessible as a design material.

Scene2Hap has several limitations. 
First, object semantics are currently limited to scene-level use and binary vibration behavior; future work could support richer object states, part-level reasoning, or event-based triggering. Second, while our physical model supports real-time propagation, it assumes simplified geometries and the vibration propagation to only neighboring objects. It may benefit from higher-fidelity models if performance allows. Third, while audio quality is dependent on retrieval/generation methods, which are outside our scope, future work could provide quality control through advanced LLM-based selection strategies or integrate alternative automatic haptic generation methods (e.g., ~\cite{sung_hapticgen_2025}) into the Scene2Hap pipeline. 
Fourth, the system's performance is dependent on the specific LLM used (we used GPT-4o). While we mitigate potential non-deterministic outputs with a low temperature, we anticipate that future models will enhance accuracy and processing speed. This advancement may also resolve limitations regarding input data, potentially achieving robust performance with fewer text or image inputs than currently used.
Lastly, our approach was specifically designed for experiencing haptic vibrations that are triggered by mechanisms, machines, or other active sources in a VR scene. 
This approach can also be applied for a wider range of expressive VR scenes, such as rendering the floor-shaking resonance of a virtual music concert or rendering symbolic haptic feedback for magical effects.
In future work, we hope to extend the approach to haptic experiences caused by user interaction, ranging from material properties, like friction or texture, to abstract feedback such as subtle UI confirmation pulses.
\section{Conclusion}
We present Scene2Hap, an LLM-centered system that automatically designs object-level vibrotactile feedback for entire VR scenes based on the objects' semantic attributes and physical context.
Scene2Hap comprises two main technical contributions: LLM-based haptic inference and physics-inspired haptic rendering.
Scene2Hap performs LLM-based haptic inference that employs a multimodal large language model to estimate the semantics and physical context of each object, including its material properties and vibration behavior, from the multimodal information present in the VR scene. 
This semantic and physical context is then used to create plausible vibrotactile signals by generating or retrieving audio signals and converting them to vibrotactile signals.
For the more realistic spatial rendering of haptics in VR, Scene2Hap performs physics-inspired haptic rendering in real-time that calculates the propagation and attenuation of vibration signals from their source across objects in the scene, considering the estimated material properties and physical contexts, such as the distance and contact between virtual objects.
Results from the study confirmed that LLM-based haptic inference could successfully understand the semantics and physical contexts of various objects in VR scenes. 

While this chapter presents an end-to-end system that addresses the \textit{generation bottleneck}, the capabilities of the rendering interface remain a separate challenge. 
In this chapter, we relied on standard controller vibration, which provides limited spatial detail and cannot render rich, high-resolution haptic cues. This limitation highlights the final challenge: the \textit{rendering bottleneck}. 
The subsequent chapters address this by introducing novel hardware interfaces, specifically electrotactile compliance rendering (Chapter~\ref{chapter_shaping_compliance}) and double-sided actuation (Chapter~\ref{chapter_double-sided}), designed to deliver high-resolution compliance and grasping cues in a compact form factor.
\chapter{Electrotactile Compliance Illusion: Rendering Compliance in Different Shapes in Compact Form Factor}
\label{chapter_shaping_compliance}

\graphicspath{{\subfix{Chapter5_Shaping/}}}

Addressing the \textit{rendering bottleneck} introduced in the previous chapter requires overcoming the inherent limitations of mechanical actuation. While conventional vibrotactile actuators offer excellent mobility, they struggle to combine high spatial resolution with a flexible form factor. Mechanical vibration propagates across the skin, making it difficult to render localized shapes, and the rigid nature of actuators hinders their seamless integration into thin interfaces.

To resolve these challenges, this chapter introduces novel on-skin rendering interfaces building on electrotactile stimulation technology. We specifically target compliance, a fundamental property identified in Chapter~\ref{section_related_compliance}. By leveraging the capability of electrotactile interfaces to be printed as thin, flexible arrays, we aim to render spatially shaped compliance cues without adding mechanical bulk.

\section{Introduction}

\begin{figure}[t]
  \includegraphics[width=\linewidth]{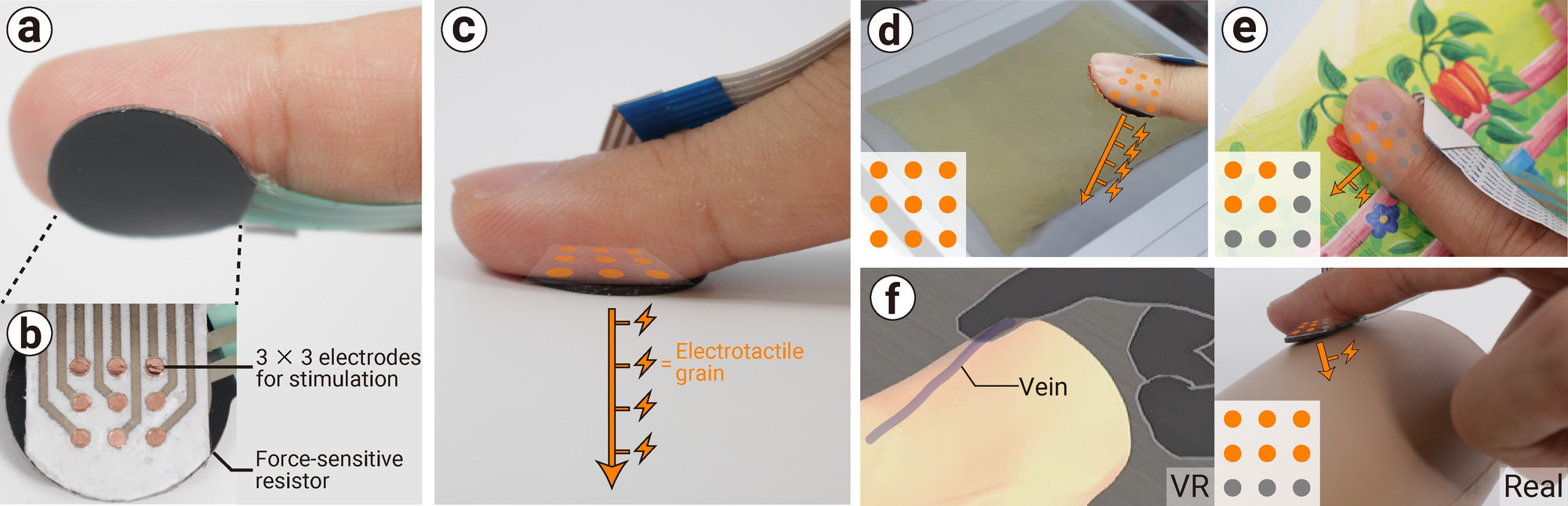}
  \centering
   \caption{We propose a grain-based electrotactile compliance illusion that makes a rigid surface feel more compliant when pressed. Using (a) a thin and flexible finger-worn interface, (b) comprising a 3 $ \times $ 3 electrode array and a force-sensitive resistor, (c) the illusion renders compliance by generating a set of short pulses (e.g., electrotactile grain) in response to finger force changes. This electrotactile approach enables rendering compliance of virtual objects \textit{in specific shapes} in a \textit{mobile} form factor for (d) touch screens, (e) physical illustrations, and (f) virtual reality.}
  \label{fig:teaser_shaping}
\end{figure}

Haptic information of an object is essential for users to capture the object's features that are not conveyed by visual information alone~\cite{culbertson_haptics_2018}. Compliance, the degree of displacement under applied force~\cite{bergmann_tiest_cues_2009}, is especially pivotal in determining the material perception (e.g., elasticity, softness, depth of displacement) when touching an object~\cite{srinivasan_tactual_1995,bergmann_tiest_cues_2009}. Therefore, reproducing compliance greatly helps users experience the materiality of virtual objects, for instance in virtual reality or on graphical touch screens. It can also help augment or modify the perceived materiality of physical objects, contributing to a growing area of tactile augmented reality.
Researchers have presented various approaches for rendering compliance with artificial haptic cues, including kinesthetic cues~\cite{srinivasan_tactual_1995}, tactile cues~\cite{okamura_reality-based_2001}, and pseudo-haptics~\cite{punpongsanon_softar_2015}. The grain-based vibrotactile compliance illusion~\cite{kildal_3d-press_2010} is a widely used approach that renders compliance by generating a short mechanical vibration (called a grain) in response to changes in force. This illusion stems from the observation that vibration is generated when a real object compresses under force, and it can be a useful haptic cue to make a user obtain a sense of pressing a compliant object~\cite{kildal_3d-press_2010}. Grain-based virtual compliance is one of the most promising approaches because it can express various compliant materials with adjustable parameters~\cite{strohmeier_barefoot_2020, kildal_3d-press_2010} and requires only a simple interface comprising an off-the-shelf vibrotactile actuator and a force sensor.\par

Despite its high potential, vibrotactile stimulation has two major limitations in rendering compliance: Firstly, the spatial resolution in tactile stimuli is low, as it is hard to localize vibration. Therefore, vibrotactile approaches have always rendered compliance on an entire object or surface, rather than providing localized cues. This is a critical issue in reproducing compliance, considering real-world compliant objects have various sizes and shapes, and the user touches them with different areas of the finger pad.
Secondly, due to the mechanical actuation involved, vibrotactile actuators are typically rigid and rather bulky. This challenges their integration into body-worn or epidermal devices of advanced form factors and, more generally, into very thin or deformable objects.\par

To tackle these issues, we propose a novel \textbf{grain-based electrotactile compliance illusion}. Inspired by the classical grain-based vibrotactile compliance illusion~\cite{kildal_3d-press_2010}, it creates the illusion of a compliant surface when a rigid surface is pressed, by generating a set of electrical pulses (we call this an electrotactile grain) in response to the force changes. In contrast to the vibrotactile compliance illusion, it uses a fundamentally different form of tactile stimulation, passing a small amount of current from electrodes in contact with the skin to directly stimulate subdermal sensory nerves~\cite{kajimoto_electro-tactile_2016}. Our electrotactile approach not only enables rendering holistic compliance on the entire interface, but it leverages the localized sensation of electrotactile stimuli to also render compliance in a set of basic shapes, such as large or small squares, horizontal or vertical lines. In addition, the electrotactile interface can be realized in a thin and flexible form factor, by printing with conductive ink~\cite{withana_tacttoo_2018}. 
Another advantage of electrotactile stimulation compared with vibrotactile stimulation is that electrotactile stimulation has considerably lower energy consumption~\cite{yem_comparative_2017} and is silent.

This paper first introduces the principle underlying the electrotactile illusion and establishes the design space of stimulation parameters (grain, pulse, electrode) for creating the illusion.
To achieve it in actual use cases, we have fabricated a 770 \micro m thin and flexible finger-worn device that combines a 3 $ \times $ 3 electrode array with a force-sensitive resistor (FSR). The electrodes and sensor are connected to a standalone low-latency control circuit, which triggers the electrotactile actuation based on the changes in force. We present detailed technical stimulation parameters and the implementation of the device.

Results from a user study confirmed three fundamental findings of grain-based electrotactile compliance illusion: our approach can (1) create virtual compliance; (2) adjust the magnitude of perceived compliance with at least 4 grain levels and 4 electrode conditions; and (3) render compliance with 5 different shapes (large/small squares, horizontal/vertical lines, triangle). Furthermore, based on qualitative feedback from participants, we discuss qualitative aspects of the sensation elicited by the electrotactile illusion.

In three applications, we demonstrate how this approach can produce virtual compliance with shapes for interaction in augmented and virtual reality and in graphical user interfaces. Our examples (1) augment physical objects with virtual compliance, e.g., illustrations in a book, (2) render compliance of graphical elements during interaction on a touch screen, e.g., items on a shopping website, and (3) render the compliance of visual objects in virtual reality environments, e.g., to help dermatology students experience a feel of different skin softness in VR simulation.

In summary, this paper makes the following contributions:
\begin{enumerate}
    \item A novel grain-based electrotactile compliance illusion for rendering compliance in adjustable shapes, through a thin, lightweight, and flexible finger-worn interface.
    \item A technical design space of stimulation parameters (grain, pulse, electrode) for creating the illusion and empirical validation of the effects of parameters: adjustability of the compliance magnitude, perceived shapes, and qualitative description of the elicited sensation.
    \item Demonstration of the illusion in example applications that enhance interactions on physical objects, on touch screens, and in virtual reality.
\end{enumerate}
\section{Grain-Based Electrotactile Compliance Illusion}
In this section, we describe the principle and the stimulation parameters.

\begin{figure*}[t]
    \centering
    \includegraphics[width=\linewidth]{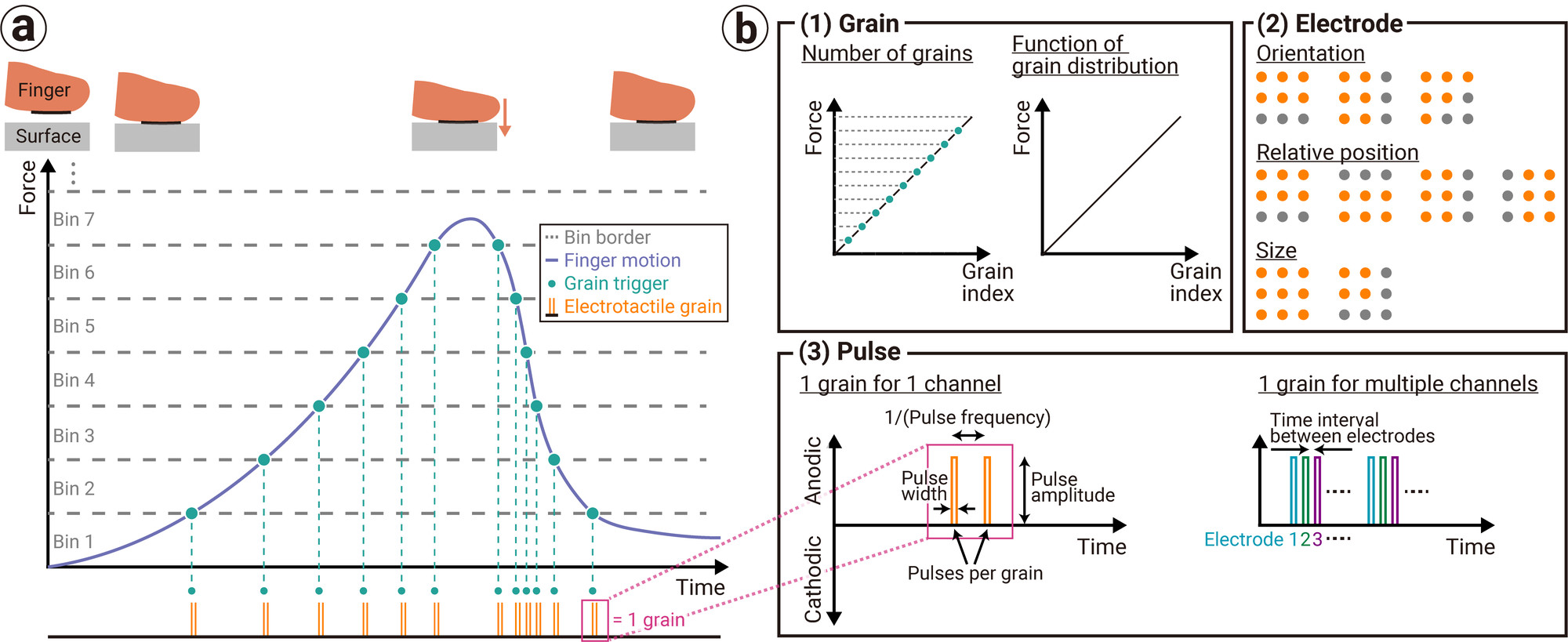}
    \caption{The overview of grain-based electrotactile compliance illusion. (a) The FSR range is divided into discrete bins. An electrotactile grain composed of electrical pulses is generated when the force value moves into a different bin.
    (b) Our approach has three main parameters: grain, pulse, and electrode.}
    \label{fig:approach}
\end{figure*}

\subsection{Basic Principle}
Inspired by the grain-based vibrotactile compliance illusion, our approach presents virtual compliance by generating a set of electrical pulses--which we call an \textbf{electrotactile grain}--in response to changes in the force applied by the user while touching an object or a surface (Figure \ref{fig:approach}a). The available range of an FSR is divided into discrete bins. An electrotactile grain is triggered when the force value moves into a different bin. 
For example, as shown in Figure \ref{fig:approach}a, an electrotactile grain (composed of two electrical pulses in this example) is triggered when the force value that was in the range of Bin 1 moves into the range of Bin 2.
Similar to vibrotactile grains, these simple electrotactile grains work as haptic cues to make the user obtain a sense of pressing a compliant object, as shown later in our evaluation. In contrast to vibrotactile grains, which use vibration, our electrotactile grain uses discrete electrical pulses. This is because, in electrotactile stimulation, the tactile sensation is elicited by discrete electrical pulses. We avoided constant stimulation (i.e., keep generating electrical pulses while pressing the surface regardless of the user's motion) as it has been shown to cause dissociation between the haptic stimuli and the user's action while pressing into an object~\cite{sabnis_haptic_2023}.


It is worth noting that this principle generalizes to many form factors that use an electrotactile interface to stimulate the finger pad and sense force with a synchronized sensor. For instance, implementations could include grounded electrotactile displays, a touchscreen with an electrotactile stimulation layer, or wearable devices. In our implementation, we opted for a thin and flexible device, which can be used as a skin-worn device or attached to the surface of a physical object.

\subsection{Stimulation Parameters}
Grain-based electrotactile compliance illusion has three main stimulation parameters to control, as depicted in Figure \ref{fig:approach}b. We will now detail these parameters and provide recommendations on how to adjust them to create a convincing compliance illusion.\par

\textbf{Grain parameters.}
\textit{The number of grains} determines how many grains are triggered when traveling across the full force range, i.e., (number of grains) = (number of bins) - 1. The number of grains affects the magnitude and quality of virtual compliance~\cite{strohmeier_barefoot_2020}.  
As we will empirically show below, the number of grains affects the perceived magnitude of compliance, with more grains creating the perception of high compliance. However, too many grains can induce an unnatural sensation ~\cite{strohmeier_barefoot_2020} and sensory adaptation of mechanoreceptors ~\cite{pamungkas_overview_2018}. We did not trigger a new grain while a previous one was still being delivered for the same reasons; this is relevant for edge cases of very rapid changes in force. Based on our exploration, we recommend using between 9 and 39 grains, equivalent to 10--40 bins. For example, 9 grains (10 bins) are used in Figure \ref{fig:approach}b-1 (left).
A \textit{function of grain distribution} determines how the grains are distributed to the available force range. It affects the detailed material perception of virtual compliance~\cite{strohmeier_barefoot_2020}. This distribution is represented as a function between an index of grains and a force value. For this first investigation and inspired by prior work on vibrotactile grains, we chose a linear distribution, i.e., the grains are evenly distributed across the range of FSR, as shown in Figure \ref{fig:approach}b-1 (right). Convex and concave functions are other options ~\cite{kildal_3d-press_2010,strohmeier_barefoot_2020}.


\textbf{Pulse parameters.}
Electrical pulses in each grain have five parameters: \textit{pulse amplitude}, \textit{pulse frequency}, \textit{pulses per grain}, \textit{pulse polarity}, and \textit{pulse width}. We used a fixed \textit{pulse amplitude} for all grains, as electrotactile stimulation has a narrow range of comfortable intensities between the absolute and pain thresholds~\cite{kaczmarek_electrotactile_1991}. The pulse amplitude was calibrated for each user due to the sensation variability between users ~\cite{kajimoto_electro-tactile_2016}. 
We chose a \textit{pulse frequency} of 125 Hz as it allows the skin to feel stimulation clearly~\cite{kajimoto_psychophysical_2003} and keeps the grain duration short enough to avoid skipping many grains in case of rapid change of force. 
Similarly, we used 2 \textit{pulses per grain} to avoid skipping many grains. Regarding \textit{pulse polarity}, we used only anodic pulses because cathodic ones unnaturally caused a tactile sensation at a shifted place from where the finger pressed, as also observed in~\cite{kajimoto_electro-tactile_2016}. We used a \textit{pulse width} of 200 \micro s to generate a clear and pain-free~\cite{kajimoto_electro-tactile_2016} tactile sensation. We simultaneously stimulated multiple electrodes by time-division scanning with a time interval of 50 \micro s between each electrode to fully discharge electrodes~\cite{sato_design_2010}. \par

\textbf{Electrode parameter.} 
Our electrotactile illusion renders a specific \textit{shape} of virtual compliance by simultaneously stimulating multiple electrodes. In our implementation, we create different shapes with orientations (horizontal, vertical, diagonal), relative positions (top, bottom, left, right), and sizes (large, small).
Our pilot study revealed that participants did not feel enough compliance magnitude if only 1--3 electrodes of the interface were active. We therefore created shapes made of 4 or more active electrodes, e.g., squares with 4 or 9 electrodes, lines with 6 electrodes, and triangles with 6 electrodes. 
\begin{figure*}[t]
    \centering
    \includegraphics[width=\linewidth]{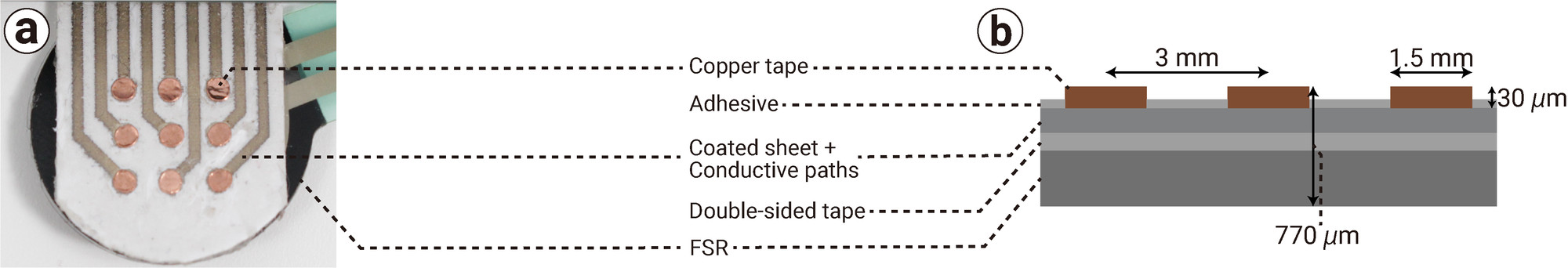}
    \caption{Our finger-worn interface comprises (a) 3 $ \times $ 3 electrodes and an FSR. (b) They are stacked with double-sided adhesive tape.}
    \label{fig:implementation_shaping}
\end{figure*}

\section{Implementation}
To achieve this grain-based electrotactile compliance illusion in a wearable form factor, we implemented a finger-worn interface and control circuit.

\subsection{Finger-Worn Interface}
Our finger-worn interface comprises a printed electrode array and an off-the-shelf FSR, as depicted in Figure \ref{fig:implementation_shaping}a. The electrode array has 3 $ \times $ 3 electrodes of 1.5 mm diameter arranged with 3 mm center-to-center spacing (Figure \ref{fig:implementation_shaping}b). This spacing is comparable to the two-point discrimination threshold on the finger pad in electrotactile stimulation (2--4 mm)~\cite{kajimoto_smarttouch_2004} and is suitable for stimulating Meissner corpuscles with anodic pulses~\cite{kajimoto_psychophysical_2003}.
The electrodes and conductive paths were printed with silver nanoparticle-based ink (Mitsubishi NBSIJ-MU01) on coated paper (Mitsubishi NB-RC-3GR120) using a commodity inkjet printer (EPSON WorkForce WF-2010W). This flexible substrate is robust to loose bending~\cite{kawahara_building_2014}.  The electrode array was taped to a flexible flat cable via z-axis conductive tape (3M 9703) and connected to the control circuit. The FSR (Interlink FSR 402) has a linear relationship between applied force and resistance. The sensor value was read through a voltage divider connected to the control circuit. \par


The printed substrate and the FSR were stacked via double-sided adhesive tape such that the center electrode was placed over the center of the FSR. To ensure close contact between the skin and electrodes, we covered each electrode with a layer of copper tape, cut with a commodity craft cutter (Brother ScanNCut). Finally, we insulated the conductive paths other than electrodes from skin contact by covering them with a laser-cut adhesive sheet. We peeled off its protective sheet before wearing the device and left only adhesive (< 10 \micro m) to attach the device to the finger. The overall thickness of the interface is 770 \micro m.\par

\subsection{Control Circuit}
We made a custom control circuit based on Teensy 3.5 for generating an electrical current and measuring force value. The current circuit was replicated from~\cite{withana_tacttoo_2018} and can generate a controlled current in the range of 0--2.7 mA, controllable with 200 discrete steps. It can switch on/off each electrode at 4 kHz (1 period is 250 \micro s = 200 \micro s pulse width + 50 \micro s interval), fast enough for time-division scanning. The current was applied to the desired electrode using two multiplexers (Supertex HV513). The current circuit applied a controlled value of current in a safe range regardless of changes in skin impedance~\cite{kajimoto_electro-tactile_2016,withana_tacttoo_2018}. It therefore constantly measured the current flowing through the skin via a unity-gain voltage differential amplifier (Texas Instruments INA149). The raw FSR value was processed with a low-pass filter to smooth the data~\cite{strohmeier_barefoot_2020}.\par

Once provided with stimulation parameters, the control circuit can work stand-alone in generating electrotactile grains in response to changes in force. This is to ensure a very low latency (< 25ms) between the sensor input and electrotactile output, to render convincing grain-based compliance illusions~\cite{sabnis_haptic_2023}.
Stimulation parameters can be initially provided and updated in real-time using either an interface implemented in Python or a Unity interface, both running on a laptop PC (Alienware m17 R5, MacBook Pro 12.6). The control circuit and PC can be connected via Bluetooth or a USB cable (serial port).

\begin{figure*}[t]
    \centering
    \includegraphics[width=\linewidth]{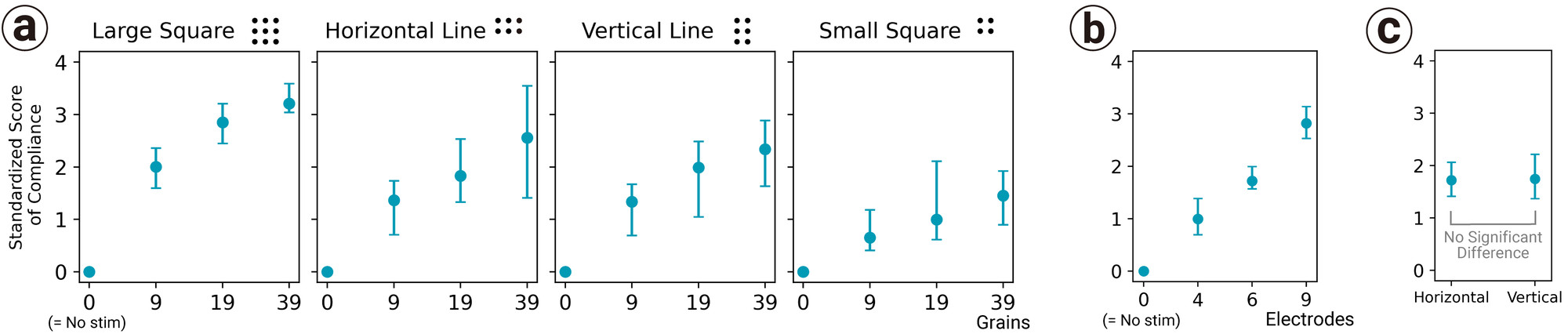}
    \caption{Task 1 investigated the effect of the grain and electrode parameters on the magnitude of perceived compliance. We found (a) a significant difference between all grain levels in each electrode condition, (b) a significant difference between all the electrode conditions, and (c) no significant difference in the orientation of the line shape.}
    \label{fig:task_1}
\end{figure*}
\section{Evaluation}
To empirically validate the grain-based electrotactile compliance illusion, we conducted a user study consisting of two tasks, investigating (1) the effect of stimulation parameters on the magnitude of the induced compliance and (2) the effect that users can perceive virtual compliance with specific shapes.
We also collected qualitative feedback on the elicited sensation. In line with prior work ~\cite{strohmeier_barefoot_2020,friedman_magnitude_2008,kildal_3d-press_2010,han_finding_2021}, we empirically evaluated the users' subjective experience, as this has proven to be an effective method to investigate “what the haptic experience feels like”, which is difficult to capture with other evaluation methods, such as technical evaluations or studies of task performance ~\cite{strohmeier_pulse_2018}.\par

We recruited 12 participants (aged 23 to 30; 6 identified as male, 6 as female; 10 right-handed, 2 left-handed). The study took approx.~1.5 hours. This study was approved by the Ethical Review Board of our university (No. 22-11-1). 

\subsection{Task 1: Effect of Stimulation Parameters on Magnitude of Induced Compliance}
Our first task aimed to (1) demonstrate that grain-based electrotactile stimulation can induce virtual compliance and (2) investigate the effect of two parameters (grain and electrode) on compliance magnitude. They are fundamental to demonstrating the feasibility and expressiveness of the proposed illusion.\par

\begin{figure*}[t]
    \centering
    \includegraphics[width=\linewidth]{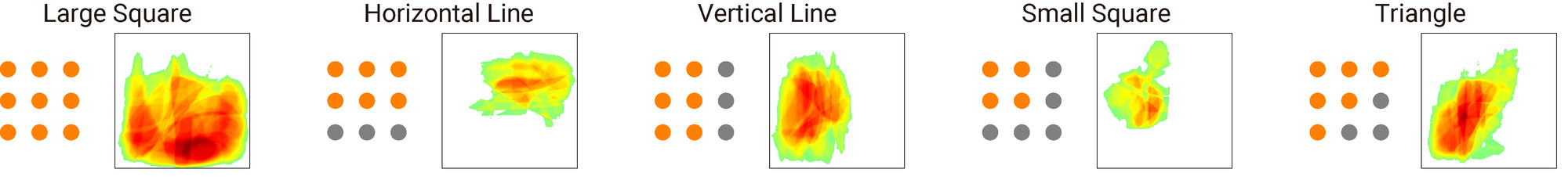}
    \caption{Task 2 confirmed our approach could render compliance with specific shapes. Participants draw the contour of the compliance rendering's shape they perceived. The heatmaps visualize the overlaid normalized contours above a threshold value (128 in 256 levels), drawn for corresponding active electrodes.}
    \label{fig:task_2}
\end{figure*}

\textbf{Evaluation method.}
This task adopted a relative magnitude estimation~\cite{huang_comparison_2014,stevens_measurement_1955}. This method is well-established as an empirical evaluation in haptics research and suitable for understanding the relation between changes in a physical stimulus and the associated sensation~\cite{jones_application_2013}. Thus, it has been used to examine the relation between stimulation parameters and the elicited virtual compliance in prior work~\cite{strohmeier_barefoot_2020,han_finding_2021,friedman_magnitude_2008}. The participant was seated at a desk and pressed the index finger of the dominant hand on the desk's surface. Participants evaluated the relative compliance of the surface while their finger was stimulated, compared to when pressing it without stimuli. This study set a desk as a reference stimulus because our applications require the user to press a hard surface and present a relative virtual compliance compared to its surface. The perceived Shore hardness of the desk through our finger-worn interface was 89A (95A for the desk itself), measured with a durometer (Sauter HBA 100-0, precision $\pm$2A), meaning a \textit{hard} surface~\cite{smooth-on_durometer_2023}.\par

\textbf{Conditions.}
We compared the effects of 3 levels of grains (9, 19, 39) and 4 conditions of active electrodes on the virtual compliance, as shown in Figure \ref{fig:task_1}a. The electrode conditions assumed basic shapes when pressing a compliant object with the finger: large square with $3 \times 3$ electrodes, small square ($2  \times 2$), vertical line ($2 \times 3$), and horizontal line ($3 \times 2$). The numbers of grains were chosen from our pilot study as they produced different intensities of virtual compliance while avoiding skipping many grains under very rapid changes in applied force. \par

\textbf{Study design and procedure.}
The overall procedure followed past work on relative magnitude estimation~\cite{huang_comparison_2014}. Before the start of the experiment, we explained to the participant the definition of compliance as "the sensation of perceiving that the contact area displaces into the surface under pressure" 
, and gave specific examples (desk, rubber, polymeric foam). We chose "compliance" because it has a more objective definition compared to a subjective perception of "softness" and therefore can reduce the subjective variation between participants.
The participant wore the device on the index finger pad of their dominant hand.
In each trial, the participant first experienced the reference condition by pressing the desk surface without electrical stimuli and assumed its compliance to be 0. After the finger was released from the surface, the experimenter turned on a test condition and asked participants to slowly press and release the finger on the surface again. Then, the participant rated the magnitude of perceived virtual compliance of the currently stimulated area. They answered positive values when the test condition was more compliant than the reference, negative values when less compliant, and 0 when they experienced the same compliance. They could freely choose the range and type of numbers for rating (e.g., whole numbers, decimals). They were instructed to map the score only to perceived compliance, not the electrical stimulation intensity or the size of the stimulated area. 

The participant continued each trial until they had a clear answer, and could try the reference or test conditions as many times as they wanted. Each participant performed 36 trials (3 grain levels $\times$ 4 electrode conditions $ \times $ 3 repetitions). In each repetition, 12 trials were performed in a different counterbalanced order.
A short break was followed after each repetition to increase the participant's concentration and alleviate adaptation to electrical stimulation~\cite{pamungkas_overview_2018}. They were asked to use a consistent scale per repetition.\par

\textbf{Calibration.}
We calibrated the pulse amplitudes before starting each repetition for every participant. Each of the 9 channels was calibrated separately in order due to the variability of tactile sensitivity between skin points~\cite{kajimoto_electro-tactile_2016}. For each channel, the amplitude of a 200ms long stimulus was gradually increased from a minimum value of 0.8 mA and set to a value at which the participant perceived a clear, pain-free stimulus. Finally, we made the participant press the desk surface with the stimulation parameters where the finger was most frequently stimulated (39 grains, all electrodes), and adjusted pulse amplitudes so that the participant felt a pain-free and uniform tactile sensation on the whole stimulated area. We did not ask about virtual compliance at this point. The average amplitude value was 1.59 mA (SD = 0.27).\par

\textbf{Results.}
Figure \ref{fig:task_1} shows the median and 95 \% confidence intervals (CI) of the perceived compliance for all the grain levels and all the electrode conditions.
Raw scores were first standardized by dividing by the standard deviation for each participant and each repetition, to reduce variation between participants' scales~\cite{strohmeier_barefoot_2020}. Since the data distribution violated normality according to the Shapiro-Wilk test, we applied Aligned Rank Transform ANOVA (ART ANOVA) for repeated measures~\cite{wobbrock_aligned_2011} for the non-parametric analysis, followed by a post-hoc comparison with the ART-C procedure~\cite{elkin_aligned_2021}. We manually added reference conditions (= no stimuli, score = 0) to the raw data in the analysis to confirm the effect of our illusion against the reference.

Figure \ref{fig:task_1}a shows score distributions for each grain level in each electrode condition, together with the reference condition (= no stimuli, 0 grains). 
ART ANOVA for the two factors (grains and electrode) found a significant difference in both factors (\p~< .001) and found an interaction effect between them (\p~< .001). A post-hoc comparison for the grain level found a significant difference between all grain levels (\p~< .01). This result indicated that a larger number of grains results in a more pronounced perception of compliance. It also indicated that the participants clearly felt higher compliance in all the test conditions than in the reference condition. 

In a follow-up analysis, we investigated whether the number of active electrodes affects the magnitude of perceived compliance. Figure \ref{fig:task_1}b shows score distributions for the number of stimulated electrodes (9: large square, 6: horizontal/vertical line, 4: small square), together with the reference condition (= no stimuli, 0 electrodes). ART ANOVA found a significant difference in this condition (\p~< .001). A post-hoc comparison revealed a significant difference between all electrode conditions (\p~< .001). This reveals that using more electrodes for stimulation creates a more pronounced compliance sensation, while already 4 electrodes create a clearly perceivable sensation of compliance. 
As it is known that tactile perception on the finger pad is not uniform but may depend on the orientation of the stimulus, we specifically compared the two oriented shapes, horizontal vs.~vertical line, in a follow-up analysis. Figure \ref{fig:task_1}c shows score distributions for these electrode conditions. ART ANOVA did not find a significant difference between them (\p~= .67).

\subsection{Task 2: Shape Perception}
Our second task aimed to verify that the proposed approach can make the user perceive virtual compliance with specific shapes.

\textbf{Conditions.}
We chose 5 conditions of active electrodes (large square, horizontal line, vertical line, small square, triangle), adding another distinct shape of the triangle to the other basic shapes, as shown in Figure \ref{fig:task_2}. We used 39 grains for all the electrode conditions.

\textbf{Trial design and procedure.}
Participants wore our device on the index finger pad of their non-dominant hand and held a stylus pen with their dominant hand.  Because we assume no difference in tactile sensitivity between the dominant and non-dominant index finger ~\cite{hage_difference_1995}, we chose the non-dominant hand for perceiving the tactile stimuli, to keep the user's dexterous dominant hand free for sketching with the stylus. In each trial, the participant experienced a test condition in the same way as in Task 1. We first asked the participant if they felt higher compliance than the reference condition (= no stimuli). Then, for spatial reference, the experimenter showed a piece of paper above the participant's finger with the same shape and size as the stimulation device, indicating the stimulation area with a square. 
Then, the participant experienced the test condition and was tasked to draw on a tablet the closed contour of the area they felt compliance. 
They could draw multiple separate contours if needed. Each participant performed 15 trials (5~shapes $ \times $ 3 repetitions) in a randomized order without a break. We conducted the same calibration as Task 1 before the trials. The average amplitude value was 1.70 mA (SD = 0.28). One trial was felt as less compliant than the reference condition and was removed. 

\textbf{Results.} 
Figure \ref{fig:task_2} shows heatmaps of the shapes drawn by the participants, separately for each shape.
The scale of the raw contours was first normalized between participants to correct for potential bias due to differences in how participants conceptually mapped the stimulated area
on the fingerpad to the drawing area on the tablet. 
Separately for each participant, we aggregated all contours drawn by the participant, calculated the bounding box surrounding them, and calculated a transformation matrix from this bounding box to a square of the normalized size of 340 $\times$ 340 pixels, and scaled all the contours with this transformation matrix. 
Then, aggregating these normalized contours of all the participants, we generated heatmaps with 256 levels (higher is close to red, lower is to blue) with the brightest pixel out of all the heatmaps as the maximum value (255). Figure \ref{fig:task_2} displays only the areas above a threshold value of the middle level (= 128).
For reference, the active electrodes are shown left of each heatmap (orange is active, gray is inactive). 

These heatmaps show that the contours roughly matched the area of stimulated electrodes in each shape, indicating that participants were able to localize the part of the fingertip where they felt compliance with a given shape.
The results also show that increasing the stimulation area (e.g., large square) resulted in a larger perceived stimulation area. 
We observe slightly larger offsets between active electrodes and perceived area for the vertical axis than for the horizontal axis---see for instance the top and bottom area of large square.   
This observation may be attributed to the asymmetric haptic sensitivity of the finger pad depending on direction ~\cite{bensmaia_tactile_2008,kappers_haptic_1999}.
The variance between participants can be attributed to the differences in tactile sensitivity on the finger pads.


\subsection{Qualitative Feedback}
\textbf{Induced sensation.} After Task 1 and 2 were completed, we first asked participants to describe the induced sensation in our study. 
Participants described similar sensations as uncovered for the grain-based vibrotactile compliance illusion~\cite{kildal_3d-press_2010}: \fb{elastic} (P1), \fb{bouncy} (P1), \fb{squishy} (P2), \fb{soft} (P6), \fb{can press further} (P5), \fb{there's longer distance till I press to the point where I cannot press further} (P1), or \fb{like pressing a surface that could displace more if I press harder} (P7). Interestingly, some participants felt roughness or smoothness of the surface texture of a virtual compliant object: \fb{a rough area} (P8), \fb{[the high-rated trials are] more coarse. (...) [the low-rated ones] are smooth because the intensity is low and I cannot really feel each individual dot (...)} (P1), and \fb{[the high-rated trials are] tickling a little bit like touching sponge. [For low-rated ones, ] the type of sensation was similar, but usually weaker} (P10).\par

\textbf{Comparing to real-world objects.} Next, we asked participants which real-world object was reminded by the induced sensation when they rated it with high or low scores. For high ratings, they answered: \fb{sponge} (P3, P7, P9, P10), \fb{[polymeric] foam} (P4, P5, P10, P12), \fb{pillow} (P1, P2), \fb{grass} (P10), or \fb{popping bubbles} (P4). P1 added \fb{I would say something that's not so smooth but has a lot of elasticity and compliance so you can push down}. For low ratings, they answered: \fb{clothes} (P3), \fb{tree} (P8), \fb{book} (P9), \fb{eraser} (P5), or \fb{the soft material printed by a PolyJet Printer} (P1). P1 commented \fb{there's less displacement as I press down, and it makes me feel like I only just like move a little bit. Or not as much until I hit the very flat desk}. P6, the only participant who answered negative scores for some trials, expressed \fb{like metal surfaces that are very hard} for their negative scores because \fb{there's no way bending it or putting any dent in there. And even harder than the material of the table}. \par

\textbf{Realism.}
Other than our questions, three participants mentioned the realism of induced compliance. Note that the "magnitude" of compliance (investigated in our study) and its "realism" are different factors. 
They commented: \fb{when the intensity is very high, (...) it feels artificial. And when intensity is not low but is a medium level, (...) [it] feels like it's a natural sensation.} (P2), \fb{[when] I felt the stimulation clearly but it wasn't too strong (...) I was able to think of it as compliance
} (P4) 
, and \fb{the lower compliance one feels more like natural materials} (P1). P2 additionally commented on the lack of congruence between visual and haptic stimuli in our experiment: \fb{when the sensation feels like only one point [= considered to be the "small square" condition] on my finger, that doesn't feel real. Because when I am pushing the desk, I would expect all my finger [area to feel compliance]}.\par

\subsection{General Discussion}
Task 1 confirmed the grain-based electrotactile compliance illusion. Furthermore, the findings show that the magnitude of the virtual compliance can be adjusted with the number of grains (at least 4 levels: 0, 9, 19, 39 grains) and the number of active electrodes (at least 4 conditions: 0, 4, 6, 9). Compliance was intensified with an increasing number of grains or electrodes used. These findings can be expected because the participants received haptic cues of compliance more frequently (i.e., more grains) and on a larger skin area (i.e., more electrodes). Our findings on the role of the number of electrotactile grains are similar to findings on grain-based vibrotactile compliance illusions, which found that compliance could be felt most clearly with stimuli spanning between 13 and 53 grains ~\cite{strohmeier_barefoot_2020}. \par

Findings from Task 2 indicate the proposed illusion can render compliance with specific shapes. Our study participants were able to draw quite accurate contours despite the demanding nature of this task. The task was challenging because (1) the electrode spacing (3 mm) is just as small as the electrotactile two-point discrimination threshold; (2) electrotactile stimulation has a large variability of the sensation between persons or stimulated points~\cite{kajimoto_electro-tactile_2016}, leading to the high variability in a task to draw the perceived stimulated area~\cite{tanaka_full-hand_2023}; and 
(3) participants had to convert the perception of haptic stimuli to visual contours. 
The relatively larger shifts in the vertical axis may be attributed to the asymmetric haptic sensitivity of the finger pad depending on the direction
~\cite{bensmaia_tactile_2008,kappers_haptic_1999}.
This is reflected in P1's comment on Task 2: \fb{I can tell if it's really different, like left or right, but then in the vertical axis, I cannot tell how much of a difference}. \par

Qualitative feedback from participants clarified what type of stimulus our approach is best suited to express. Participants tended to relate the high-rated conditions in Task 1 to a more compliant object with a rougher surface, and the low-rated ones to a less compliant object with a smoother surface. It is reasonable because the high-rated conditions (i.e., more frequent haptic cues with more electrodes) emphasize the acute sensation of electrical stimuli more, and vice versa. Note that here, rough and smooth refer to the 2D surface texture of a compliant object, rather than the texture sensation felt when pressing the surface along the z-axis (i.e., regularity of the displacement movement) ~\cite{kildal_3d-press_2010}. This rough texture sensation is attributed to anodic stimulation~\cite{kajimoto_smarttouch_2004} and quite different from the vibrotactile illusion that produces the sensation of a smooth surface texture regardless of the compliance magnitude~\cite{kildal_3d-press_2010}. 
In future work, we might be able to render various surface textures by adjusting the pulse parameters or instead even use cathodic stimulation to create a smooth texture with high compliance, although the latter might be incapable of rendering distinct shapes. 

Another key perspective is the importance of congruence between visual and haptic stimuli. Some participants found unnaturalness when experiencing virtual compliance with shapes or a rough texture on the desk.
It motivated us to present visual stimuli matching the shape and the texture of rendered compliance in our following applications.\par
\section{Applications}
This section demonstrates how our approach augments three interfaces with virtual compliance: (1) physical real-world objects, (2) graphical user interfaces on touch screens, and (3) virtual reality. 
We believe these interfaces can become even more informative and expressive by rendering the compliance of otherwise visual-only content.

\subsection{Augmenting Physical Objects with Virtual Compliance}

\begin{figure}[t]
    \centering
    \includegraphics[width=0.5\linewidth]{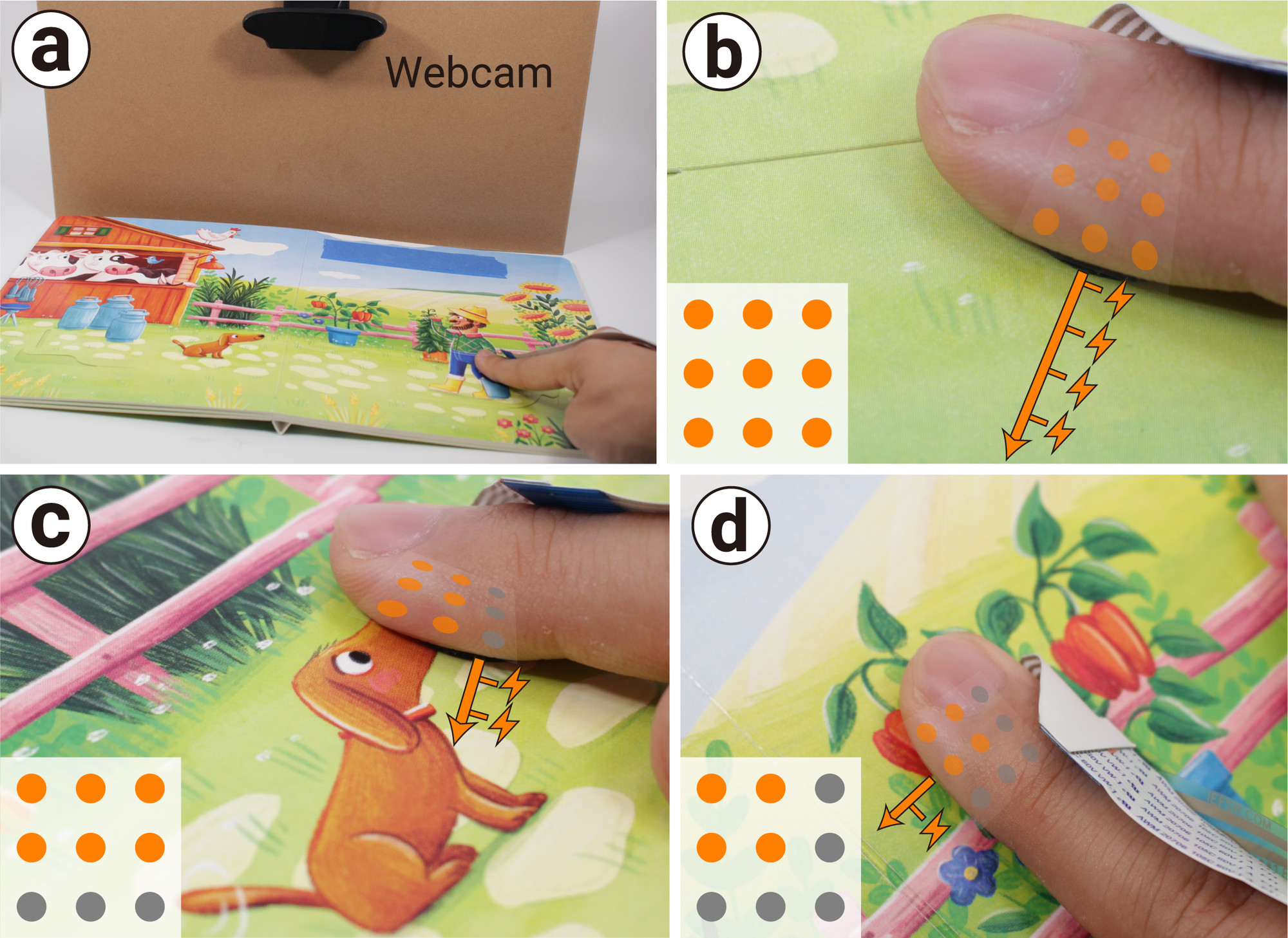}
    \caption{(a) Our approach renders compliance when the user reads a picture book and touches an illustration: (b) a large area of soft grass underneath the entire fingerpad, (c) a squishy horizontally-shaped dog nose, and (d) an unripe and hard vegetable that is small.}
    \label{fig:app_illustration}
\end{figure}

Paper has traditionally been used for conveying visual information effectively, such as picture books, textbooks at school, artworks, or advertisements. Our approach further enables existing paper illustrations to be augmented with virtual compliance. Figure \ref{fig:app_illustration} depicts a user reading a picture book made of stiff paper. (a) The camera above the book is connected to a MacBook. It tracks the position of the index finger by processing images with Python and Google MediaPipe, and sends the position information to our control circuit via a USB cable to reduce latency. When the user presses an illustration, our device renders appropriate compliance for the touched visual element, such as (b) soft grass (39 grains, large square), (c) a squishy dog nose (19 grains, horizontal line), and (d) an unripe and hard vegetable (9 grains, small square). The stimulation parameters of applications are set according to the outcomes of the user study.

\subsection{Rendering Compliance for Interactions on a Touch Screen}
\begin{figure}[t]
    \centering
    \includegraphics[width=0.5\linewidth]{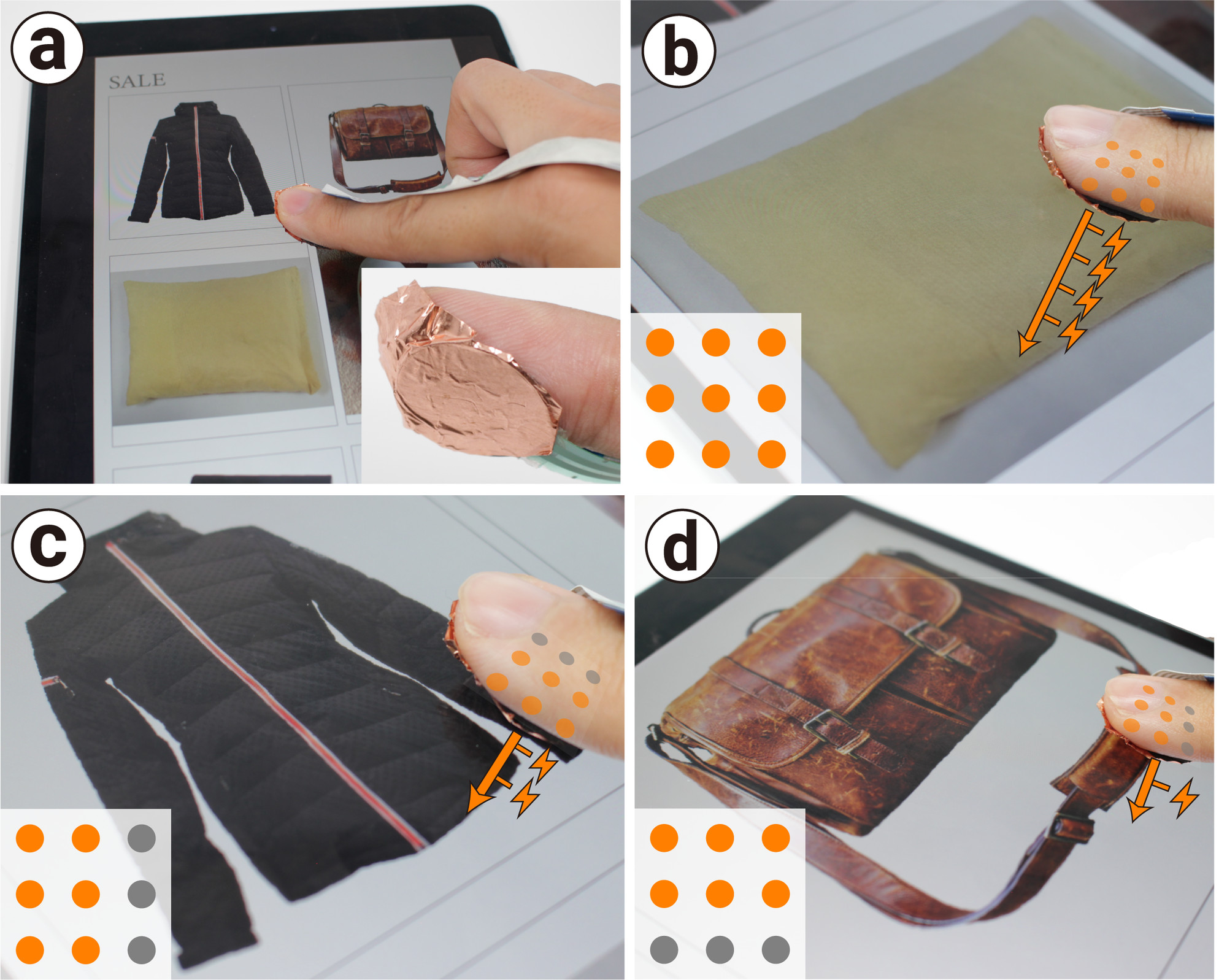}
    \caption{(a) Our approach renders compliance when the user touches an item of an online shopping website on a touch screen: (b) a large fluffy cushion, (c) an elastic vertical sleeve of a jacket, and (d) a horizontal stiff strap of a bag.}
    \label{fig:app_screen}
\end{figure}

Capacitive touch screens allow users to manipulate visual information intuitively with their fingers and are pervasive in smartphones, tablets, and smartwatches. Our approach further adds virtual compliance to these visual displays while the user operates the touch screen with their fingers. Figure \ref{fig:app_screen} depicts a user browsing an online shopping website with a capacitive touch screen. The touch screen is directly connected to our control circuit via a USB cable and sends the touch position to it. (a) The user scrolls down the screen. The stimulation is turned off at this point. The user finds an item and checks its feel with a finger press. The touch screen detects the touch position and sends the position information to our system. Our device renders compliance corresponding to the touched item, including (b) a fluffy cushion (39 grains, large square), (c) an elastic sleeve of a jacket (19 grains, vertical line), and (d) a slightly stiff strap of a bag (9 grains, horizontal line).
To allow the touch screen to detect the finger touch, we slightly modified our device by adding a piece of copper tape onto its outer side and connecting it to the finger, acting as a passive electrode for capacitive coupling between the finger and the touch sensor. 
We did not observe any electrical interference between capacitive touch sensing and electrical stimulation. 

\begin{figure*}[t]
    \centering
    \includegraphics[width=\linewidth]{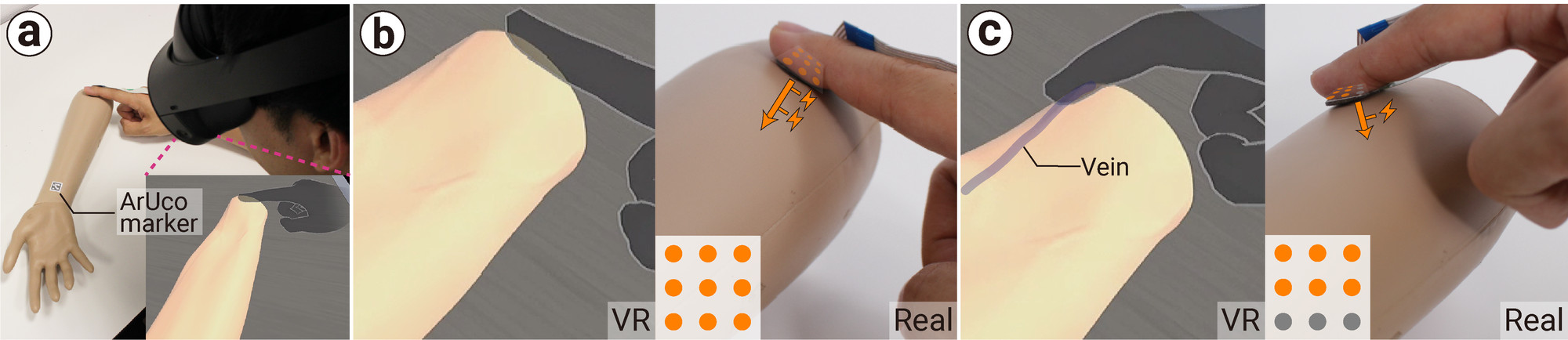}
    \caption{(a) Rendering compliance in a VR medical simulation. When the user touches a physical hand model, our device presents the sensation of (b) soft skin or (c) a thin and stiffer vein.}
    \label{fig:app_vr}
\end{figure*}

\subsection{Rendering the Compliance of Visual Objects in Virtual Reality Experiences}
VR can freely reproduce 3D visual information of objects and is an emerging technology in simulations, education, and games. Our interface can complement the compliance of visual objects in VR experiences. For instance, this can be useful in the training for medical staff to find veins or to assess the skin surface conditions (e.g., stiffness, texture, temperature) of a patient through palpation~\cite{prado_cutting_2018}. We implemented a simple application example with Unity on Alienware demonstrating how a VR simulation for medical training could help students learn how to assess the skin surface through finger touch using a 3D printed rigid model of a human arm (Figure \ref{fig:app_vr}): (a) The user wears a commercial VR head-mounted display (Meta Quest 2), which tracks the position of the finger and a physical arm model through an ArUco marker. The positions of virtual and physical arm models are aligned. (b) When the user touches a skin area, our device simulates its softness (19 grains, large square). (c) When the user touches a virtual vein, our device simulates its stiffer sensation than the other skin area (9 grains, horizontal line). 

\section{Limitations and Future Work}
In this first work on grain-based electrotactile compliance illusions, we focused on clarifying its fundamental characteristics. Future work should investigate further stimulation parameters more deeply (e.g., the function of grain distribution, polarity, and frequency) as well as the effect of rendering compliance on other body parts (e.g., palm, foot sole). It will also be interesting to combine the proposed method with other existing compliance feedback methods (e.g., the vibrotactile illusion ~\cite{kildal_3d-press_2010}, the area-based approach using electrotactile stimulation ~\cite{takei_presentation_2015}, or pseudo-haptics ~\cite{punpongsanon_softar_2015}) and study application opportunities in more detail.
Another relevant question for future work is to compare our proposed illusion to these other compliance feedback methods and investigate more detailed haptic features of rendered compliance (e.g., depth, texture, elasticity, comparison to real-world objects, and realism).\par 

This first study used only a basic finger-worn device combining 9 electrodes with an FSR. However, the proposed illusion is not limited to this form factor. It could also be integrated into physical surfaces or objects, even deformable ones, due to thin and flexible electrodes used in electrotactile stimulation. Ultra-thin and stretchable epidermal interfaces ~\cite{nittala_next_2022} could be achieved by combining a feel-through electrotactile interface~\cite{withana_tacttoo_2018} with ultra-thin pressure sensors~\cite{lee_nanomesh_2020}. A further promising avenue is to render more diverse shapes with higher resolution electrode matrices or super-resolution rendering~\cite{lin_super-resolution_2022}.   \par

This paper only investigated rendering compliance when the user presses on a rigid and planar surface. 
Future work should examine if the grain-based electrotactile compliance illusion works on softer or curved surfaces too, and what absolute hardness values the perceived virtual compliance corresponds to. 

Similar to other electrotactile stimulation works, our interface can induce sensation variability for long-term use due to sweat, finger motion, and sensory adaptation~\cite{pamungkas_overview_2018,kajimoto_electrotactile_2012}. We plan to integrate an impedance measurement circuit to adjust pulse amplitudes in real-time and suppress the sensation variability~\cite{groeger_tactlets_2019,kajimoto_electrotactile_2012}.\par

Finally, further minimization of the device prototype is an important consideration for practical deployment, comprising wireless communication between the finger-worn interface and a more compact control circuit.\par
\section{Conclusion}
We proposed a novel grain-based electrotactile compliance illusion that renders compliance by generating an electrical grain of electrical pulses in response to changes in force applied by the finger. It enables rendering compliance with shapes in a thin, lightweight, flexible form factor, which tackles the issues of the conventional vibrotactile illusion: low spatial resolution in tactile stimuli and bulky form factor. We presented a technical design space of stimulation parameters (grain, pulse, electrode) for creating the illusion. To achieve this illusion in a wearable form factor, we fabricated a 770 \micro m thin and flexible finger-worn device that combines a 3 $\times$ 3 electrode array with an FSR. A controlled experiment confirmed that the proposed illusion could (1) create virtual compliance; (2) adjust the compliance magnitude with grain and electrode parameters; and (3) render compliance in specific shapes. Qualitative feedback from participants clarified what type of stimulus our approach is best suited to express. It also indicated our approach might open up another novel area in rendering compliance: 2D surface texture of a compliant object. In three example applications, we presented how this illusion can enhance the interaction with physical objects, on touch screens, and in virtual reality.\par
As the grain-based electrotactile compliance illusion is not restricted to the wearable device form factor investigated in this work, we recommend that future work more broadly investigate how this novel illusion can contribute to other forms of haptics interfaces, including electrotactile displays that are grounded or embedded inside objects, and how high-resolution electrode interfaces can render more diverse shapes. We are excited about a future that will deeply and seamlessly integrate the feel of objects into digital media and hope our work contributes a valuable step toward realizing this vision.

While this chapter successfully demonstrated compliance rendering for pressing interactions, rich XR experiences also rely on grasping and manipulating objects. To expand the interaction space to these dynamic actions, the next chapter introduces a double-sided actuation mechanism. This approach extends the expressiveness of our compact hardware beyond simple surface contact, enabling high-resolution grasping sensations.

\chapter{Double-Sided Tactile Interactions for Grasping in Virtual Reality}
\label{chapter_double-sided}

\graphicspath{{\subfix{Chapter6_Double/}}}

While Chapter~\ref{chapter_shaping_compliance} focused on rendering compliance for surface contact, object manipulation in XR mainly relies on grasping and pinching. These interactions necessitate delivering diverse, spatially distributed tactile cues, such as the sensation of holding an object in-between fingers.

However, conventional vibrotactile actuators struggle to provide such high-resolution feedback. Due to the inherent propagation of mechanical vibrations across the skin and their limited spatial resolution, they cannot precisely deliver distinct, independent cues to both sides of the finger. To address this limitation, this chapter introduces a double-sided electrotactile mechanism, leveraging its high spatial acuity to enable double-sided interactions.

\section{Introduction}

\begin{figure}[t]
  \includegraphics[width=\linewidth]{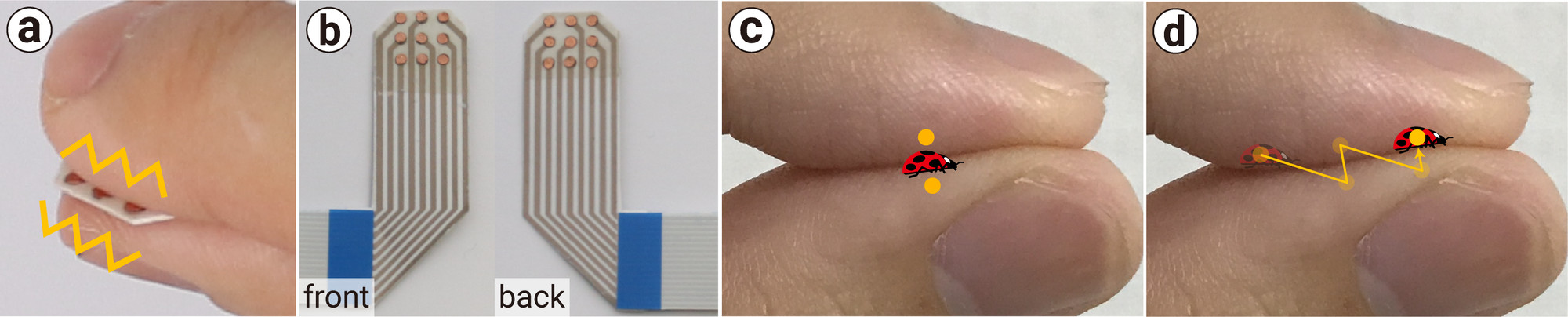}
  \centering
   \caption{We propose (a) a double-sided electrotactile device with a thin and flexible form factor. (b) The device comprises two overlapping electrode arrays that leverage the high tactile acuity of fingerpads to open a rich space of single-sided and double-sided tactile interactions for pinching in virtual reality. Double-sided interactions enable (c) simultaneous double-sided stimulation to create the sensation of holding a virtual object in-between fingers, and (d) spatiotemporal double-sided stimulation to represent the movement of a virtual object between fingers.}
  \label{fig:teaser_double-sided}
\end{figure}

Researchers have explored many ways to virtually reproduce touch interactions between hands and objects using haptics interfaces~\cite{culbertson_haptics_2018}. For grasping, tactile stimuli to multiple fingertips are crucial for realistic shape rendering~\cite{choi_wolverine_2016} and precise manipulation~\cite{lee_torc_2019,hummel_lightweight_2016}. Among grasping gestures, pinching is particularly important in VR since it is considered the most used hand gesture in hand-tracking VR HMDs when grasping objects~\cite{schafer_comparing_2022,schafer_gesture_2022}.  
Therefore, researchers have proposed various tactile devices that stimulate two fingers (index, thumb) in pinching, often using vibrotactile feedback~\cite{lee_rich_2016,choi_grabity_2017,lee_torc_2019,teng_touchfold_2021} or skin-stretching feedback~\cite{schorr_fingertip_2017,kim_spinocchio_2022,minamizawa_gravity_2007,girard_haptip_2016}. 
Due to the mechanical actuators used, these devices tend to be rather large, obstructing the finger pinch and limiting the feedback to a single stimulus across a fingerpad. 

Inspired by prior work on electrotactile interfaces~\cite{nakayama_pilot_2022,nakayama_presenting_2022}, we propose a double-sided electrotactile device with a thin and flexible form factor to comfortably fit within pinched fingerpads (Figure \ref{fig:teaser_double-sided}a). The device comprises two overlapping 3 × 3 electrode arrays (Figure \ref{fig:teaser_double-sided}b) to independently render the same or different stimuli on each fingerpad, leveraging fingerpads' high spatial acuity in tactile perception. To our knowledge, it is the thinnest and most flexible double-sided tactile stimulation device.
We use this new tactile interface to define a new concept of \textit{double-sided tactile interactions} at pinched fingers with three modes of feedback: 
(1) conventional \textit{single-sided stimulation} on the front \textit{or} back side; 
(2) \textit{simultaneous double-sided stimulation}, in which the device stimulates both fingers simultaneously; and (3) \textit{spatiotemporal double-sided stimulation}, where the device stimulates both fingers' electrodes in sequence. Due to the generality of pinching in many grasping events in VR, these interactions open a new space for tactile interactions for grasping in VR. For instance, double-sided interactions with high spatial and temporal acuity offer new opportunities for creating the sensation of grabbing a virtual object in-between the finger-pinch (Figure \ref{fig:teaser_double-sided}c) and a virtual object moving between the two fingerpads (Figure \ref{fig:teaser_double-sided}d).

We experimentally confirm two previously unexplored fundamentals of double-sided electrotactile interactions that need to be met for these interactions: (1) The user can successfully distinguish between single-sided and simultaneous double-sided stimulation. Results from our first user study demonstrate that participants could distinguish between stimuli to the index finger only, thumb only, and both fingers with an average accuracy of 97.8\%. (2) Spatiotemporal double-sided stimulation can elicit a continuous moving sensation between two fingers. Our second study confirmed the occurrence of apparent tactile motion~\cite{israr_tactile_2011} between fingers and clarified the optimal parameters to elicit continuous or discrete spatiotemporal movements between fingers.\par

Based on these findings, we demonstrate five VR example applications to exemplify how double-sided tactile interactions can produce spatiotemporal movement of a virtual object between fingers, such as (1) a moving ladybug and (2) rotating planets, and enrich touch feedback for UI operation, such as (3) slider manipulation, (4) selection in a pie menu, and (5) pop-up effects. We conclude by discussing further use cases of our double-sided interface that involve skin sites other than fingerpads.
\section{Double-sided Tactile Interactions}

\begin{figure*}[t]
    \centering
    \includegraphics[width=\textwidth]{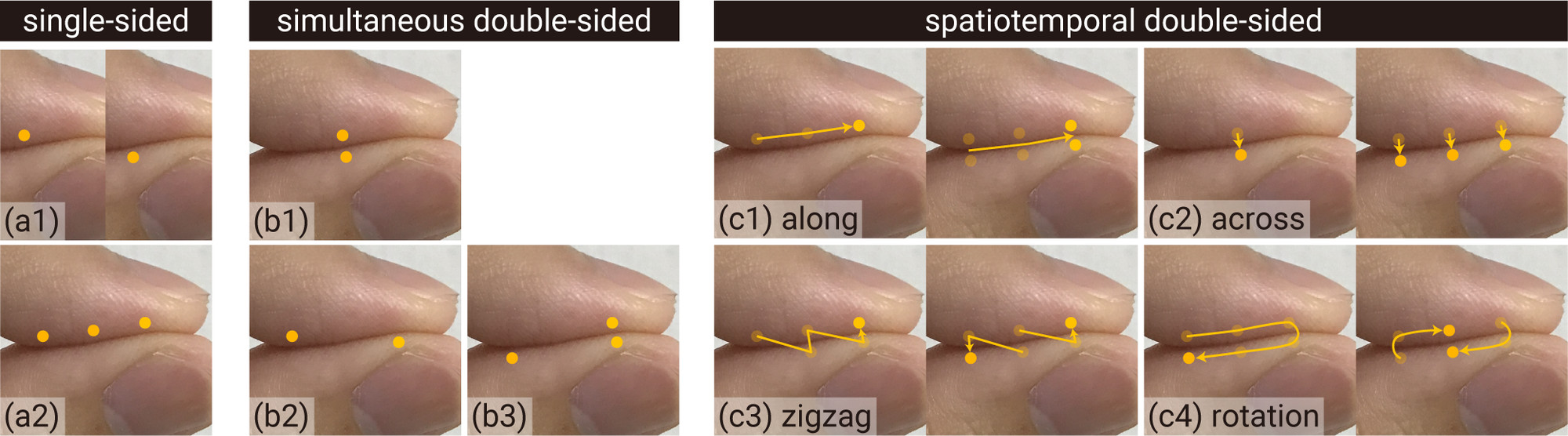}
    \caption{The conceptual space of double-sided tactile interactions is subdivided into three main feedback modes: (a) single-sided stimulation, (b) simultaneous double-sided stimulation, and (c) spatiotemporal double-sided stimulation.}
    \label{fig:approach}
\end{figure*}

In this section we explore the conceptual interaction space opened by double-sided tactile interactions. 
We classified double-sided tactile interactions into three main feedback modes: single-sided, simultaneous double-sided, and spatiotemporal double-sided stimulation. 
Figure \ref{fig:approach} outlines several examples for each mode. For visual clarity, we show only simple point or line patterns here. 
Many more variations, including 2D and 2.5D patterns, can be presented depending on the spatial resolution of the stimulation interface used.\par

\textbf{Single-sided stimulation} stimulates either the index or thumb. In its simplest form, the user can selectively feel one stimulus point (Figure \ref{fig:approach}a1). The user can also feel a broader spatial distribution (Figure \ref{fig:approach}a2) by rendering multiple stimulus points, creating a 1D or 2D pattern. This mode corresponds to a classical fingerpad worn electrotactile display \cite{withana_tacttoo_2018,kato_double-sided_2018}, but with the benefit of being able to selectively render on either of both fingerpads.

\textbf{Simultaneous double-sided stimulation} stimulates both fingers simultaneously. The interface can simultaneously stimulate two co-located points on the front and back sides (Figure \ref{fig:approach}b1), creating the sensation of a cue located in-between the two fingers. The interface can also stimulate two points that are not co-located (Figure \ref{fig:approach}b2) or combine single-sided with double-sided stimuli  (Figure \ref{fig:approach}b3).

\textbf{Spatiotemporal double-sided stimulation} moves single-sided or double-sided stimuli spatiotemporally, creating the sensation of a cue moving between fingers. In the \textbf{along} pattern, the user feels a single-sided stimulus or double-sided stimuli moving along fingerpads (Figure \ref{fig:approach}c1). In the \textbf{across} pattern, the user feels single-sided stimuli moving from one finger to the other (Figure \ref{fig:approach}c2). This pattern can elicit continuously or discretely moving sensations depending on timing parameters \cite{israr_tactile_2011}, as we will experimentally confirm below. The \textbf{zigzag} pattern is an extension of the across pattern and makes the stimuli move between the two fingers alternately (Figure \ref{fig:approach}c3). Finally, in the \textbf{rotation} pattern, the user feels stimuli that rotating along or across the fingerpads (Figure \ref{fig:approach}c4). Multiple patterns can be combined, e.g., simultaneously presenting the across pattern between two points and the along pattern going through other points.

In this paper, we will investigate these interactions using electrotactile stimulation. However, we note that these are not linked to a specific device and are generalized to other tactile rendering technologies that offer localized stimuli on both the front and back sides. 
\section{Apparent Tactile Motion}
In addition to double-sided spatiotemporal feedback, we investigate a well-known tactile illusion in the proposed double-sided tactile interactions: apparent tactile motion (ATM). ATM is a frequently studied tactile illusion in spatiotemporal tactile feedback~\cite{israr_tactile_2011}. When two tactile stimuli are generated at close proximity on the skin with a slight time shift, the user feels an illusory stimulus between the two~\cite{israr_tactile_2011}. 

Inter-stimulus onset asynchrony (SOA, the time interval between the two successive stimuli) significantly affects the perception of spatiotemporal tactile patterns~\cite{israr_tactile_2011}. Depending on an SOA value, the user's perception of spatiotemporal feedback is divided into three sensations: simultaneous, discrete, and continuous~\cite{israr_tactile_2011,tsai_impactvest_2022}. In simultaneous sensation, the user perceives two stimuli as being rendered at the same time. In discrete sensation, the user feels two independent stimuli with a time gap. In continuous sensation, the user feels as if a stimulus smoothly moves from one point to another.

Applying ATM to pinching fingers using co-located yet independent electrotactile feedback introduces expressive tactile illusions in a minimum form factor, such as 'pop-up' effects between fingers. This significantly enriches grasping interactions, enabling various spatiotemporal feedback that is difficult to replicate with bulky mechanical actuators.
We investigate ATM for double-sided electrotactile interactions in Study 2 and experimentally identify the SOA values for smooth movement across both sides of the device.

\section{Implementation}
To achieve these double-sided tactile interactions with a thin and flexible form factor, we developed a double-sided electrotactile stimulation device. This device comprised (1) flexible electrode arrays and (2) a control circuit.

\subsection{Flexible Electrode Arrays}
\begin{figure}[t]
    \centering
    \includegraphics[width=0.5\linewidth]{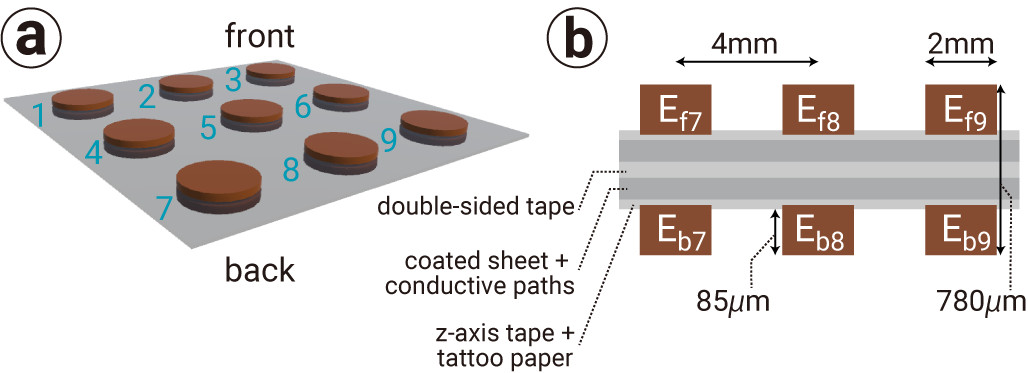}
    \caption{Our finger-worn interface has (a) a 3 × 3 electrode array on both the front and back sides. (b) These arrays with the same layout are stacked using double-sided adhesive tape.}
    \label{fig:implementation_layout}
\end{figure}

The two electrode arrays for each side were first made separately with a matching electrode layout and then combined using double-sided adhesive tape (3M 467MP) to create the double-sided interface as depicted in Figure \ref{fig:implementation_layout}b.  
The electrodes and conductive paths were printed with silver nanoparticle-based ink (Mitsubishi NBSIJ-MU01) on coated paper (Mitsubishi NB-RC-3GR120) using a commodity inkjet printer (EPSON WorkForce WF-2010W).
The final finger-worn device is thin and bendable \cite{kawahara_instant_2013,kawahara_building_2014}. To ensure close contact between the skin and electrodes, we attached z-axis conductive tape (3M) over the electrodes, cut copper tape with a commodity craft cutter (Brother ScanNCut) to fit the circular shape of a printed electrode, and put two layers of copper tape on top of z-tape. Finally, we insulated the conductive paths other than electrodes by putting a laser-cut adhesive sheet on the index side and a laser-cut temporary tattoo paper on the thumb side. Each electrode array was taped to a flexible flat cable via the z-axis tape and connected to the control circuit. The overall thickness of the interface is 780 \micro m.\par

Each side of the device features 3 × 3 electrodes of 2 mm diameter arranged with 4 mm center-to-center spacing (Figure \ref{fig:implementation_layout}b). This spacing follows prior electrotactile interfaces \cite{withana_tacttoo_2018, groeger_tactlets_2019} and is comparable with the two-point discrimination threshold of fingertips in electrotactile stimulation \cite{kajimoto_smarttouch_2004}. This paper will refer to the front electrodes as \ef{1}-\ef{9} and the back electrode as \eb{1}-\eb{9}, as shown in Figure \ref{fig:implementation_layout}a. This electrode layout is suitable for selectively stimulating Meissner corpuscles with anodic pulses \cite{kajimoto_psychophysical_2003}. Our implementation stacks the flexible electrode arrays on one finger, to ensure that double-sided stimuli are co-located. Future implementations could alternatively use two separate electrotactile interfaces on different fingers, allowing stimuli to be delivered even when the fingerpads are separated; however, this would require highly accurate detection of the respective finger positions to ensure that stimuli are co-located on both sides when the fingerpads are touching.

\subsection{Control Circuit}
Replicating the same circuit as \cite{withana_tacttoo_2018}, we made a custom current control circuit capable of generating an electric current in the range of 0--2.7 mA, controllable with 200 discrete steps. We used anodic pulses with a maximum pulse width of 200 \micro s to generate a localized \cite{kajimoto_smarttouch_2004} and pain-free \cite{kajimoto_electro-tactile_2016} tactile sensation. The frequency range was 1 - 200 Hz, covering the effective frequency range to stimulate Meissner corpuscles \cite{kajimoto_psychophysical_2003}. The current was applied to the desired electrode using multiplexers (Supertex HV513). The current-controlled circuit applied current in a safe range regardless of the fingers' skin impedance to assure safety \cite{kajimoto_electro-tactile_2016,withana_tacttoo_2018}. The circuit constantly measured the current flowing through the skin via a unity-gain voltage differential amplifier (Texas Instruments INA149).
As there is a conductive path from the index finger to the thumb through the hand, we had to set only one electrode to high voltage and the others to the ground at a time to get a localized stimulus point. Our control circuit is capable of switching each electrode \textit{ON} and \textit{OFF} at a high speed at 5 kHz and we use time division multiplexing at this speed to simulate simultaneous stimulus points, similar to single-sided stimulation \cite{kajimoto_smarttouch_2004,sato_design_2010}. We implemented two control user interfaces running on a Windows PC (Alienware m17 R5) using Python and Unity. The control circuit and PC can be connected via Bluetooth or a USB cable (serial port).
\section{Evaluation}
To validate our interface for double-sided tactile interactions, we conducted two user studies. All our studies were approved by the University Ethical Review Board (No. 22-11-1).\par

Both studies used our double-sided interface setup on a table. Participants placed their dominant arm on an armrest and held the double-sided interface between the thumb and index finger of the same hand. The index finger touched the front side, and the thumb touched the back side. The interface was placed centrally so that the center electrode of each side of the interface was close to the center of the fingerpad. 

We recruited ten participants (aged 23 to 42; six identified as male, four as female; all right-handed) and they participated in both studies. A 5-minute break was taken between the two studies. The entire procedure took 1 hour.

\subsection{Study 1: Discrimination between Single-Sided and Double-Sided Stimulation}
Our first study aimed to investigate whether users can distinguish between three types of stimuli: index finger-only, thumb-only, and for both fingers simultaneously. This factor is the most fundamental in double-sided tactile interactions and has not yet been examined in prior work. This validation is particularly important given the high variability of electrotactile sensation between stimulated positions or persons \cite{kajimoto_electro-tactile_2016,kourtesis_electrotactile_2022}.

\subsubsection{Conditions}
The study investigated three types of \textit{stimulated fingers}: index-only, thumb-only, and both fingers. We opted for comparing them for two different \textit{pulse frequencies}: 30 Hz and 50 Hz. 30 Hz is a frequency value in the range where Meissner corpuscles are most sensitive to touch \cite{kajimoto_psychophysical_2003}. 50 Hz was also chosen as a frequency value that participants could discriminate from 30 Hz \cite{kajimoto_psychophysical_2003}. We chose center electrodes (\ef{5} for the index and \eb{5} for the thumb) as the anode electrodes to provide the stimulus to each finger.  For both frequencies, we used anodic pulses with a pulse width of 200 \micro s of constant amplitude.

\subsubsection{Calibration} 
Before trials, we calibrated pulse amplitudes for both electrodes in both frequencies. For each electrode, the amplitude was gradually increased from a minimum value of 0.5~mA and set to a value at which the participant perceived a clear, pain-free stimulus. The amplitudes for both fingers were adjusted so that the intensity felt in each finger was approximately the same when each finger was alternately stimulated. This procedure was conducted for each frequency. For 30 Hz, the average amplitude values were 1.72 mA (SD = 0.18) for \ef{5} and 1.87 mA (SD = 0.17) for \eb{5}. For 50 Hz, the average amplitude values were 1.72 mA (SD = 0.14) for \ef{5} and 1.77 mA (SD = 0.13) for \eb{5}.

\subsubsection{Trial Design and Procedure}
In each trial, the participant was presented with two 500 ms long stimuli, separated by a  1s long pause. Each of the two stimuli was selected from three different stimulation types: index only, thumb only, both fingers. After each trial, we asked the participants  "Were the same fingers stimulated in the two patterns?", with 2 alternative forced choices (AFC), "yes" or "no" as the answer. The answer should be 'yes' if the participant felt the two stimuli were of the same stimulation type (e.g., 'index only' and 'index only') and 'no' if they were of different types (e.g., 'index only' and 'both fingers'). We explained to participants in advance how to answer the question with these concrete examples. The trial was repeated when requested until the participant had formed a clear opinion.  
Each participant performed 36 trials (2 frequencies × 6 combinations between the three stimulation types × 3 repetitions) in a randomized order. The order of the two patterns within each combination was also randomized. After having completed all the trials, we asked the participant for qualitative feedback.

\subsubsection{Results and Discussion}
The overall average accuracy was 97.8\% (SE = 1.6), suggesting participants could accurately discriminate between single-sided and double-sided stimulation. All participants were confident about this discrimination task, stating "\textit{it was quite easy}" (P9) or "\textit{if only index, or only thumb, or both fingers are stimulated, they feel very different}" (P2). Some participants requested repeats in the first trials due to unfamiliarity with the procedure, but once they got used to it, they rarely asked for a repeat.

Eight participants found a qualitative difference in sensation between single-sided and double-sided stimulation. Six participants described double-sided stimulation created a sensation of holding something in the middle of two fingers rather than on one side: \textit{"[in single-sided stimulation] it feels like it's on that side [= index] or that side [= thumb]. (...) [in double-sided stimulation] there is something middle vibrating"} (P2) or \textit{"for the single-sided, it felt like that someone is pressing something on my finger. (...) for double-sided, I felt that I'm holding something. (...) it's similar like [an] insect is trying to fly and then you hold"} (P9). More concretely, two participants expressed they felt a point-like stimulus shape from double-sided stimulation: \textit{"It [= double-sided] would feel like a point. (...) for single-sided, it wasn't a point. (...) it could be a line or some area"} (P7) or \textit{"it’s [= double-sided] like a small round object. (...) one-sided [stimulation] feels more like tickling"} (P6). 

Two participants commented double-sided stimulation provided a stronger tactile sensation: \textit{"[double-sided stimulation is] more intensive"} (P8) or \textit{"if vibrated from both sides, they felt stronger than the individual ones. They kind of added up or they combined"} (P10). This finding is promising because double-sided electrotactile stimulation might provide a stronger sensation than single-sided one without exceeding a pain threshold, one of the largest challenges in controlling intensity in electrotactile stimulation \cite{kajimoto_electro-tactile_2016}. Interestingly, P3 even mentioned the \textit{naturalness} of double-sided stimulation: \textit{"[in double-sided stimulation] when I'm holding on to this and both sides are vibrating, it feels like it can be something in real life that is vibrating. (...) It’s more natural. (...) [in single-sided stimulation] it's more artificial because I guess I would expect the other one to have that vibration"}.\par

The accuracy was equally high regardless of the pulse frequency. The average accuracy was 97.2 \% (SE = 2.8) for 30 Hz and 98.3 \% (SE = 0.8) for 50 Hz. Contrasting with findings from past work \cite{kajimoto_psychophysical_2003}, only four participants could find a difference in tactile sensation between 30 Hz and 50 Hz. They felt 50 Hz was a smoother continuous vibration, stating \textit{"the first one [= 30 Hz] was a bit more spiky, (...) sharp, pointy. And, the second one [= 50 Hz] was a bit smoother"} (P10) or \textit{"the first one [= 30 Hz] is like a slower vibe. It feels more like a square wave. And the other one [= 50Hz] is like a buzz. More like a continuous high vibration (...) like a phone vibration"} (P6). 

In summary, the results of this study confirmed that the double-sided device could successfully provide index-only, thumb-only, or double-sided stimulation. Moreover, our device created a qualitative differences in tactile sensation between single-sided and double-sided stimulation, with the latter producing the sensation of "holding something in the middle of fingers".

\subsection{Study 2: Assessing Finger-To-Finger Tactile Illusion of Movement}

The spatiotemporal feedback across fingers is another crucial factor of double-sided tactile interactions, which we investigated in our second study. 
The goals of this study were: (1) to investigate whether apparent tactile motion between the two fingers occurred across our double-sided interface and (2) to clarify optimal parameters to elicit a continuous or discrete movement sensation. 

\subsubsection{Conditions}
This study had two parameters: stimuli duration (DUR) and  inter-stimulus onset asynchrony (SOA). This is informed by previous studies that showed DUR and SOA were the most significant parameters for apparent tactile motion  \cite{pittera_hand--hand_2017,zhao_intermanual_2015}. Similar to Study 1, we chose center electrodes (\ef{5} and \eb{5}) as the anode electrodes and used anodic pulses with a frequency of 50 Hz with a pulse width of 200 \micro s. 50 Hz was chosen to elicit a smoothly vibrating sensation, as shown in our first study. Only the front-to-back direction was examined, i.e., the index finger was stimulated earlier than the thumb every time, as the direction factor did not affect the perceived motion smoothness \cite{pittera_hand--hand_2017}.

We chose two DUR (100 ms and 400 ms), informed by past studies \cite{pittera_creating_2019, pittera_hand--hand_2017, zhao_intermanual_2015}. For each DUR, we determined seven SOA values equally spaced in a range that was determined by our pilot study. In each range, the minimum was larger than our system's lower limit (1 ms) but resulted in no perception of motion, whereas the maximum resulted in the pilot participants perceiving two discrete stimuli \cite{zhao_intermanual_2015}. For 100 ms DUR, SOA ranged from 11 to 191 ms. For 400 ms DUR, SOA ranged from 11 to 611 ms. In addition, the minimum SOA condition (1 ms) was added to check that participants felt simultaneous double-sided stimuli with the minimum SOA. Within one DUR, the index side of the double-sided interface is set to a linear ramp up and down in intensity at a time equal to 20 \% of the stimulus duration to achieve smoother apparent motion \cite{zhao_intermanual_2015}. Then, after the SOA, the thumb side will repeat the same for the next DUR.

\subsubsection{Calibration}
For each electrode, we calibrated the absolute tactile threshold and working amplitude. The absolute threshold was used as starting/ending points for ramp up/down. The amplitude was gradually increased from 0.5 mA, and the value at which the stimulus was first felt was set as the absolute threshold, and the value at which a clear, pain-free stimulus was felt was set as the working amplitude. Finally, the working amplitudes were adjusted so that the intensity felt in each finger was approximately the same. For the absolute threshold, the average amplitude values were 1.15 mA (SD = 0.24) for \ef{5} and 1.20 mA (SD = 0.20) for \eb{5}. For the working amplitude, the average amplitude values were 1.90 mA (SD = 0.27) for \ef{5} and 1.96 mA (SD = 0.24) for \eb{5}.

\subsubsection{Trial Design and Procedure}
The overall procedure followed past studies \cite{pittera_creating_2019, pittera_hand--hand_2017, zhao_intermanual_2015}. First, the participant experienced all trials and was asked in each trial if they "felt motion between fingers". Here, "motion" included both continuous and discrete stimuli. If they answered "no" to a trial, its rating was set to 0 (simultaneous). Second, the participant experienced again only the trials in which they answered "yes" to the first question and were further asked to rate the motion smoothness in each trial from 1 (discrete) to 7 (continuous). The trial was repeated until the participant had a clear answer. Each participant performed 48 trials (2 durations × 8 SOA × 3 repetitions) in a randomized order. After all the trials, we asked participants for qualitative feedback.\par

\subsubsection{Results and Discussion}
\begin{figure}[t]
    \centering
    \includegraphics[width=0.5\linewidth]{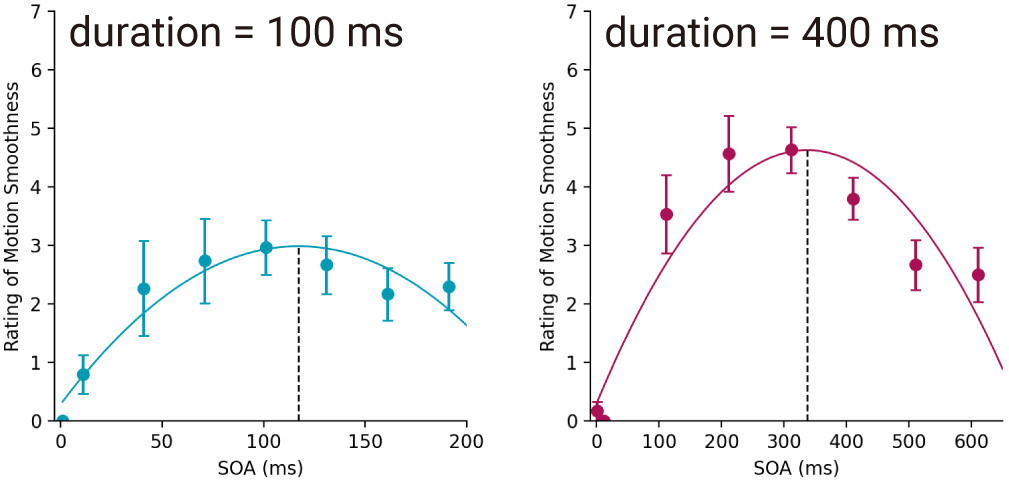}
    \caption{The average ratings of motion smoothness for each SOA in two durations (100 and 400 ms). The curve is a best-fit quadratic for the average values in each duration. }
    \label{fig:study2_result}
\end{figure}

Figure \ref{fig:study2_result} shows the average ratings as a function of SOA for each of the two durations, along with best-fit quadratic trends. The error bars show the standard errors of each mean. The peak location (a quadratic fit) for each duration was 117 ms (\Rsquared = 0.90) for 100 ms duration and 337 ms (\Rsquared = 0.87) for 400 ms duration. We obtained curve shapes that peak near the middle of the SOA range, similar to previous studies \cite{pittera_creating_2019,pittera_hand--hand_2017,zhao_intermanual_2015}. The average ratings at SOA = 1 ms were 0 (100 ms) and 0.17 (400 ms), confirming participants felt simultaneous double-sided stimulation at the minimum SOA. The ratings at each peak were 2.99 (100 ms) and 4.63 (400 ms). As in past studies \cite{pittera_hand--hand_2017,pittera_creating_2019}, near each peak, 400 ms duration generally elicited a more continuous sensation than 100 ms.

All participants used similar expressions to describe continuous and discrete stimuli. Continuous stimuli created the sensation of something traveling smoothly between fingers: \textit{"felt like that [two stimuli] were sort of merged together and smoothly went from the index to the thumb. (...) It's a very unique sensation"} (P10) or \textit{"it felt like something which started from here [= index] and (...) passed through the object and then came here [= thumb]. So it was like a message which came from this finger [= index] to this finger [= thumb]"} (P9). Since these descriptions were consistent with ATM observed in previous work \cite{israr_tactile_2011}, we confirmed that ATM can occur at a distance as short as our device's thickness (780 \micro m). Discrete stimuli were close to the sensation of something jumping between fingers: \textit{"the more discrete one, it feels like a bug, like something jumping. (...) I felt like I was holding something and then the sensation moved across [fingers]"} (P6) or \textit{"it's not continuous at all. It started on one and abruptly stopped on the other finger"} (P4).

Our second study concluded our double-sided device could (1) achieve apparent tactile motion (= continuous sensation) and (2) provide a simultaneous,  continuous, or discrete sensation by appropriately selecting DUR and SOA. For simultaneous sensation, SOA close to the minimum value (1 ms) was optimal for both 100 and 400 ms DUR. For continuous sensation, the stimuli with a DUR of 400 ms and SOA of around 337 ms were optimal. For discrete sensation, the stimuli with a DUR of 100 ms, or ones with a DUR of 400 ms and SOA outside the ranges around a peak location and the minimum.\par

\section{Applications}
We have implemented five VR applications to demonstrate potential applications of double-sided interactions during pinching in virtual reality: for representing virtual objects and for adding touch feedback to mid-air UI operation. 
We used a commercial VR head-mounted display (Meta Quest 1) and its hand-tracking function to detect the pinch gesture. The stimulation parameters have been set according to the outcomes of Study 2.

\subsection{Representing a Virtual Object in-between Fingers}
Our first category shows how double-sided interaction can represent a virtual object in-between two fingers. 

\begin{figure}[t]
    \centering
    \includegraphics[width=0.5\linewidth]{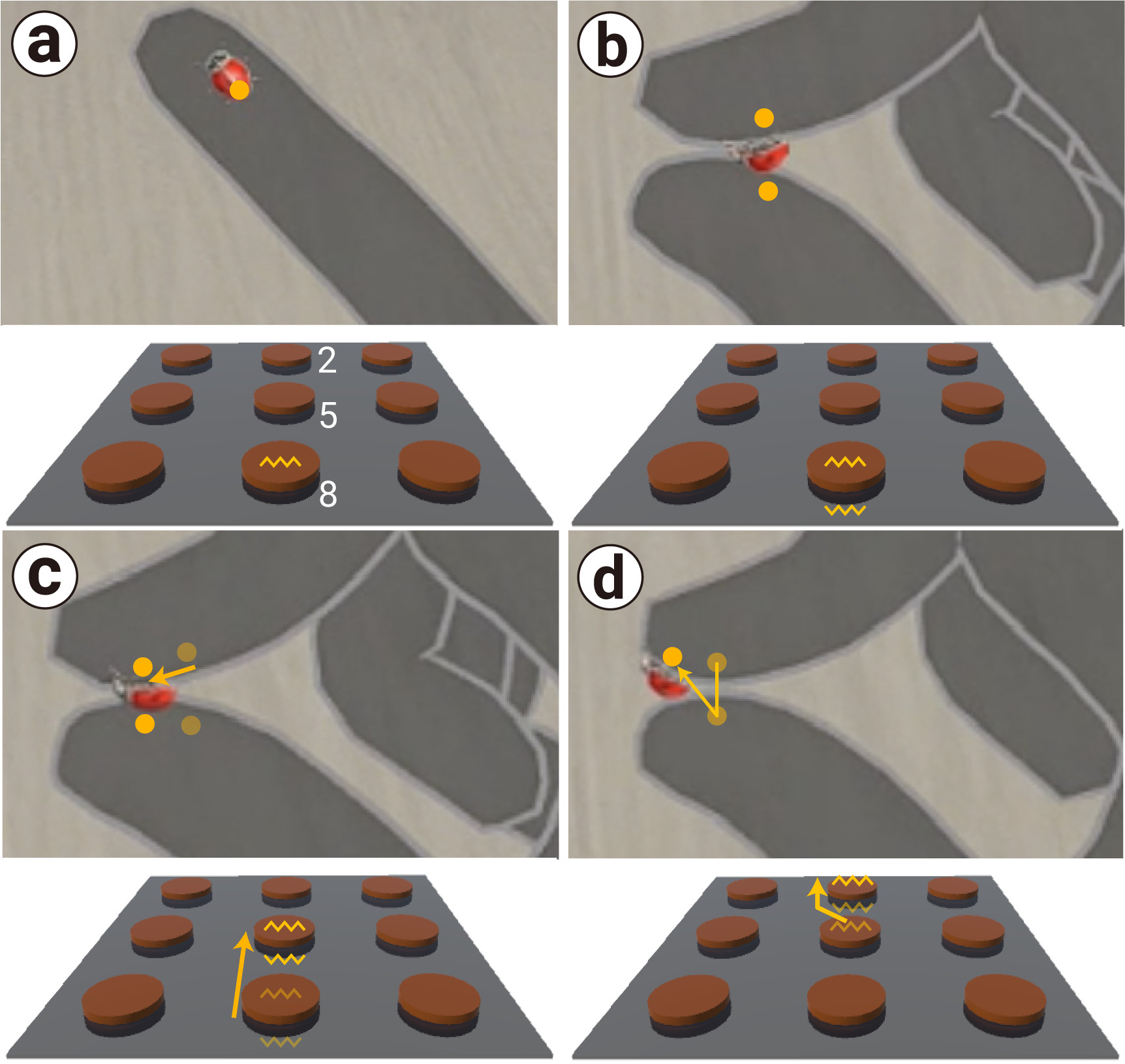}
    \caption{The double-sided interface renders a ladybug in virtual reality\protect\footnotemark (a) resting on the index finger, (b) held in-between the two fingers, (c) moving laterally between the fingers, and (d) flying and hitting the fingers alternately.}
    \label{fig:app_ladybug}
\end{figure}

\textbf{A moving ladybug.} As identified in the studies above, double-sided stimulation with our interface can elicit the sensation of something tiny moving in-between fingers. Figure \ref{fig:app_ladybug} depicts our device rendering a ladybug's movement between fingers. (a) First, the ladybug is resting on the index finger's pad and rendered with one single-sided stimulus on the index finger (\ef{8}). (b) The user holds the ladybug lightly with the thumb and index, leading to double-sided stimulation of \ef{8} \& \eb{8}, for feedback on both the thumb and index fingers. (c) The ladybug moves horizontally between the fingers, rendered by the along pattern of two stimuli that move laterally along the electrode array (\ef{8} \& \eb{8} → \ef{5} \& \eb{5}). (d) It finally starts flying and escapes from the fingers, making a discrete zigzag movement jumping between front and back sides and moving laterally (\ef{5} → \eb{2} → \ef{2}).\par

\footnotetext{The numbers in the application figures denote the same electrode numbers as given in Figure \ref{fig:implementation_layout}a. In all the applications, the user holds the device so that \ef{2} \& \eb{2} are positioned close to the fingertip and \ef{8} \& \eb{8} close to the palm.}

\begin{figure}[t]
    \centering
    \includegraphics[width=0.5\linewidth]{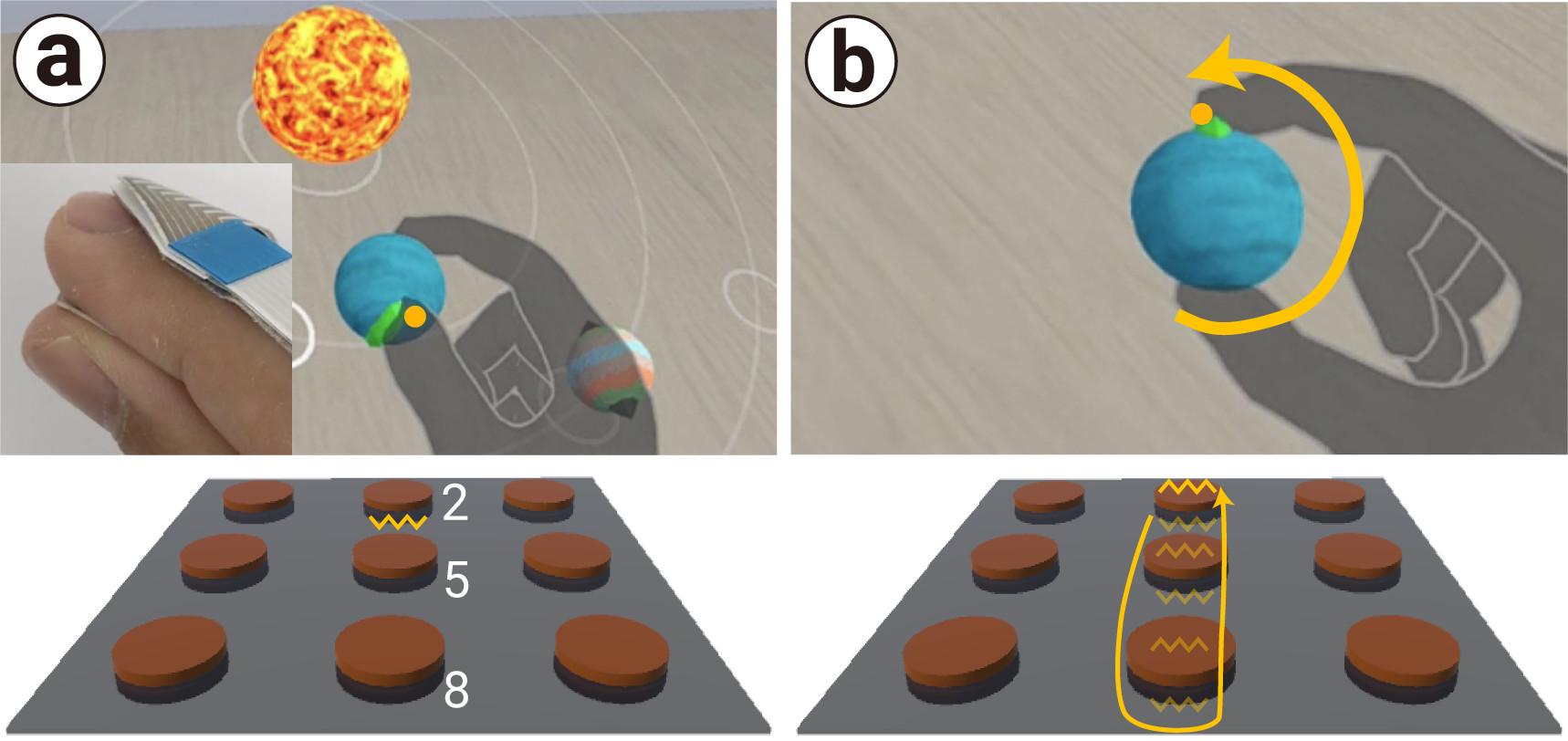}
    \caption{The double-sided interface renders rotary cues: (a)  A slightly protruding island on a virtual planet generates a tactile cue that (b) slowly rotates across both pinching fingers in a spatiotemporal pattern. The user's fingers are actually pinched but rendered as detached fingers in VR.}
    \label{fig:app_rotation}
\end{figure}

\textbf{Rotating planets.} Our aligned electrode layout between both sides enables rendering the rotation of a virtual object in three directions (pitch, yaw, roll). Figure \ref{fig:app_rotation} depicts the user playing a game in which the user can freely manipulate virtual planets in space. This application used a visuo-haptic effect, in which visual sensation often dominates over haptic sensation in perceiving shapes/sizes \cite{rock_vision_1964,ban_modifying_2012,teng_pupop_2018}, for the interaction of picking a planet in VR while closing fingers in the real world, as depicted in Figure \ref{fig:app_rotation}a. (a) The user grabs a blue planet with a small green island on the surface with fingers pointing horizontally. The island is rendered as a single-sided stimulus on the finger touching it. (b) The blue planet is rotating between fingers, and the island protrusion generates a rotation stimulation pattern that sequentially stimulates both fingers (\eb{2} → \eb{5} → \eb{8} → \ef{8} → \ef{5} → \ef{2}). 

\subsection{Adding Touch Feedback to Mid-Air UI Operation}

Our second application category demonstrates how double-sided tactile interaction enhances tactile feedback to manipulate common mid-air user interfaces in VR. As a lack of haptic feedback in a user interface can reduce interface efficiency \cite{bau_teslatouch_2010}, researchers have explored adding a clicking/dragging sensation to mid-air UIs in VR \cite{vizcay_design_2023,teng_touchfold_2021}. We demonstrate how our double-sided interface further extends these mid-air UI interactions. \par
\begin{figure}[t]
    \centering
    \includegraphics[width=0.5\linewidth]{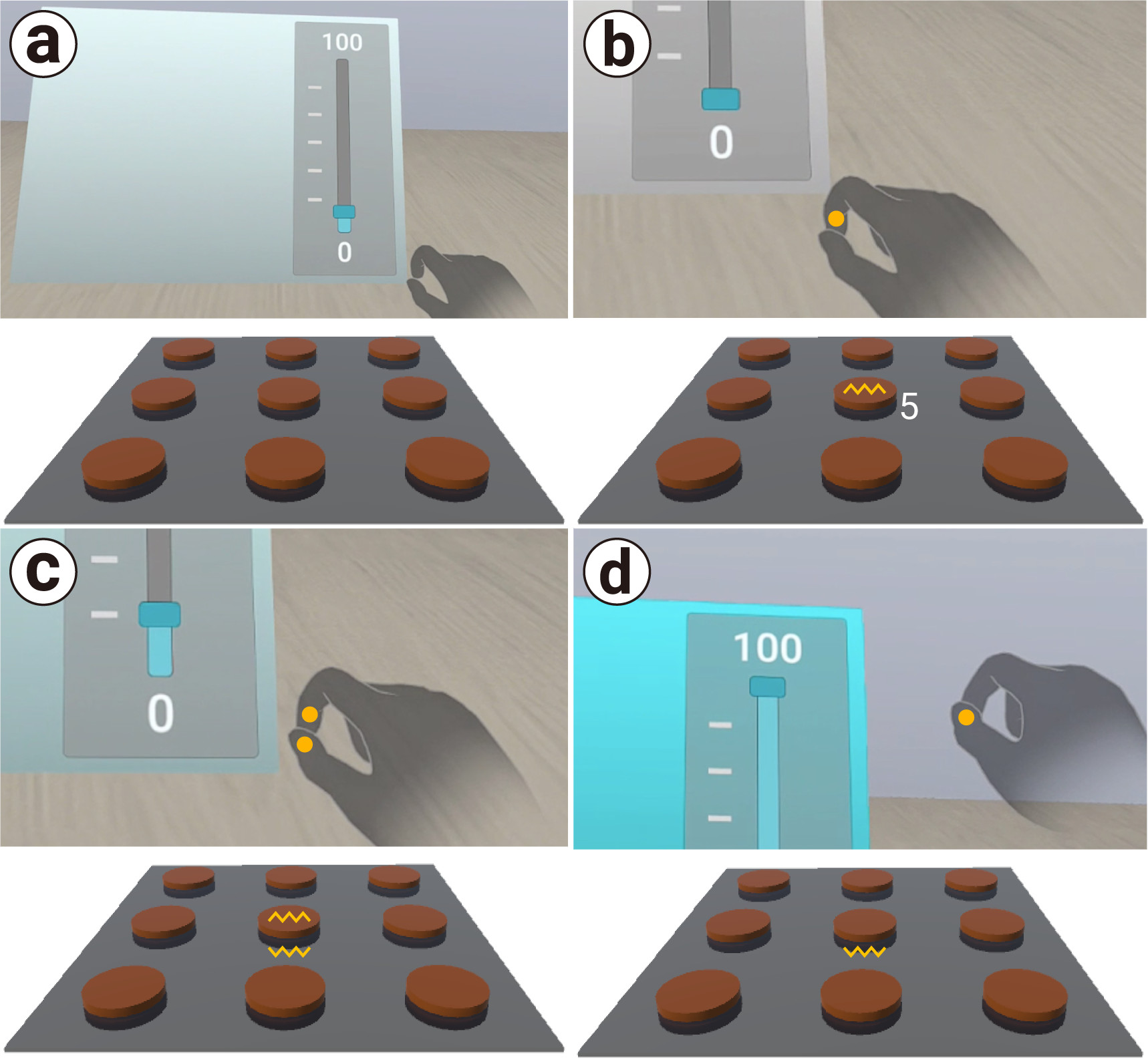}
    \caption{The double-sided interface enhances tactile feedback in slider manipulation in a VR environment. (a) The user holds an indicator of a slider. (b) When the slider reaches the lower bound, the user feels a single-sided stimulus on the front side, a tactile expression of the indicator's lower bound. (c) The user feels momentary double-sided stimuli when they pass through the ticks. (d) The user feels a single-sided stimulus on the back side at the upper bound as another tactile stop expression.}
    \label{fig:app_slider}
\end{figure}

\textbf{Slider manipulation.} Figure \ref{fig:app_slider} depicts a user manipulating a slider to adjust the panel color saturation. (a) The user starts to hold the indicator of a slider. (b) When the user decreases the saturation and reaches the lower bound, they feel a single-sided stimulus only at \ef{5}, which is a tactile expression that the indicator stops at the lower limit. (c) Now, the user starts to increase the saturation and feels momentary double-sided stimuli only when they pass through slider ticks. (d) The user finally reaches the upper bound and feels a single-sided stimulus only at \eb{5} as another tactile stop expression. \par

\begin{figure}[t]
    \centering
    \includegraphics[width=0.5\linewidth]{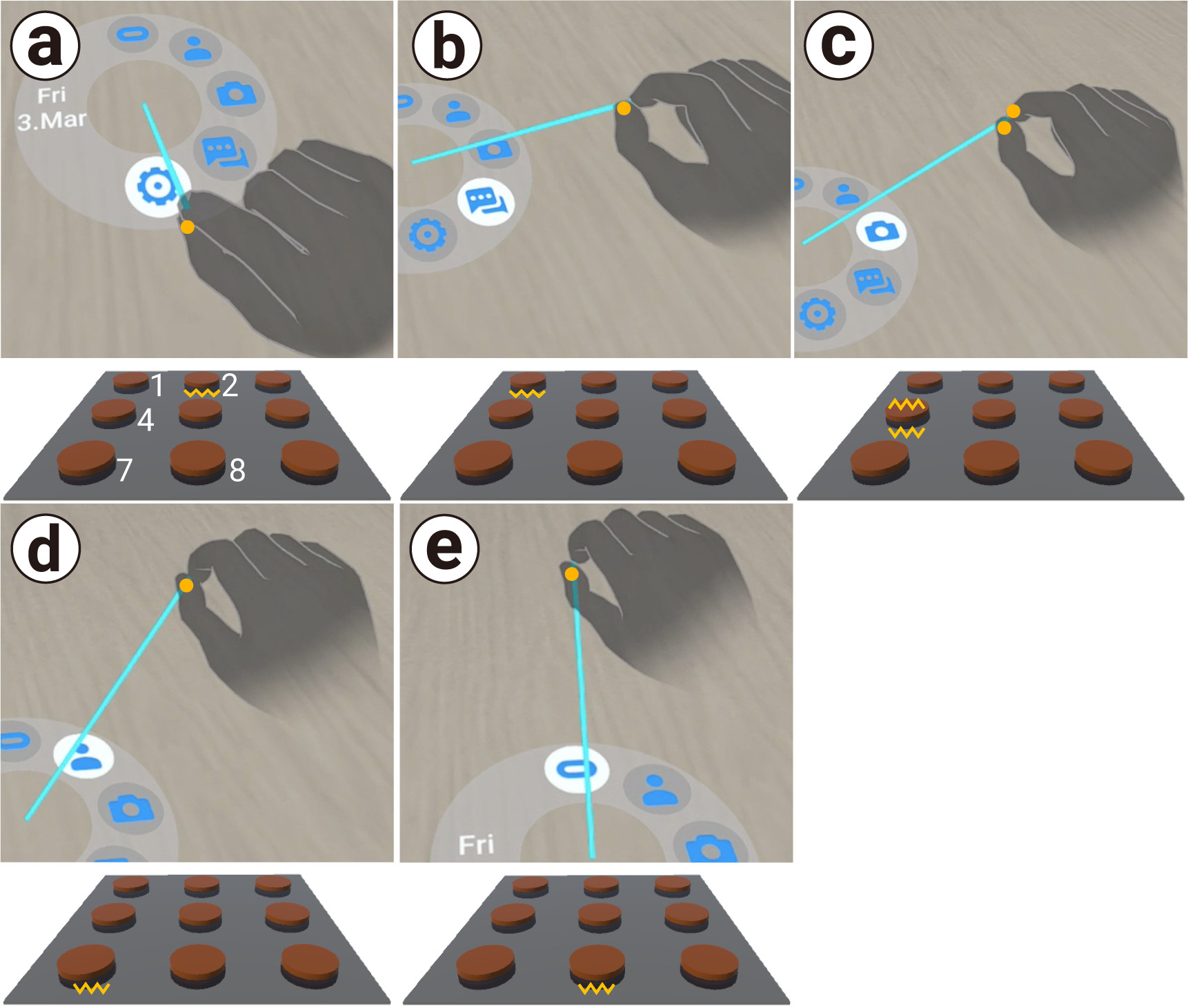}
    \caption{High-resolution double-sided tactile feedback enhances control of a pie menu in VR: (a) The user selects a menu element and gets tactile feedback indicating the direction of the selection made. (b, d, e) It changes dynamically with the selected menu element. (c) Important menu items can be tactually highlighted by rendering stimuli on both sides, generating a pronounced tactile sensation.}
    \label{fig:app_pie}
\end{figure}

\textbf{Selection in a pie menu.} Figure \ref{fig:app_pie} depicts a user manipulating a pie menu to select an icon. Our pie menu followed one of the UI designs commonly used in modern VR applications. With this design, the user points to an icon by pinching (a currently pointed icon is determined based on the straight line connecting the center of the menu and the pinched fingertips), moves the hand while pinching, and selects the target icon by releasing the pinch. We have implemented an example pie menu for a VR camera application. The pie menu is placed horizontally on the desk. Our device informs the user of the currently pointed icon by moving a stimulus according to the user's hand movement; this is a rotation pattern stimulation in active touch. (a) First, the user starts pinching and places their hand somewhere outside the pie menu to select a menu item. The temporally pointed icon is a "setting" icon, and \eb{2} is stimulated, indicating the direction of this icon. (b-e) The user moves their hand along the menu while pinching, and the position of the stimulus changes accordingly (\eb{1} for a "text" icon, \ef{4} \& \eb{4} for a "camera" icon, and \eb{7} for a "profile" icon). (c) Important menu items (such as the main camera function in our example) can be tactually emphasized by rendering a pronounced cue on both sides of the device \ef{4} \& \eb{4}.  (e) Finally, the user reaches a "home" icon (\eb{8}) and selects it by releasing the pinch.\par

\begin{figure}[t]
    \centering
    \includegraphics[width=0.5\linewidth]{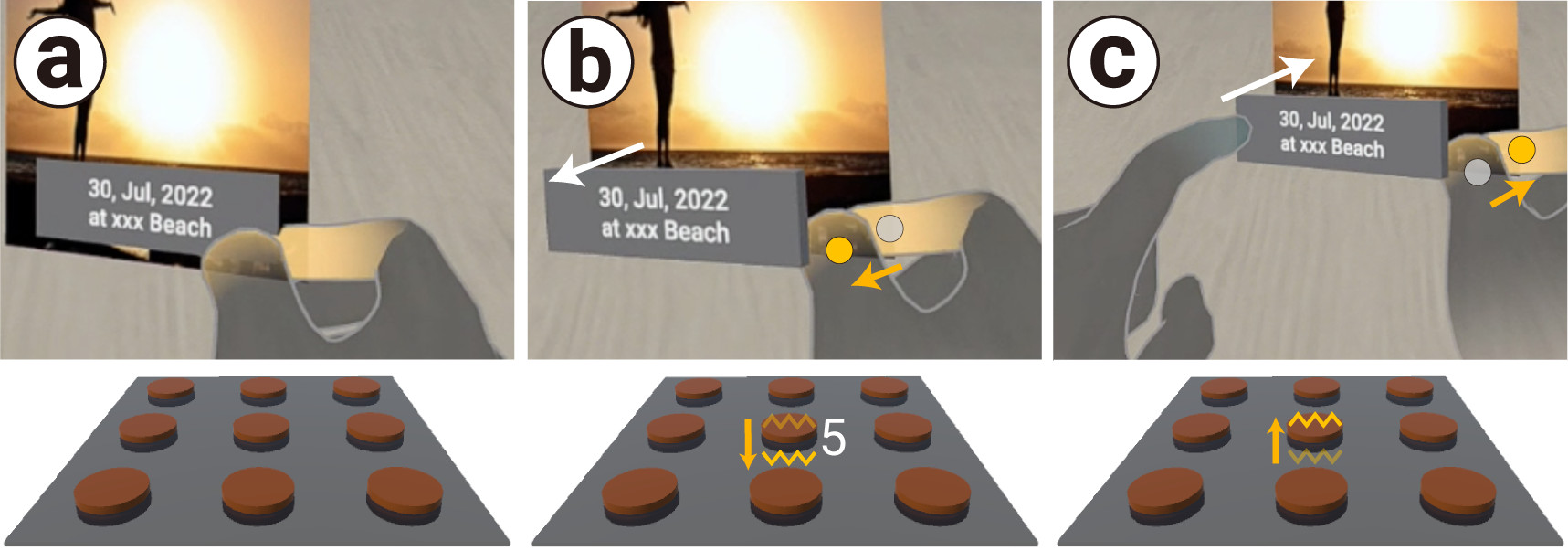}
    \caption{Pop-up effects are rendered by spatiotemporal stimulation between fingers. (a) When the user picks up a photo with their dominant hand and looks at it, (b) an information icon pops up, enhanced with momentary tactile animation with a continuous motion from the index finger to the thumb. (c) When the user pushes back the icon with their non-dominant hand, the icon dismisses with an opposite tactile animation to the dominant hand.}
    \label{fig:app_popup}
\end{figure}

\textbf{Pop-up effects.} Figure \ref{fig:app_popup} depicts a user interacting with a pop-up icon in a photo application. (a) The user picks up a photo with their dominant hand to see it more closely. 
(b) As the user looks at a photo, an icon with information related to the photo pops up. This visual pop-up effect is enhanced with a momentary animation with a continuous motion sensation from \ef{5} to \eb{5}. (c) After the user checks the information, they hide the icon by pushing it back with their non-dominant hand. The device renders an opposite animation a continuous motion sensation (\eb{5} → \ef{5}).\par

\section{Further Interaction Space}
Our double-sided electrotactile device can be applied to stimulate not only a pair of two fingerpads but also combinations between various other skin areas throughout the body (e.g., palms, arms, legs, cheeks, lips, tongue, and even two people). Note that it is necessary to perform calibrations of pulse amplitudes for each body part since each part has a different absolute threshold in electrotactile stimulation \cite{kaczmarek_electrotactile_1991}.\par
One interesting future use case that stimulates multiple skin combinations is a whole-body double-sided stimulation system. Here, we assume the user attaches our double-sided device with a position tracker (e.g., OptiTrack) to their right index finger. When the user brings their index finger to each skin area (e.g., the left palm, the left arm, and the right cheek), the system adjusts the pulse amplitude to the appropriate value for each area and stimulates both skin sites. 
\section{Limitations and Future Work}
This first exploration of double-sided tactile interactions for pinched fingers has investigated only basic characteristics. Future research should investigate using frequencies other than 30/50 Hz and different frequencies on both sides. For assessing finger-to-finger tactile illusion of movement, future research could consider investigating other duration/SOA values, diagonal movements (e.g., \ef{5} → \eb{9}), and integration with visual stimulation like \cite{pittera_hand--hand_2017}. Another direction is to evaluate the proposed interface using actual applications, such as how much it enhances the reality of the VR experience and improves task performance in UI operation.\par
This paper focused on simple VR applications to demonstrate the potential of double-sided tactile interactions. In addition to them, we also see promising application areas such as tactile cues in UI manipulation for the visually impaired, double-sided texture rendering, and changing output patterns according to the user’s motion.\par
Our double-sided interface can provide double-sided tactile interactions only when fingers are closed. The interface's stacked form factor is only one option that focuses on providing co-located double-sided stimuli to the two fingers. The core double-sided tactile interactions can be used in other form factors as well, such as in a full-hand tactile interface \cite{yao_encoding_2022} or in separated tactile interfaces attached to each finger \cite{hummel_lightweight_2016}, enabling double-sided feedback while pinching and single-sided feedback even while fingerpads apart.\par
Our applications detected an approximate pinching state with a hand-tracking function of the VR display, but a more precise touch-sensing method is needed to accurately detect touch contact and to suppress the sensation variability due to sweat or abrupt finger motion \cite{kajimoto_electro-tactile_2010}. We plan to integrate a real-time skin impedance measurement function \cite{groeger_tactlets_2019,kajimoto_electrotactile_2012} to check the touch state between the skin and each electrode. Another promising method is to incorporate a pressure sensor to control electrical stimuli in response to finger pressure \cite{kajimoto_smarttouch_2004}.\par
Further minimization of the whole system should be considered, including a more conformal electrotactile interface \cite{withana_tacttoo_2018,yao_encoding_2022} and wireless communication.
\section{Conclusion}
We proposed a double-sided electrotactile device with a thin and flexible form factor to fit within pinched fingerpads. The device comprises two overlapping 3 × 3 electrode arrays to independently render the same or different stimuli on each fingerpad. We used this tactile interface to investigate double-sided tactile interactions with three feedback modes: single-sided, simultaneous double-sided, and spatiotemporal double-sided stimulation. Through two user studies, we (1) demonstrated that participants could accurately discriminate between single-sided and double-sided stimulation and found a qualitative difference in tactile sensation; and (2) confirmed the occurrence of apparent tactile motion between fingers and presented optimal parameters for continuous or discrete movements. In five VR applications, we illustrate how double-sided tactile interactions could produce spatiotemporal movement of a virtual object between fingers, such as (1) a moving ladybug and (2) rotating planets, and enrich touch feedback for UI operation, including (3) slider manipulation, (4) selection in a pie menu, and (5) pop-up effects. We believe double-sided tactile interactions open a very promising space for haptic interfaces, not only for fingerpads but also for various other skin areas throughout the body, including palms, arms, cheeks, lips, and even for tactile interaction between two people.

With the proposal of this double-sided tactile interaction, I conclude the technical contributions of this dissertation. Having addressed the acquisition, generation, and rendering of haptic properties, this dissertation has established a holistic pipeline for scaling XR haptics. The following chapter summarizes the overarching findings and discusses the future trajectory of this research field.

\chapter{Conclusions}

\section{Summary}
This dissertation addressed the critical challenge of modality scalability for XR haptics. While visual and auditory modalities have successfully scaled to immersive, holistic environments, haptics has largely remained localized to specific virtual objects or dependent on laboratory-based equipment. I identified three fundamental barriers hindering this scalability -- the Measurement, Generation, and Rendering Bottlenecks -- and proposed technical solutions to address each.

First, to address the Measurement Bottleneck (Chapter~\ref{chapter_hapticpipette}), we proposed HapticPipette, an in-situ measurement technique for real-world haptic data. By shifting data acquisition from specialized laboratory setups to accessible mobile tools, we demonstrated that physical properties of real-world objects, specifically compliance, can be captured in the wild and seamlessly assigned to XR objects in real-time XR experiences. This contribution establishes a workflow for in-situ haptic authoring directly within XR environments, laying the groundwork for large-scale haptic dataset accumulation.

Second, to address the Generation Bottleneck (Chapter~\ref{chapter_scene2hap}), we presented Scene2Hap, an automated pipeline for populating complex virtual environments with haptic properties. Recognizing that manual authoring is unscalable for scene-wide haptics, we leveraged the semantic reasoning of LLMs to infer haptic properties from scene data, combined with physics-inspired haptic feedback to calculate vibration propagation and attenuation for real-time XR experiences. This work showed that haptic signal generation can be automated and scaled from individual objects to holistic scenes without labor-intensive manual intervention.

Third, to address the Rendering Bottleneck (Chapters~\ref{chapter_shaping_compliance} and ~\ref{chapter_double-sided}), we explored novel skin-conformal interfaces that render diverse haptic properties at high spatial resolution using electrotactile feedback techniques. 
Specifically, we demonstrated that high-resolution compliance (Chapter~\ref{chapter_shaping_compliance}) and grasping (Chapter~\ref{chapter_double-sided}) cues can be rendered in a similar, on-skin form factor. These contributions expand the rendering capabilities of skin-conformal interfaces while keeping their unobtrusive form.

Collectively, this body of work establishes a foundational pipeline for scaling XR haptics: enabling the chain of acquiring data from the real world, generating it for XR scenes, and rendering it on conformal on-skin interfaces. This dissertation provides concrete methodologies to overcome these scalability barriers and contributes to the fields of HCI, XR, and haptics by supporting the advancement of haptics toward a scalable, pervasive layer of the XR ecosystem. This shift empowers the creation of holistic digital environments where physical interaction is as rich and ubiquitous as sight and sound.

\section{Directions for Future Work}
\begin{figure*}[t]
 \includegraphics[width=\linewidth]{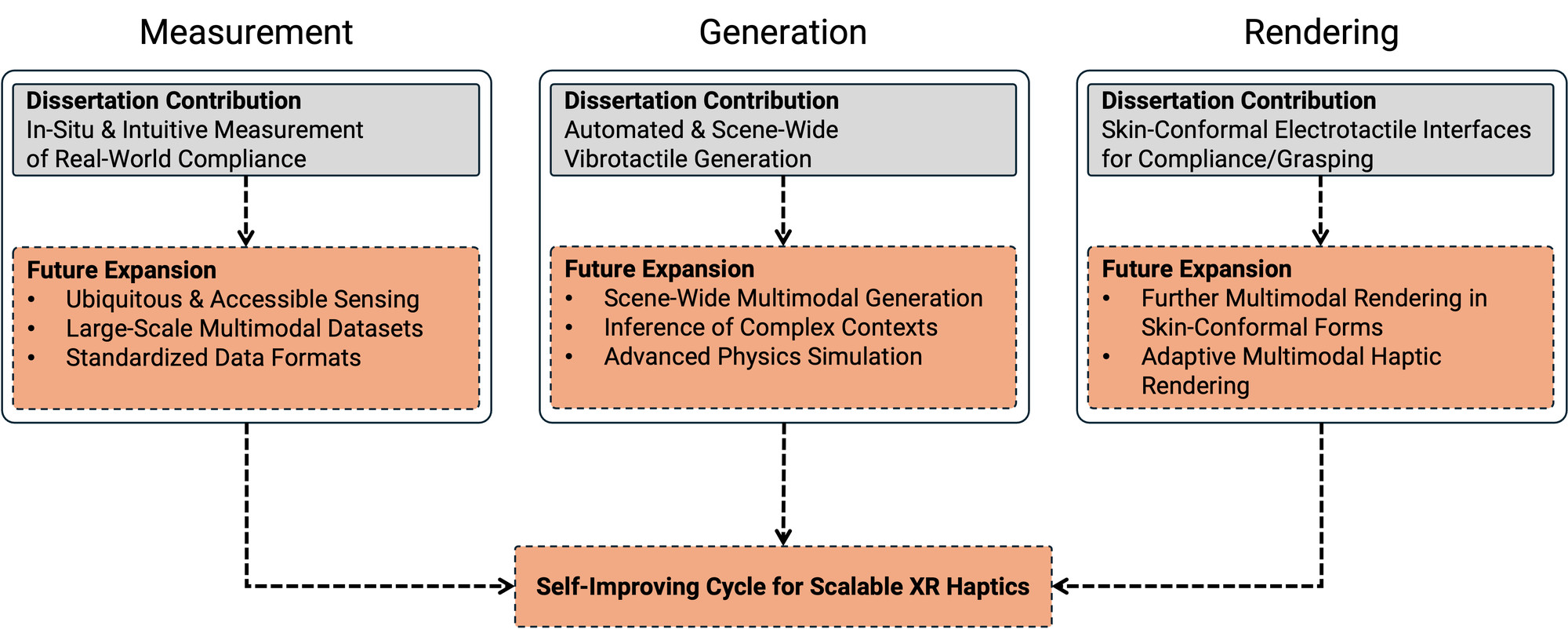}
 \caption{Future work roadmap for scalable XR haptics across the three scalability pillars. This dissertation contributes to measurement, generation, and rendering through in-situ compliance capture, automated scene-wide haptic generation, and skin-conformal electrotactile rendering. The future expansions shown in each pillar indicate directions for broadening these contributions beyond their current scope, ultimately forming a self-improving cycle for scalable XR haptics.}
 \label{fig:conclusions_future_work}
\end{figure*}

While significant progress has been made for these bottlenecks, further research is required to achieve truly scalable and ubiquitous haptic experiences. As outlined in Figure \ref{fig:conclusions_future_work}, this section outlines technical directions for each bottleneck to advance the field.

\subsection{Scaling Measurement: Ubiquitous and Large-Scale Haptic Sensing}
Chapter~\ref{chapter_hapticpipette} demonstrated the feasibility of in-situ measurement with HapticPipette. To scale this approach globally, data acquisition must become more manageable and automated.

\vspace{0.5em}
\noindent
\textbf{Ubiquitous and Accessible Sensing.}
To scale measurement of haptic data globally, we need to learn from the success of cameras, which democratized the capture of visual data. Future work should focus on developing haptic measurement tools that are as ubiquitous and accessible as smartphones or portable cameras. By integrating sensing capabilities into everyday devices, we could enable users to capture physical properties as easily as taking a snapshot, transforming haptic data collection from a specialized task into a daily habit.

\vspace{0.5em}
\noindent
\textbf{Large-Scale Dataset Construction via Automation.}
To enable robust learning-based models, we need to accumulate haptic data at a scale comparable to image and audio datasets.
This scalability should be considered not only in terms of the number of samples, but also in terms of how efficiently diverse haptic properties, such as texture, friction, temperature, and compliance, can be captured across everyday objects and environments.
While pioneering efforts such as \textit{Touch and Go}~\cite{yang_touch_2022} have successfully realized the in-situ acquisition of surface-level properties (e.g., texture), the scalable acquisition of macroscopic physical properties, such as compliance, remains unaddressed, as capturing global object dynamics typically requires bulky instrumentation~\cite{bickel_design_2010}.
Furthermore, such rigid sensors obstruct the user's fingers, hindering natural hand gestures (e.g., pinching) and preventing seamless integration with XR interactions like the ones used in HapticPipette.
Beyond human-centric crowdsourcing, robotic automation offers a scalable solution. Autonomous robots equipped with haptic sensors could systematically scan environments to digitize physical properties. This hybrid approach of crowdsourcing and robotic scanning is essential for constructing large-scale haptic datasets that cover diverse real-world materials.

\vspace{0.5em}
\noindent
\textbf{Standardization of Haptic Data Formats.}
A key driver behind the explosion of image and audio data was the establishment of universal file formats (e.g., JPEG, MP3). Similarly, to facilitate the large-scale accumulation of haptic data, the field must move towards standardized data formats. Establishing a unified representation for physical properties will streamline the storage, upload, and sharing of measurement data, transforming isolated recordings into interoperable datasets that are easily consumable by generative models.

\subsection{Scaling Generation: Multimodal and High-Fidelity Haptic Generation}
Chapter~\ref{chapter_scene2hap} presented a system for scene-wide haptic rendering based on visual semantics and physical contexts. Building on this foundation, future research should broaden scene-wide generation beyond vibration while improving its physical fidelity.

\vspace{0.5em}
\noindent
\textbf{Expanding the Range of Generated Haptic Cues.}
Current generative models are largely limited to temporal vibrations~\cite{sung_hapticgen_2025} or textures~\cite{ujitoko_vibrotactile_2018}. 
Future pipelines should support a broader range of haptic properties, including temperature, friction, weight, and stickiness.

\vspace{0.5em}
\noindent
\textbf{Inference of Complex Object Contexts.}
Beyond basic recognition of object contexts, future research should focus on inferring even more complex semantic attributes, especially for the future multimodal haptic generation. 
For instance, distinguishing "wet" from "dry" surfaces to modulate friction and stickiness, differentiating "metallic" from "wooden" materials to infer thermal conductivity, or discriminating "hollow" from "dense" structures to determine appropriate vibration resonance.
Developing generative models capable of considering these nuanced states will allow for the high-level assignment of appropriate haptic parameters.

\vspace{0.5em}
\noindent
\textbf{Advanced Real-Time Physics Simulation.}
While Chapter~\ref{chapter_scene2hap} incorporated simplified physics-inspired propagation, the future system should aim to integrate an even more advanced physics simulation while keeping its real-time capability for further authentic experiences. 
Current limitations, such as geometric simplifications or idealized formulas used for computational efficiency, should be replaced by advanced solvers that can handle arbitrary shapes and complex propagation models. 

\subsection{Scaling Rendering: Integrated Multimodal Haptic Interfaces}
Chapters~\ref{chapter_shaping_compliance} and ~\ref{chapter_double-sided} addressed form factor challenges of haptic devices for compliance and grasping. To achieve scalability, future haptic rendering hardware should provide a broader range of haptic cues without increasing bulk.

\vspace{0.5em}
\noindent
\textbf{Further Multimodal Integration in Skin-Conformal Forms.}
A critical challenge is rendering diverse haptic properties within a thin, conformal form factor, as partly done in this dissertation. While electrotactile approaches have shown promise for additional haptic feedback methods (e.g., texture~\cite{yoshimoto_material_2015}, temperature~\cite{saito_thermal_2021}, force~\cite{nakayama_presenting_2022,nakayama_pilot_2022}), even integrating them into a single on-skin form factor remains an engineering hurdle. Future research could explore haptic rendering systems to embed these capabilities into the same on-skin interface.

\vspace{0.5em}
\noindent
\textbf{Adaptive Rendering across Haptic Cue Types.}
As rendering hardware evolves to integrate diverse haptic cues, simultaneous activation may not yield the most natural sensation. Future research should explore how to blend these signals to match human expectations, such as dynamically prioritizing dominant traits (e.g., emphasizing compliance for a sponge). Automating this strategy establishes a scalable framework, enabling instant optimization for diverse XR objects without manual tuning.

\subsection{Integrating Contributions across Bottlenecks}
This dissertation addressed different bottlenecks through distinct technical focus points: in-situ compliance measurement, scene-wide vibrotactile generation based on scene semantics and vibration propagation, and electrotactile rendering of high-resolution compliance and grasping cues. Although these contributions were developed separately, their integration suggests an important direction for future work, where each focus point can inform the others beyond its original scope. For example, the semantic and physical reasoning used in Scene2Hap for vibrotactile vibration propagation could be extended toward the automatic design of compliance behavior, allowing generative models to infer plausible force-displacement curves from object category or visual semantics. Similarly, the electrotactile rendering explored for compliance and grasping suggests that generated haptic descriptions need not be limited to vibrotactile actuation. Future systems could use AI to adapt intended haptic properties to different rendering devices, including electrotactile displays, while accounting for their perceptual capabilities, technical constraints, and safety requirements.

\subsection{Closing the Loop: A Self-Improving Cycle for Scalable XR Haptics}
The overarching goal of this dissertation is to transform haptics from an unscalable practice into a scalable medium.
To fully realize this vision, future research must move beyond isolated advancements in measurement, generation, and rendering. The ultimate objective is to "close the loop" between these three pillars, establishing a continuous cycle where real-world data constantly refines the entire pipeline.

In this envisioned cycle, real-world haptic data spanning multiple physical properties, captured via ubiquitous \textit{measurement}, serves as ground truth to calibrate the entire haptic \textit{generation} engine by simultaneously refining the foundation models for semantic inference and the physical parameters required for real-time propagation. These refined models, in turn, provide the rich haptic sensations to be rendered on unobtrusive haptic \textit{rendering} interfaces.
Crucially, the loop completes when users interact with these rendered scenes. Their behavioral feedback serves as validation, further fine-tuning both the generation and the rendering algorithms. By closing this loop, we can move toward truly scalable XR haptics, bringing us closer to the vision of an Ultimate Display in which virtual environments are not only seen and heard, but physically experienced.


\begin{spacing}{0.9}


\bibliographystyle{apalike}
\cleardoublepage
\bibliography{References/references_scene2hap,References/references_dissertation,References/references_scene2hap_manual} 



\end{spacing}


\begin{appendices}
\chapter{Supplementary Information on Scene2Hap}
This appendix section introduces supplementary information
about Chapter~\ref{chapter_scene2hap} (Scene2Hap).

\section{Used Prompt Templates}
\label{sec:appendix_prompt}
This appendix section introduces the prompt templates used for our LLM components in Study 1. The bracketed sections in these templates are automatically replaced with the information for each scene or object.

\subsection{Initial Simple Prompt}
\label{sec:appendix_prompt_baseline}

\begin{lstlisting}
Your role is (1) to recognize the contexts of a Unity gameobject from its name, size, position, and images, (2) to estimate the material properties, (3) to describe how an object should vibrate in a Unity scene.

The name of the Unity scene is {scene_name}.
The sent images comprise three sets. The first {len_scene} images sent were taken from different angles in the scene. The next {len_isolated} images are isolated images that show an object of interest in the center part from different angles. The other {len_context} images are scene images that show the same object in the scene from different angles.
The user prompt is {user_prompt}.
The object name in a Unity scene is {object_name}. 
The size of the object in the scene is {size} in a meter unit. 
The object is placed at the Y position of {position_y} in the scene in a meter unit.

Estimate its actual size in a string format like '1.0,1.0,1.0'.
Estimate whether the object should vibrate in the scene in some cases (bool).

Estimate its density in kg/m^3, Young's modulus in GPa, Poisson's ratio, and damping ratio of the material category in float values.

If the object should vibrate, answer the following. If the object should not vibrate, return an empty string.
Describe how the object should vibrate with less than 15 words.
In Addition, provide keywords that describe the vibration by connecting two sets of words with blanks like '<Keyword A> <Keyword B>'.

Provide the estimated size and its reason, whether the object should vibrate and its reason, density, Young's modulus, Poisson's ratio, damping ratio, free-form vibration description, and keywords in a JSON format without any affixes. All structured outputs should be provided.
\end{lstlisting}

\subsection{Final Prompt for Scene Analyzer}
\label{sec:appendix_prompt_scene_analyzer}

\begin{lstlisting}
Your role is to recognize the category of a Unity scene from its name and images.
The name of the Unity scene is {scene_name}.
The images sent were taken from different angles in the scene.

Estimate its scene category in 1-2 words from its name and images.
This category should be very specific without ambiguity. {scene_name} does not necessarily mean the correct scene category.
The scene category should be the name of its environment or scene, not a summary of the objects in images.
Take into account only the images showing objects clearly, and ignore the other images.

Provide the scene category without any affixes. If it is extremely difficult to estimate the scene category, answer 'undefined'.
\end{lstlisting}

\subsection{Final Prompt for Object Analyzer}
\label{sec:appendix_prompt_object_analyzer}

\begin{lstlisting}
Your role is to recognize the contexts of a Unity gameobject from its name, size, position, and images.
The user prompt is {user_prompt}. If the user prompt is not empty, conduct the below estimation with the highest importance on the user prompt.
The scene category of the Unity scene is {scene_category}.
The object name in a Unity scene is {object_name}. 
The size of the object in the scene is {size} in a meter unit. It is not decided which value of this size vector is the width, height, or depth. This size is a dimension of the dominant surface of the object. For example, if the object is a table with legs, the value is the size of the tabletop.
The object is placed at the Y position of {position_y} in the scene in a meter unit.
The sent images comprise two sets. The first {len_isolated} images are isolated images that show an object of interest in the center part from different angles. The other {len_scene} images are scene images that show the same object in the scene from different angles.

Estimate its object category in 1-3 words from its name, size, position, and images. However, if {object_name} sounds like a boundary surface (e.g., floor, ceiling, wall) or a room, give the most importance for estimation to its object name and ignore its size. 
This object category should be very specific without ambiguity (e.g., 'refrigerator' is better than 'appliance' in terms of clarity). {object_name} is not necessarily the correct object category. 
If there are multiple options for the object category, choose the one that is most likely to exist in {scene_category}. Try not to choose a category that is not likely to exist in {scene_category}.
When you check the scene images, estimate the object category of only the object surrounded in a pink outline, and not consider the whole environment. If this pink outline does not completely surround an object or is not visualized at all in the scene images, consider the target object to be the object in the center of the scene images and most resembles the object in the isolated images.
Take into account only the images showing some objects clearly, and ignore the other images.
Take into account the object's authenticity based on whether it is being used in a physically plausible way in the scene images and whether its size roughly matches the typical size of its object category that humans use in everyday environments. This size check should not be too strict. If this object is not authentic, include a word to describe the authenticity (e.g., 'miniature' if the object is too small) in the estimated object category.
Position information can be used to estimate the object category, especially it has an ambiguous name and shpae.
Do not estimate the object category from the light and reflective conditions because the images are taken from various lighting conditions.

If the object is a boundary surface, it is likely that one axis of {size} is too small in Unity. In that case, estimate the object size by replacing only that axis value with a typical value for the object category in meters and provide a reason in one sentence. Return the same value as {size} for the estimated size in the other cases. Note that you should return the value in a string format like '1.0,1.0,1.0'. For example, if the thickness of the room floor is too small, replace it with a typical value for the room floor.
Estimate its material category in 1 word from its isolated images and object category. If the object comprises multiple materials, choose the most dominant material. This material category should be as specific as possible, not a general term. (e.g., 'iron' or 'steel' should be used rather than 'metal' in terms of concreteness). If the object is not authentic, estimate the material category based on the object's authenticity. If the object seems a boundary surface and is textureless, estimate the material that is likely to be present in the {scene_category} based on its surface color.
Estimate how the object should be used in the scene in one sentence from the scene images. If humans generally use the object while holding it in the scene, consider that case.
Estimate whether the object should vibrate in the scene in some cases (bool) based on its scene images and estimated usage. For example, the target object could vibrate due to thermal energy propagated from surrounding objects or its internal mechanism. If humans generally use the object while holding it in the scene, consider that case. If the target object or an adjacent object is an electric machine, consider the vibration that can occur when they are powered on. Do not consider the propagation of mechanical vibration originating from adjacent objects.

Provide the object category and its reason, material category, usage, estimated size and its reason, whether the object should vibrate and its reason in a JSON format without any affixes. All structured outputs should be provided.
\end{lstlisting}

\subsection{Final Prompt for Material Property Estimator}
\begin{lstlisting}
Your role is to estimate the material properties of a material category.
Estimate density in kg/m^3, Young's modulus in GPa, Poisson's ratio, and damping ratio of {material_category} in float values. Strictly check that the values are provided in the correct unit.
Provide these numerical values in a JSON format without any affixes or units. All structured outputs should be provided. If you cannot estimate the material properties for some reason, assign 0 for all values.
\end{lstlisting}

\subsection{Final Prompt for Vibration Describer}
\label{sec:appendix_prompt_vibration_describer}

\begin{lstlisting}
Your role is to describe how an object should vibrate in a Unity scene.
{object_category} is used in the following way: {usage}.
Describe how the object should vibrate in a simple and straightforward sentence with less than 15 words. This sentence should start from {object_category} and mention its vibration characteristics in simple words.
In Addition, provide keywords that describe the vibration by connecting two sets of words with blanks like '<Keyword A> <Keyword B>'. The first set has to be {object_category}. The second keyword should be one verb in its base form related to the vibration that best describes how the object vibrates in the scene. Do not use the word 'vibrate' in the keywords.
Provide the free-form sentence and the combined keywords in a JSON format without any affixes. All structured outputs should be provided.
\end{lstlisting}

\end{appendices}

\listoffigures


\printthesisindex 

\end{document}